\documentclass[twocolumn,superscriptaddress,amsmath,amssymb,aps,prl,floatfix]{revtex4-2}
\usepackage{graphicx}
\usepackage{bm}
\usepackage{etoolbox}
\usepackage{xcolor}
\usepackage[percent]{overpic}
\usepackage[breaklinks=true,colorlinks,citecolor=blue,linkcolor=blue,urlcolor=blue]{hyperref}
\begin{document}
\title{Beyond ideal paraparticles in superconducting circuits}
\author{Marco Polini}
\affiliation{Dipartimento di Fisica dell'Universit\`a di Pisa, Largo Bruno Pontecorvo 3, I-56127 Pisa,~Italy}
\begin{abstract}
Paraparticles obey exchange statistics in which permutations act as matrices on internal indices of the many-body wavefunction. Superconducting transmon arrays have been recently used to simulate paraparticles with two internal colors on a one-dimensional chain. Here, we show how this platform can be used to investigate interactions between paraparticles. Starting from a circuit model of the device, we derive an effective many-body Hamiltonian in which the static couplings are treated exactly while those activated by the drives are treated up to third order in perturbation theory. Using experimental parameters, we show that drive-activated virtual processes generate exchange-phase shifts beyond a simple static ZZ interaction between neighboring particles of the same color. We compare our results with the measured exchange phases and with an exact simulation of the driven circuit. We then show that static interactions that are strong compared with the hopping stabilize alternating, color-separated, and droplet phases. In longer, idealized transmon chains, color waves arise only due to virtual processes. They are gapped in the range of experimental parameters explored so far, and become gapless, about thirty times slower than density waves, once the static ZZ coupling is suppressed.
\end{abstract}
\maketitle
\raggedbottom
\begin{figure*}[t]
\centering
\begin{overpic}[width=0.94\textwidth]{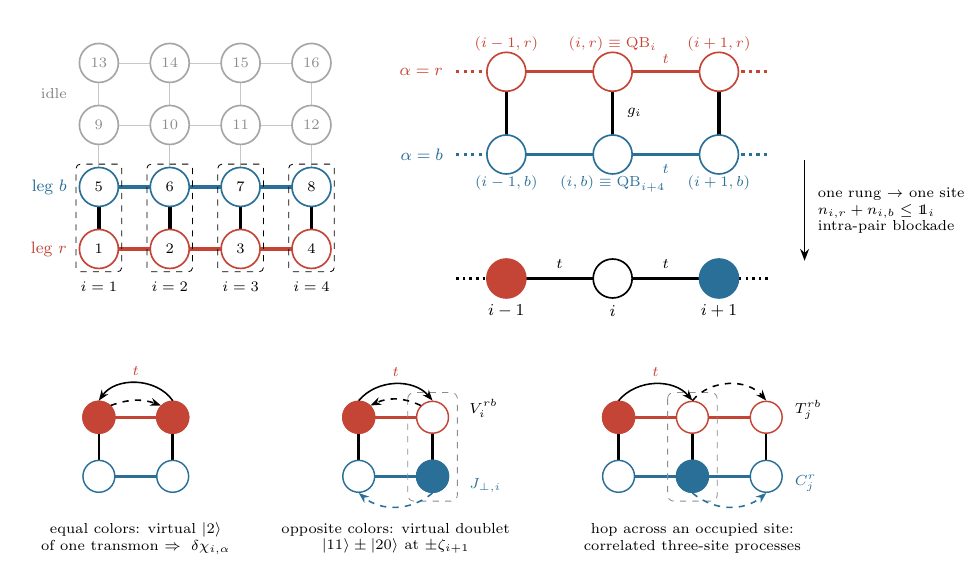}
\input{figures/mit_device_v46_labels.tex}
\end{overpic}
\caption{Superconducting paraparticle simulator. (a) The $4\times4$ transmon array of Kim et al.~\cite{Kim_2026}. The red and blue rows form a ladder, and each pair of transmons on a rung (i.e.~inside a dashed box) encodes one site $i$ of the paraparticle chain. Numbers inside the circles are the qubit labels of Ref.~\cite{Kim_2026}, with $(i,r)\equiv\mathrm{QB}_{i}$ and $(i,b)\equiv\mathrm{QB}_{i+4}$. The exchange and interference experiments of Ref.~\cite{Kim_2026} use three and four sites, respectively. Gray transmons remain idle in these experiments. (b) The same ladder in our notation: $g_i$ is the static exchange coupling between the two transmons of the same rung and $t$ the hopping between neighboring rungs, which is activated by flux modulation. (c) The resulting chain. Each rung becomes a site, which is either empty, $|0\rangle_i=|00\rangle_i$, or occupied by a red, $|r\rangle_i \simeq|10\rangle_i$, or a blue particle, $|b\rangle_i \simeq|01\rangle_i$. Double occupation of a site is suppressed: for opposite colors by the blockade gap $\zeta_i$, and for equal colors by the anharmonicity of the transmons. Here and in (d), a solid colored circle denotes a particle, i.e.~a local excitation of one transmon, as in Ref.~\cite{Kim_2026}, and not a paraparticle, whose color is a global property of the state. (d) The virtual processes behind the terms of ${\cal H}_2$ in Eq.~\eqref{eq:H2}. A particle hops onto a neighboring occupied site (solid arrows), and one of the two particles hops away again (dashed arrows). Two particles of the same color meet in the second excited state of one transmon and come back, giving $\delta\chi_{i,\alpha}$. Two particles of opposite colors meet in the blockade doublet and either come back ($V^{rb}_i$) or exchange their colors ($J_{\perp,i}$). Finally, a particle can leave on the other side of the occupied site, giving the three-site amplitudes $T_j^{\alpha\beta}$ and $C_j^\alpha$.}
\label{fig:device}
\end{figure*}

{\color{blue}{\it Introduction.}}---Particle exchange statistics plays a central role in quantum many-body physics. Elementary particles are either bosons or fermions. In two-dimensional space, however, strongly interacting phases of quantum matter such as fractional quantum Hall fluids~\cite{laughlin1983,arovas1984} and fractional Chern insulators~\cite{tang_prl_2011,neupert_prl_2011,sheng_naturecommun_2011,regnault_prx_2011} can lead to the emergence of \emph{anyons}~\cite{leinaas1977,wilczek1982}, quasiparticles with fractional statistics. Richer possibilities arise in \emph{any} dimensionality when the wavefunction carries internal indices, on which an exchange acts through a \emph{matrix} rather than through a scalar. Particles obeying such rules are known as \emph{paraparticles}~\cite{Green_1953}.

Wang and Hazzard~\cite{Wang_Nature_2025} have recently constructed exactly solvable spin models in which paraparticles emerge, in one \emph{and} two dimensions. The internal degree of freedom introduced in Ref.~\cite{Wang_Nature_2025}, which we call \emph{color}, is a \emph{nonlocal} attribute of the many-particle state and not a mere pseudospin label attached to each particle. Free paraparticles, described by a Hamiltonian quadratic in paraparticle operators (the corresponding spin Hamiltonian is, in general, \emph{interacting}---a distinction that will be essential below), obey generalized exclusion principles and an ideal-gas thermodynamics distinct from those of bosons and fermions. Interacting paraparticle chains have recently been studied by Schuricht and Sirker~\cite{Schuricht_PRL_2026}, who showed how parastatistics manifests itself through boundary twists and shifted conformal towers, in the case of \emph{color-blind} interactions, i.e.~interactions that depend only on the total occupation of each site. Salinel and Villegas~\cite{Salinel_2026} have bosonized 1D models of Wang-Hazzard paraparticles with a linearized dispersion, which lead to a Luttinger-liquid Hamiltonian, and proposed that different velocities of color and density waves could reveal parastatistics.

A key milestone towards the experimental investigation of these systems has been reported very recently by Kim et al.~\cite{Kim_2026}, who realized an analog quantum simulator of paraparticle statistics in an array of capacitively coupled superconducting transmons~\cite{Koch_2007,Blais_2021,Ciani_2025}, see Fig.~\ref{fig:device}(a). Each site $i$ of the simulated one-dimensional (1D) chain is a pair of coupled transmons, in which a strong interaction ensures that the site hosts at most one particle, of either color, and a generalized Jordan-Wigner (JW) transformation relates these local states to the nonlocal paraparticle operators. The experiment therefore realizes a particular two-color Wang-Hazzard paraparticle species. With this device, Kim et al.~\cite{Kim_2026} measured an exchange phase of $(1.00\pm0.01)\pi$, observed two-particle antibunching independent of the initial colors, and measured thermal occupations that are incompatible with both Bose-Einstein and Fermi-Dirac statistics~\cite{Kim_2026}. The combination of these observations is crucial, since an exchange phase equal to $\pi$ alone does not distinguish paraparticles from fermions. Interestingly, the experiment also revealed systematic departures from the ideal exchange phase when the two paraparticles have the same color, which become more pronounced as the hopping amplitude is reduced. The authors of Ref.~\cite{Kim_2026} explain these departures by a residual {\it static} ZZ coupling between neighboring transmons that belong to different sites. In terms of the local occupations $n_{i,\alpha}$ of the two colors $\alpha=r,b$, this coupling is a density-density interaction $\sum_{i,\alpha}\chi_{i,\alpha}n_{i,\alpha}n_{i+1,\alpha}$ between particles of the same color on neighboring sites. Note that this is very different from the color-blind interactions of Ref.~\cite{Schuricht_PRL_2026}, and it is distinct from the strong interaction \emph{within} each pair of transmons that defines the encoding.

These observations naturally lead to the following question: which interactions do paraparticles experience in a real superconducting transmon device, and how large could they be? The static ZZ coupling is only the first, and the simplest, of them. Two particles sitting on neighboring sites cannot really meet on the same site, since the encoding allows at most one particle per site. They can, however, meet \emph{virtually}, and these brief encounters generate interactions that are not contained in the static model, e.g.~between particles of opposite colors. In this work, we derive these interactions from a circuit model of the device, treating exactly the static couplings between the transmons and perturbatively, up to third order, the couplings activated by the drives. We first present the resulting effective Hamiltonian and explain the physical process behind each of its terms. We then compare the exchange phases that these terms produce with the measurements of Ref.~\cite{Kim_2026} and with an exact simulation of the driven circuit. We finally show that, when the static interaction is strong compared with the hopping, the ground state is an alternating color configuration, a color-separated state, or a pair of color droplets. We conclude by discussing the Luttinger-liquid physics of a longer, idealized chain, and the conditions under which color waves can propagate.

{\color{blue}{\it Effective Hamiltonian.}}---The device of Ref.~\cite{Kim_2026} is a $4\times4$ array of transmons, whose rows form a ladder [Fig.~\ref{fig:device}(a)]. The exchange experiment that we analyze uses six of them, i.e.~three rungs of the ladder, and we derive the effective Hamiltonian for these six transmons. In the experiment of Ref.~\cite{Kim_2026}, each site $i$ of the chain is a rung of two transmons, a red ($r$) and a blue ($b$) one, coupled by a static exchange interaction $g_i$ [Fig.~\ref{fig:device}(b)]. A ``particle'' of color $\alpha=r,b$ on site $i$ is a single excitation of transmon $(i,\alpha)$. Throughout this work, the word ``particle'' denotes such a \emph{local excitation}, whose color is that of the excited transmon, while the color of a paraparticle is a global property of the many-particle state~\cite{Wang_Nature_2025,Kim_2026}. Neighboring transmons of the same color are also coupled by a static exchange interaction, $\kappa_{i,\alpha}$, but their transition energies differ by $h\times(650$--$713)~{\rm MHz}$, so that this coupling alone, being off resonant, does not move a particle. 
Here and everywhere below, a coupling on the bond $(i,i+1)$---such as $\kappa_{i,\alpha}$---carries only the index $i$ of its left site. 

Particles hop through the chain because the frequency of one transmon on each bond, i.e.~on each pair of neighboring transmons of the same color, is modulated at the detuning between the two. In the frame rotating with these drives, in which all the effective Hamiltonians of this work are written, this gives a hopping energy $t\simeq\kappa_{i,\alpha}J_1(\Omega_{i,\alpha}/\xi_{i,\alpha})$, where $J_1$ is the Bessel function of the first kind of order one and $\Omega_{i,\alpha}/\xi_{i,\alpha}$ the ratio between the amplitude and the frequency of the modulation. In Ref.~\cite{Kim_2026}, $0.5~{\rm MHz}\leq t/h\leq3~{\rm MHz}$. Even without any drive, the same coupling $\kappa_{i,\alpha}$ produces a static ZZ interaction $\chi_{i,\alpha}$ between neighbors of the same color. Double occupation of a site is suppressed, because the hop that would bring a second particle is off resonance. For equal colors, the detuning in the device of Ref.~\cite{Kim_2026} is the anharmonicity of the transmon, $223~{\rm MHz} \lesssim A_{i,\alpha}/h \lesssim 245~{\rm MHz}$. When these small differences do not matter, we simply work with the average value $A/h \approx 235~{\rm MHz}$. For opposite colors, Kim et al.~tune each rung so that $|11\rangle_i$ is degenerate with $|20\rangle_i$ (the two entries count the excitations of the red and the blue transmon), and $g_i$ splits them into a doublet at $\pm\zeta_i\simeq\pm\sqrt2\,g_i$~\cite{Kim_2026}. A hop that would bring a particle onto a site occupied by the opposite color is therefore detuned by the blockade gap $\zeta_i$, with $\zeta_i/h=17.1$--$22.4~{\rm MHz}$ in the device. To keep this work self-contained, Sect.~\ref{sec:SMsite} of the Supplemental Material (SM)~\cite{Supplemental} reviews this construction, described in Ref.~\cite{Kim_2026}, and adds what our analysis needs, i.e.~the resonance conditions that prevent double occupation and the phases of the couplings, together with the circuit model that we use, while Sect.~\ref{sec:SMnotation} relates our units to those of Ref.~\cite{Kim_2026}.

Particles on neighboring sites can, however, meet virtually, and these brief encounters are the origin of all the interactions discussed in this work. When a hop brings together particles of opposite colors, the encounter lasts a time of the order of $\hbar/\zeta_i$. Particles of equal color, which meet in the second excited state of one transmon, and the static couplings alone involve detunings of hundreds of MHz and much shorter encounters. We eliminate the doubly occupied states by a Schrieffer-Wolff transformation~\cite{Bravyi_2011}, in its quasi-degenerate form~\cite{Winkler_2003}, carried out in the extended space of states and photon numbers in which the circuit driven by several tones is described by a time-independent Hamiltonian~\cite{Eckardt_2015}. We do so up to third order in the couplings activated by the drives. We treat all the static couplings exactly, both within each rung and between neighboring transmons, and evaluate the expansion numerically~\cite{Supplemental}. The nominal expansion parameter, $t/\zeta_i$, is about $0.1$ at $t/h=1.75~{\rm MHz}$---a near-resonant rung state with three excitations limits the accuracy for a red particle between two blue ones at large $t$~\cite{Supplemental}. Each rung then becomes a site with three states: the vacuum $|0\rangle_i$ and the two colors $|r\rangle_i$ and $|b\rangle_i$ [Fig.~\ref{fig:device}(c)]. We define $b^\dagger_{i,\alpha} \equiv |\alpha\rangle_i\langle0|_i$, which creates a particle of color $\alpha$ on site $i$, and $n_{i,\alpha}=b^\dagger_{i,\alpha}b_{i,\alpha}$. These operators commute on different sites and obey $n_{i,r}+n_{i,b}\leq\openone_i$ (see Sect.~\ref{sec:SMalgebra} of the SM). They are {\it not} the paraparticle operators, to which they are related below (Sect.~\ref{sec:SMpara} of the SM). 

For an open chain of $L$ sites, the effective Hamiltonian we derive has the following form
\begin{equation}\label{eq:fullH}
\mathcal H=\mathcal H_1+\mathcal H_2+\mathcal H_3~,
\end{equation}
where the subscripts label groups of operators and \emph{not} the order of perturbation theory. The first term, $\mathcal H_1$, contains all the one-particle terms and the static interactions, which do not vanish when the drives are switched off. The second and third terms, $\mathcal H_2$ and $\mathcal H_3$, contain the interactions generated by the drives: a) $\mathcal H_2$ those of two particles that meet virtually on one site, the processes sketched in Fig.~\ref{fig:device}(d), and b) $\mathcal H_3$ the remaining ones, which involve either a further hop or a third particle. The coefficient of each term contains all its contributions up to third order in the couplings activated by the drives. The static couplings between the transmons, which we treat exactly, enter these coefficients through the energies and the states of the virtual processes. The microscopic derivation of $\mathcal H$, with all its coefficients, has been carried out for the three-site chain ($L=3$) of the exchange experiment in Ref.~\cite{Kim_2026}. We will comment on its generality for $L$-site chains below. 

The term denoted by ${\cal H}_1$ reads as follows
\begin{align}\label{eq:H1}
\mathcal H_1={}&t\sum_{i,\alpha}(b^\dagger_{i,\alpha}b_{i+1,\alpha}+{\rm H.c.}) +\sum_{i,\alpha}\chi_{i,\alpha}n_{i,\alpha}n_{i+1,\alpha}\nonumber\\
&+\Delta\mathcal H_{\rm static} + \Delta\mathcal H_{1 {\rm p}}~.
\end{align}
The first term describes the free hopping of paraparticles, while the second one is the static interaction between particles of the same color on neighboring sites. The latter, which stems from virtual transfers between neighboring transmons on the same leg (see Sect.~\ref{sec:SMstatic} of the SM), has a sign and strength that depend on their exchange coupling, detuning, and anharmonicities. It is \emph{attractive} at the operating points of Ref.~\cite{Kim_2026}, with values calculated by Kim et al.~lying in the range $-0.58~{\rm MHz} \lesssim \chi_{i,\alpha}/h \lesssim -0.39~{\rm MHz}$~\cite{Note_chi}. Both $\chi_{i,\alpha}$ and $t$ are real. Indeed, $\chi_{i,\alpha}$ multiplies a product of densities, while, in the open chain setup of Ref.~\cite{Kim_2026}, the phases of the drives can be absorbed in the phases of the operators $b_{i,\alpha}$. In a ring geometry, instead, they would lead to a color-selective magnetic flux (see Sect.~\ref{sec:SMphases} of the SM), which would add to the Peierls phases that parastatistics itself generates on a ring~\cite{Schuricht_PRL_2026}. 

\begin{figure}[t]
\footnotesize
\begin{overpic}[width=\columnwidth]{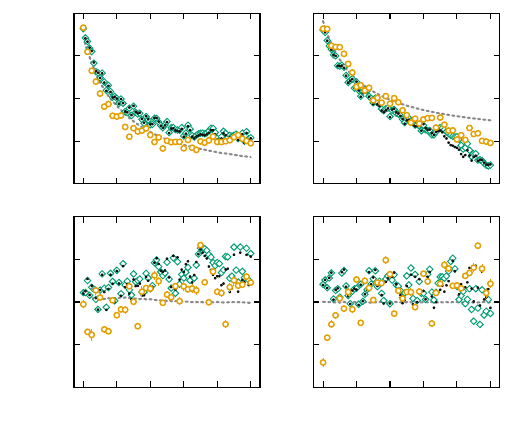}
\put(13.50,50.76){\makebox(0,0)[r]{$1.0$}}
\put(13.50,59.11){\makebox(0,0)[r]{$1.1$}}
\put(13.50,67.46){\makebox(0,0)[r]{$1.2$}}
\put(13.50,75.81){\makebox(0,0)[r]{$1.3$}}
\put(13.50,84.16){\makebox(0,0)[r]{$1.4$}}
\put(2.20,67.46){\makebox(0,0){\rotatebox{90}{$\theta_{\rm E}/\pi$}}}
\put(49.20,80.26){\makebox(0,0)[r]{(a) red--red}}
\put(60.50,50.76){\makebox(0,0)[r]{$0.9$}}
\put(60.50,59.11){\makebox(0,0)[r]{$1.0$}}
\put(60.50,67.46){\makebox(0,0)[r]{$1.1$}}
\put(60.50,75.81){\makebox(0,0)[r]{$1.2$}}
\put(60.50,84.16){\makebox(0,0)[r]{$1.3$}}
\put(96.20,80.26){\makebox(0,0)[r]{(b) blue--blue}}
\put(13.50,10.85){\makebox(0,0)[r]{$0.94$}}
\put(13.50,19.20){\makebox(0,0)[r]{$0.97$}}
\put(13.50,27.55){\makebox(0,0)[r]{$1.00$}}
\put(13.50,35.90){\makebox(0,0)[r]{$1.03$}}
\put(13.50,44.25){\makebox(0,0)[r]{$1.06$}}
\put(16.34,9.11){\makebox(0,0)[t]{$0.5$}}
\put(22.90,9.11){\makebox(0,0)[t]{$1$}}
\put(29.47,9.11){\makebox(0,0)[t]{$1.5$}}
\put(36.03,9.11){\makebox(0,0)[t]{$2$}}
\put(42.60,9.11){\makebox(0,0)[t]{$2.5$}}
\put(49.16,9.11){\makebox(0,0)[t]{$3$}}
\put(32.75,2.17){\makebox(0,0){$t/h$ (MHz)}}
\put(2.20,27.55){\makebox(0,0){\rotatebox{90}{$\theta_{\rm E}/\pi$}}}
\put(16.30,40.35){\makebox(0,0)[l]{(c) red--blue}}
\put(60.50,10.85){\makebox(0,0)[r]{$0.94$}}
\put(60.50,19.20){\makebox(0,0)[r]{$0.97$}}
\put(60.50,27.55){\makebox(0,0)[r]{$1.00$}}
\put(60.50,35.90){\makebox(0,0)[r]{$1.03$}}
\put(60.50,44.25){\makebox(0,0)[r]{$1.06$}}
\put(63.34,9.11){\makebox(0,0)[t]{$0.5$}}
\put(69.90,9.11){\makebox(0,0)[t]{$1$}}
\put(76.47,9.11){\makebox(0,0)[t]{$1.5$}}
\put(83.03,9.11){\makebox(0,0)[t]{$2$}}
\put(89.60,9.11){\makebox(0,0)[t]{$2.5$}}
\put(96.16,9.11){\makebox(0,0)[t]{$3$}}
\put(79.75,2.17){\makebox(0,0){$t/h$ (MHz)}}
\put(63.30,40.35){\makebox(0,0)[l]{(d) blue--red}}
\end{overpic}
\caption{Exchange phase $\theta_{\rm E}$ as a function of the hopping energy $t$ for the four initializations of the three-site experiment of Ref.~\cite{Kim_2026}: (a) two red paraparticles; (b) two blue paraparticles; (c) red paraparticle on site 1 and blue paraparticle on site 3; (d) blue on site 1 and red on site 3. The auxiliary particle on site 2 is always red. Orange open circles: experimental data digitized from Fig.~S12 of Ref.~\cite{Kim_2026}. Black dots: exact simulation of the driven circuit, i.e.~of the six transmons of the three rungs. Green open diamonds: results based on our complete effective Hamiltonian ${\cal H}$, Eqs.~\eqref{eq:fullH}--\eqref{eq:H2} and~\eqref{eq:H3}, which replaces the exact circuit Hamiltonian during the exchange only. Dotted gray lines: results based on the static ZZ model of Ref.~\cite{Kim_2026}, i.e.~the first two terms of Eq.~\eqref{eq:H1}, inserted into the same protocol, with the drives-off reference of the circuit. Because of the finite pulses and of this reference, they need not equal $\pi$ in (c) and (d), where they lie within $0.006\pi$ of it, and they differ from the theoretical curves of Ref.~\cite{Kim_2026} by at most $0.01\pi$. All parameters are found in or reconstructed from Refs.~\cite{Kim_2026,Kim_private}. No parameters were adjusted to fit the measured exchange phases.}
\label{fig:exchange}
\end{figure}

The first line in Eq.~\eqref{eq:H1}, i.e.~${\cal H}_1$ evaluated at $\Delta\mathcal H_{\rm static}=\Delta\mathcal H_{1 {\rm p}}\equiv 0$, with the values of $\chi_{i,\alpha}$ quoted above, is precisely the Hamiltonian used in Ref.~\cite{Kim_2026} to interpret the experimental data. The dotted gray curves in Fig.~\ref{fig:exchange} are calculated with it. 

The term $\Delta\mathcal H_{\rm static}$ in Eq.~(\ref{eq:H1}) contains the static interactions beyond the nearest-neighbor ZZ model of Ref.~\cite{Kim_2026}, which we have calculated by diagonalizing exactly the static Hamiltonian of the six transmons, whose parameters and circuit model are given in Sects.~\ref{sec:SMparams} and~\ref{sec:SMmodel} of the SM. This term shifts the values of $\chi_{i,\alpha}/h$ by $2.1$--$3.6~{\rm kHz}$, i.e.~by less than $1\%$. Additionally, it contains \emph{all} the other static interactions, whose magnitudes are all smaller than $h\times4~{\rm kHz}$: i) between opposite colors on neighboring sites, ii) between next-nearest neighbors, and iii) among three particles (all the details are reported in Sect.~\ref{sec:SMstatic} of the SM).

The last term, $\Delta\mathcal H_{1 {\rm p}}$, is the difference between the one-particle Hamiltonian of the device and that of the ideal chain:
\begin{align}\label{eq:dH1p}
\Delta\mathcal H_{\rm 1p} ={} &\sum_{i,\alpha}\delta\epsilon_{i,\alpha}n_{i,\alpha}+\sum_{i,\alpha}\delta t_{i,\alpha}(b^\dagger_{i,\alpha}b_{i+1,\alpha}+{\rm H.c.})\nonumber\\
&+\sum_{i,\alpha}\tau_{i,\alpha}(b^\dagger_{i,\alpha}b_{i+2,\alpha}+{\rm H.c.})~,
\end{align}
with the onsite energies $\delta\epsilon_{i,\alpha}$ measured from their average for each color. These averages, which matter only between states with different numbers of particles, are kept in the calculation of the exchange phase $\theta_{\rm E}$ below. Physically, the onsite energies $\delta\epsilon_{i,\alpha}$ and the corrections $\delta t_{i,\alpha}$ to the hopping stem from the calibration of the drives. As in the experiment~\cite{Kim_2026}, the parametric drives modulate the end transmons of the chain, and each tone is calibrated separately, bond by bond, so that a single excitation oscillates between the two transmons of its bond at the target hopping $t$ (Sect.~\ref{sec:SMcalib} of the SM). The actual time evolution contains small fast oscillations at the frequencies of the drives. Since $\mathcal H$ describes only the evolution averaged over these oscillations, it needs small corrections. The calibration fixes the hopping on each bond, but not the relative onsite energies of the three sites. In the frame of $\mathcal H$, the onsite energies satisfy $-0.15 \lesssim \delta\epsilon_{i,\alpha}/h \lesssim 0.13~{\rm MHz}$ for $0.5\leq t/h\leq3~{\rm MHz}$, and vary \emph{irregularly} with $t$, while $|\delta t_{i,\alpha}|/h\lesssim1.2~{\rm kHz}$. The hop $\tau_{i,\alpha}$ between next-nearest neighbors, across an empty site, comes instead from virtual one-particle processes allowed by the static dressing of the states. We find $|\tau_{i,\alpha}|/h\lesssim0.22~{\rm kHz}$.

The interactions and correlated hops collected in $\mathcal H_2$ read
\begin{align}\label{eq:H2}
\mathcal H_2={} &\sum_{i,\alpha}\delta\chi_{i,\alpha}n_{i,\alpha}n_{i+1,\alpha}\nonumber\\
 &+\sum_i\left(V_i^{rb}n_{i,r}n_{i+1,b}+V_i^{br}n_{i,b}n_{i+1,r}\right)\nonumber\\
 &+\sum_i\left(J_{\perp,i}b^\dagger_{i,r}b_{i,b}
 b^\dagger_{i+1,b}b_{i+1,r}+{\rm H.c.}\right)\nonumber\\
 &+\sum_{j,\alpha,\beta}\left(T_j^{\alpha\beta}
 b^\dagger_{j+1,\alpha}n_{j,\beta}b_{j-1,\alpha}+{\rm H.c.}\right)\nonumber\\
 &+\sum_{j,\alpha}\left(C_j^\alpha b^\dagger_{j+1,\bar\alpha}
 b^\dagger_{j,\alpha}b_{j,\bar\alpha}b_{j-1,\alpha}+{\rm H.c.}\right)~,
\end{align}
where bond sums run over $i=1,\ldots,L-1$, three-site sums over $j=2,\ldots,L-1$, $\beta=r,b$ is also a color index, and $\bar r=b$, $\bar b=r$. All the coefficients of Eq.~\eqref{eq:H2} are real with the same choice of phases that makes $t$ real (see Sect.~\ref{sec:SMphases} of the SM). Each term in Eq.~\eqref{eq:H2} corresponds to a distinct virtual process sketched in Fig.~\ref{fig:device}(d). If the two particles have the same color, they meet in the second excited state $|2\rangle$ of one transmon. The anharmonicity places this state below the energy of the separated pair, which is therefore pushed up. In addition, the modulation transfers part of the weight of the static coupling $\kappa_{i,\alpha}$ to the resonant sideband that produces the hopping. Both effects make $\delta\chi_{i,\alpha}$ \emph{positive}, thereby weakening the static attraction $\chi_{i,\alpha}$ by 13--19\% at $t/h=1.75~{\rm MHz}$. The shift of the average transmon frequencies produced by the flux modulation adds a smaller static contribution, of a few kHz (Sect.~\ref{sec:SMsecond} of the SM). If the two particles have opposite colors, they meet in the blockade doublet, i.e.~in a superposition of $|11\rangle_i$ with $|20\rangle_i$ and, to a much smaller extent, $|02\rangle_i$. If the particle that leaves has the same color as the one that arrived, the pair acquires an energy $V_i^{rb}$ or $V_i^{br}$: this is an interaction between particles of \emph{opposite} colors, which is absent from the Hamiltonian of Ref.~\cite{Kim_2026}. If the colors are exchanged, the two particles swap their colors with amplitude $J_{\perp,i}$. Finally, the second hop can bring a particle to the other side of the occupied site. The amplitude $T_j^{\alpha\beta}$ transfers a particle of color $\alpha$ across a site occupied by color $\beta$, which keeps its color, the complete amplitude for crossing the occupied site being $T_j^{\alpha\beta}+\tau_{j-1,\alpha}$, while $C_j^\alpha$ leaves the incoming color on the central site and moves its former occupant onwards. For example, $T_j^{rb}$ connects $|rb0\rangle$ to $|0br\rangle$, whereas $C_j^r$ connects $|rb0\rangle$ to $|0rb\rangle$. These are correlated hops of two particles on three sites, which go beyond a simple density-density interaction.

In the SM, Sect.~\ref{sec:SMstatic} discusses the static interaction and the activated hopping, Sect.~\ref{sec:SMexpansion} explains how the coefficients of $\mathcal H_1$ and $\mathcal H_2$ are calculated, Sect.~\ref{sec:SMcoefftwo} gives their leading-order expressions, and Table~\ref{tab:mit} lists their values for the device of Ref.~\cite{Kim_2026}. At $t/h=1.75~{\rm MHz}$, the static coupling, $|\chi_{i,\alpha}|/h\approx0.4$--$0.6~{\rm MHz}$, is by far the largest interaction. It is followed by $\delta\chi_{i,\alpha}/h \approx 66$--$73~{\rm kHz}$ (see Sect.~\ref{sec:SMshift}) and by the three-site amplitudes, $T_j^{\alpha\beta}$ and $C_j^\alpha$, which reach $28~{\rm kHz}$. The couplings between opposite colors, i.e.~$V_i^{rb}$, $V_i^{br}$, and $J_{\perp,i}$, have magnitudes between $3$ and $21~{\rm kHz}$, with signs that depend on the bond and on the orientation of the pair. The latter are small because, at the operating point of the experiment, which maximizes the blockade, the two levels of the doublet lie symmetrically at $\pm\zeta_i$ and their contributions nearly cancel. The small remainder has two sources. The first is the admixture of the two colors within each rung, caused by $g_i$, of relative amplitude $g_i/A_{i,r}\approx0.05$--$0.07$. The second comes from the drives. In the device~\cite{Kim_private}, the two transmons of an edge rung are modulated by two tones whose frequencies differ by $4$--$12~{\rm MHz}$, so that the rung coupling $g_i$ acquires weak sidebands close to the doublet. These sidebands shift the couplings between opposite colors by different amounts on the two bonds (Sect.~\ref{sec:SMcoefftwo} of the SM).

The last term, ${\cal H}_3$, collects the remaining interactions generated by the drives, which come from two mechanisms. First, a particle next to an occupied site spends part of its time in a virtual state, which reduces its weight among the retained states and changes its hopping. Second, while two particles are virtually on the same site, a third particle can hop, the virtual pair can move to a neighboring site, or it can feel the static ZZ interaction with an occupied neighbor. At leading order in the static interaction, the resulting terms involve at most three particles on four neighboring sites. Their characteristic sizes are $t^3/\zeta_i^2\approx h\times(11$--$18)~{\rm kHz}$ and, when the static interaction is involved, $t^2|\chi_{i,\alpha}|/\zeta_i^2\approx h\times(2$--$6)~{\rm kHz}$, but individual coefficients can be larger. They include, for example, a three-particle density interaction $n_{1,r}n_{2,b}n_{3,r}$ of strength $\approx -h\times30~{\rm kHz}$ on the exchange chain of Ref.~\cite{Kim_2026}. It is large because the virtual doublet on site 2 has a large component in which the red transmon is doubly excited, and this state interacts with a red neighbor more than four times as strongly as a single excitation does. The third-order contributions to the processes of Eq.~\eqref{eq:H2} are included in the coefficients of $\mathcal H_2$. Sect.~\ref{sec:SMcubic} of the SM is devoted to $\mathcal H_3$: Sect.~\ref{sec:SMops} gives its operator form, Sects.~\ref{sec:SMcoeff} and~\ref{sec:SMmagnitudes} explain how its coefficients are obtained and list them, and Sect.~\ref{sec:SMvalid} discusses the accuracy of $\mathcal H$.

All the terms of $\mathcal H$ conserve the numbers of red and blue particles, although $\mathcal H_2$ and $\mathcal H_3$ can change the sequence of colors read from left to right along the chain, i.e.~the \emph{color order}. For example, $J_{\perp,i}$ turns $rb$ into $br$. For the device of Ref.~\cite{Kim_2026}, the coefficients of $\mathcal H$ are those given in Sects.~\ref{sec:SMsecond} and~\ref{sec:SMcubic} of the SM. The operators of $\mathcal H$, however, are general. On a longer chain built in the same way, the same virtual processes generate the same operators on every bond and every group of neighboring sites, with coefficients fixed by the design of the chain and by the calibration of its drives. The device enters only through the values of these coefficients, which depend on the bond and on the orientation of a pair of colors, and through $\Delta\mathcal H_{\rm static}$ and $\Delta\mathcal H_{\rm 1p}$. Without these two terms and with uniform coefficients, $\mathcal H$ is a model of interacting paraparticles much richer than those studied so far. For example, it contains the color-blind nearest-neighbor interaction $V\sum_in_in_{i+1}$, of the kind studied in Ref.~\cite{Schuricht_PRL_2026}, as the special case $\chi_{i,\alpha}+\delta\chi_{i,\alpha}=V_i^{rb}=V_i^{br}=V$, with all the other couplings set to zero. We use a model of this kind below, when exploring the many-body physics of a long chain.

A last remark concerns statistics. The operators $b_{i,\alpha}$ are the operators $\sigma^-_{i,\alpha}$ of Ref.~\cite{Kim_2026}, and they commute on different sites. The paraparticle operators $\psi_{i,\alpha}$ are obtained from them by attaching a string that acts on the colors of all the particles to the left of site $i$ (see Sect.~\ref{sec:SMpara} of the SM). In this language, the hopping term of Eq.~\eqref{eq:H1} is quadratic, and coincides with the Hamiltonian of the ideal paraparticle chain, Eq.~(2) of Ref.~\cite{Kim_2026}. The color-resolved densities $n_{i,\alpha}$, on the contrary, describe the color order. At the parameters of the device, none of the interactions in $\mathcal H$ depends only on the total occupation $n_i=n_{i,r}+n_{i,b}$: they {\it all} depend on the color order. This is the main difference with respect to the color-blind interactions studied in Ref.~\cite{Schuricht_PRL_2026}. We write $\mathcal H$ with the local operators $b_{i,\alpha}$ because every term of $\mathcal H$ is local in the physical, transmon degrees of freedom. If we had instead chosen paraparticle operators $\psi_{i,\alpha}$, only the hopping and interactions that depend on the total occupations $n_i$ would be local~\cite{Wang_Nature_2025}. All the other terms, starting from the one containing $\chi_{i,\alpha}$ in ${\cal H}_1$, would carry JW strings over all the sites to their left.

{\color{blue}{\it Exchange phase beyond the static ZZ model.}}---Kim et al.~measured the exchange phase $\theta_{\rm E}$ on three sites with a Ramsey protocol~\cite{Kim_2026}. Two particles on sites 1 and 3 are put in a superposition with a reference configuration in which an auxiliary red particle also occupies site 2. The hopping is then switched on for a time $t_{\rm E}=h/(2\sqrt2\,t)$. In the ideal hopping model, two free particles have exchanged their positions after this time, while the fully occupied reference configuration is blocked against nearest-neighbor hopping. After subtracting the phase accumulated with the drives off, ideal paraparticles give $\theta_{\rm E}=\pi$ for all choices of the colors. Figure~\ref{fig:exchange} compares the experimental data (orange open circles) with three calculations, which follow the complete Ramsey sequence of the experiment, including the control pulses. The exact simulation (black dots) propagates in real time the six transmons of the three rungs, driven as in the experiment~\cite{Kim_2026} (Sects.~\ref{sec:SMmodel} and~\ref{sec:SMexact} of the SM). For the green diamonds and the dotted gray lines, the circuit Hamiltonian is replaced, only during the exchange, by $\mathcal H$ and by the static ZZ Hamiltonian, respectively (Sect.~\ref{sec:SMramsey} of the SM). Over the range of the experiment, $\mathcal H$ departs from the exact simulation by at most $0.026\pi$, whereas the static ZZ model departs from it by up to $0.105\pi$ (Sects.~\ref{sec:SMfour} and~\ref{sec:SMconv} of the SM). These numbers indicate how well the two models describe the circuit.

For two paraparticles of the same color [Figs.~\ref{fig:exchange}(a) and (b)], the departure from $\pi$ is dominated by $\chi_{i,\alpha}$, which acts while the two particles sit on neighboring sites and produces a phase of order $\chi_{i,\alpha}/t$. All calculations reproduce this trend. At large $t$, the exact simulation and $\mathcal H$ depart from the static ZZ model, because the drives weaken the static attraction ($\delta\chi_{i,\alpha}>0$). The agreement with the experiment remains incomplete. Indeed, the exact simulation lies above the data for two red particles at intermediate hopping, and below them for two blue particles at large hopping (Sects.~\ref{sec:SMdata} and~\ref{sec:SMmodelunc} of the SM)~\cite{Note_discrepancy}.

For two paraparticles of opposite colors [Figs.~\ref{fig:exchange}(c) and (d)], the static ZZ model gives $\theta_{\rm E}\simeq\pi$, whereas the exact simulation and $\mathcal H$ depart from $\pi$ by up to $0.04\pi$. In the red-blue case, the computed and measured phases grow with $t$, with the same sign and comparable slopes. In the blue-red case, the exact simulation does not reproduce the measured growth (Sect.~\ref{sec:SMdata} of the SM). The two cases differ because the device is \emph{not} symmetric under the inversion that maps one onto the other. The interaction-induced part of the departure comes from processes absent from the static ZZ model. The most important one does not involve the two particles of opposite colors directly. In the reference configuration of the red-blue case, $|rrb\rangle$, the auxiliary red particle sits next to the red particle on site 1. While the drives are on, these two neighbors meet virtually in the second excited state of one transmon [Fig.~\ref{fig:device}(d)], which raises the energy of the configuration, and the modulation weakens their static attraction. The resulting shift, $\delta\chi_{1,r}$, has a leading contribution proportional to $t^2$ and acts for a time $t_{\rm E}\propto1/t$, so that it adds an approximately linear phase contribution up to $t/h\approx2~{\rm MHz}$ (Sect.~\ref{sec:SMlinear} of the SM). The direct interaction between opposite colors contributes much less to this phase shift: the auxiliary particle makes the measured phase sensitive to a drive-induced change of a same-color interaction, even though the moving particles have opposite colors. The ideal value $\pi$ is an Aharonov-Anandan phase~\cite{Aharonov_1987,Gao_RMP_2026}. The phase shifts discussed here reflect the dynamics during the exchange protocol and do not imply a change of the paraparticle exchange algebra (Sect.~\ref{sec:SMgeometry} of the SM).

The computed phases vary irregularly from one value of $t$ to the next, by up to $0.03\pi$. To separate the one-body dynamics from the interactions, Sect.~\ref{sec:SMencoded} of the SM analyzes the same calculations with an ideal interferometer, i.e.~with instantaneous preparation and readout acting directly on the paraparticle states, and measures the phase relative to that of non-interacting paraparticles, i.e.~retaining only the calibrated one-particle terms and the constraint of at most one particle per site, which we call the \emph{one-body} baseline. This baseline accounts for most of the irregular dependence on $t$, and is accurately reproduced by an expression involving the calibrated relative onsite energies and the next-nearest-neighbor hopping. Subtracting it substantially reduces, but does not fully eliminate, the structure. In this comparison, the interaction-induced shift is nonzero for opposite colors, whereas it vanishes for the static ZZ model. In our model of the device, the bond-by-bond calibration fixes the hopping on each bond but does not additionally impose equal onsite energies in the simultaneously driven chain. Supplementing it with measurements and compensation of the relative onsite energies, for example by Ramsey interferometry of a single particle, with the hopping recalibrated afterward, could suppress the dominant one-body contribution and make the interaction-induced phase more directly accessible.

{\color{blue}{\it Strongly interacting regime.}}---At the operating point of Ref.~\cite{Kim_2026}, $|\chi_{i,\alpha}|\approx0.3\,t$. Can interactions become comparable to, or larger than, the hopping? Of all the terms in $\mathcal H$, only the one controlled by the parameter $\chi_{i,\alpha}$ can, since it comes from the bare circuit coupling and does not depend on $t$. The other static terms, in $\Delta\mathcal H_{\rm static}$, are smaller than $h\times4~{\rm kHz}$. All the other interactions come from virtual processes and are bounded by the small parameters of the expansion: $\delta\chi_{i,\alpha}\approx0.04\,t$ at the operating point, the couplings between opposite colors are at most of order $t^2/\zeta_i$ (see Sect.~\ref{sec:SMcoefftwo} of the SM), and the terms of $\mathcal H_3$ carry, for the leading local processes and away from additional resonances, one more factor $t/\zeta_i$ or $|\chi_{i,\alpha}|/\zeta_i$. Making them comparable to $t$ would require $t\sim\zeta_i$, leading to a failure of our current perturbative approach. Also, this regime is \emph{not} interesting for paraparticles since, as $t$ approaches $\zeta_i$, doubly occupied rungs become populated and the chain no longer encodes paraparticles~\cite{Note_hopping}.

\begin{figure}[t]
\footnotesize
\begin{overpic}[width=\columnwidth]{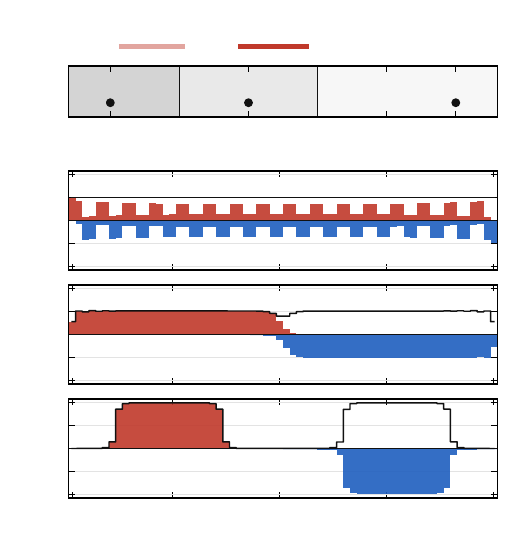}
\put(20.31,77.25){\makebox(0,0)[t]{$-3$}}
\put(33.04,77.25){\makebox(0,0)[t]{$-2$}}
\put(45.76,77.25){\makebox(0,0)[t]{$-1$}}
\put(58.49,77.25){\makebox(0,0)[t]{$0$}}
\put(71.21,77.25){\makebox(0,0)[t]{$1$}}
\put(83.94,77.25){\makebox(0,0)[t]{$2$}}
\put(52.13,72.25){\makebox(0,0){$\chi/t$}}
\put(22.86,85.03){\makebox(0,0){droplets}}
\put(45.76,85.03){\makebox(0,0){color separated}}
\put(75.03,85.03){\makebox(0,0){alternating}}
\put(85.25,81.08){\makebox(0,0)[l]{(b)}}
\put(47.08,81.08){\makebox(0,0)[l]{(c)}}
\put(21.63,81.08){\makebox(0,0)[l]{(d)}}
\put(50.36,93.27){\makebox(0,0)[b]{$t/h=0.5$--$3$~MHz}}
\put(27.95,93.27){\makebox(0,0)[b]{$0.2$~MHz}}
\put(1.13,85.65){\makebox(0,0)[l]{(a)}}
\put(11.74,67.83){\makebox(0,0)[r]{$1$}}
\put(11.74,59.39){\makebox(0,0)[r]{$0$}}
\put(11.74,50.95){\makebox(0,0)[r]{$1$}}
\put(1.13,66.31){\makebox(0,0)[l]{(b)}}
\put(11.74,46.84){\makebox(0,0)[r]{$1$}}
\put(11.74,38.40){\makebox(0,0)[r]{$0$}}
\put(11.74,29.96){\makebox(0,0)[r]{$1$}}
\put(1.13,45.31){\makebox(0,0)[l]{(c)}}
\put(11.74,25.84){\makebox(0,0)[r]{$1$}}
\put(11.74,17.40){\makebox(0,0)[r]{$0$}}
\put(11.74,8.96){\makebox(0,0)[r]{$1$}}
\put(1.13,24.32){\makebox(0,0)[l]{(d)}}
\put(13.30,7.09){\makebox(0,0)[t]{$1$}}
\put(31.79,7.09){\makebox(0,0)[t]{$16$}}
\put(51.51,7.09){\makebox(0,0)[t]{$32$}}
\put(71.23,7.09){\makebox(0,0)[t]{$48$}}
\put(90.96,7.09){\makebox(0,0)[t]{$64$}}
\put(52.13,2.29){\makebox(0,0){site $i$}}
\end{overpic}
\caption{(a) Ground-state phases of $\mathcal H_1$ as a function of $\chi/t$, for $\chi_{i,r}=\chi_{i,b}=\chi$ and $N_r=N_b$. The dark red bar shows the values of $\chi_{i,\alpha}/t$ in the device of Ref.~\cite{Kim_2026} for $t/h=0.5$--$3~{\rm MHz}$, and the light red bar those at $t/h=0.2~{\rm MHz}$. For $\chi<0$, the alternating phase is realized by the highest-energy eigenstate of $\mathcal H_1$ at fixed $N_r$ and $N_b$ [Eq.~\eqref{eq:topbottom}]. (b)--(d) Density profiles calculated by using DMRG~\cite{White_1992,Schollwoeck_2005,ITensor_2022} for a chain with $L=64$ and $N_r=N_b=16$. Different panels refer to different values of $\chi/t$: $\chi=2t$ (b), $\chi=-t$ (c), and $\chi=-3t$ (d). Red (blue) bars represent the density of red (blue) particles, plotted upwards (downwards), and the black line the total density $\langle n_i\rangle$. In panel (b) the colors alternate and the total density is exactly $1/2$, as for free fermions. In panel (c) a red and a blue liquid each fill one half of the chain. Finally, in panel (d) a red and a blue droplet are formed. The mirror-image states of (c) and (d), with blue on the left, are degenerate with those shown.}
\label{fig:phases}
\end{figure}

The ratio $|\chi_{i,\alpha}|/t$ can be increased in two ways. The simplest one is to lower the hopping, with no change of the device. Ref.~\cite{Kim_2026} has already reached $t/h=0.5~{\rm MHz}$, where $|\chi_{i,\alpha}|/t\approx0.8$--$1.2$. At $t/h=0.2~{\rm MHz}$, $|\chi_{i,\alpha}|/t\approx2$--$3$ [Fig.~\ref{fig:phases}(a)]. Our description then becomes even more accurate: $t/\zeta_i\approx0.01$, $\delta\chi_{i,\alpha}/|\chi_{i,\alpha}|\approx 0.2\%$, and the change of $\chi_{i,\alpha}$ produced by the drives, which scales as $(t/\kappa_{i,\alpha})^2$, is below $0.1\%$. The price is a slower dynamics, on the time scale $h/t\approx5~\mu{\rm s}$, which must remain short compared with the coherence times of the transmons. The second way is to reduce the leg detuning $\Delta^{\rm leg}_{i,\alpha}$, which increases $|\chi_{i,\alpha}|$ itself [Eq.~\eqref{eq:staticchi}]. The exact diagonalization of two transmons with $\kappa/h=15~{\rm MHz}$ and $A/h=238~{\rm MHz}$ gives $\chi_{i,\alpha}/h=-0.49~{\rm MHz}$ at $\Delta^{\rm leg}/h=700~{\rm MHz}$, as in Ref.~\cite{Kim_2026}; $-0.95~{\rm MHz}$ at $530~{\rm MHz}$, the leg detuning of two bonds in the interference experiment of Ref.~\cite{Kim_2026}; and $-2.0~{\rm MHz}$ at $400~{\rm MHz}$. Closer to $\Delta^{\rm leg}_{i,\alpha}=A$, two neighboring excitations hybridize more and more with a doubly excited transmon, by $1.8\%$ already at $400~{\rm MHz}$, and the description of $\chi_{i,\alpha}$ as an interaction between particles eventually breaks down. Longer ladders operated in this way would also need a careful choice of the frequencies of all transmons and drives, so that no unwanted transition becomes resonant~\cite{Note_ladder}.

To discuss the many-body physics of a long chain, we use from now an \emph{idealized} model of a chain of $L$ sites. The Hamiltonian of this model is described by ${\cal H}$ in Eq.~(\ref{eq:fullH}) with $\Delta\mathcal H_{\rm static}=\Delta\mathcal H_{\rm 1p} \equiv 0$ and uniform couplings, i.e.
\begin{align}\label{eq:Hid}
{\cal H}_{\rm id}& ={} t\sum_{i,\alpha}(b^\dagger_{i,\alpha}b_{i+1,\alpha}+{\rm H.c.})+\chi\sum_{i,\alpha}n_{i,\alpha}n_{i+1,\alpha}\nonumber\\
&+\bar{\mathcal H}_2+\bar{\mathcal H}_3~,
\end{align}
where $\bar{\mathcal H}_2$ and $\bar{\mathcal H}_3$ are $\mathcal H_2$ and $\mathcal H_3$ with the coefficients of the device at the same $t$, averaged over its two bonds and symmetrized under inversion. The many-body results below concern this idealized model (Sect.~\ref{sec:SMlong} of the SM). The four-site terms of $\mathcal H_3$, which the three-site device does not determine, are set to zero. From now on, $\mathcal H_1$ denotes the first line of Eq.~(\ref{eq:Hid}), and $\mathcal H_2$ and $\mathcal H_3$ stand for $\bar{\mathcal H}_2$ and $\bar{\mathcal H}_3$, respectively. This is clearly an idealization. In a longer ladder of the same design as in Ref.~\cite{Kim_2026}, the frequencies of the transmons would repeat with period four, the static interaction would vary by up to a factor of two from bond to bond, and the drives would need their own calibration (Sect.~\ref{sec:SMlong} of the SM).

The Hamiltonian $\mathcal H$ is defined in the frame rotating with the drives, and one level of the blockade doublet lies below the energy of two separated particles. Its lowest eigenstate is therefore not the state to which the device relaxes. It is the lowest eigenstate at fixed numbers $N_r$ and $N_b$ of red and blue particles, which may be long-lived, provided that no state outside the paraparticle manifold is resonant with it and dissipation is weak. Leaving the paraparticle manifold requires converting the energy $\zeta_i$ into the kinetic energy of about $\zeta_i/(4t)$ particles at once, a process that becomes exponentially slow for $\zeta_i\gg t$, as for doubly occupied sites in cold atom gases loaded in optical lattices~\cite{Strohmaier_2010,Sensarma_2010}. In the device of Ref.~\cite{Kim_2026}, a rung state with three excitations lies only $h\times(4$--$7.5)~{\rm MHz}$ above configurations with a red particle between two blue ones (Sect.~\ref{sec:SMvalid} of the SM), and longer chains should be designed to avoid such near resonances~\cite{Note_leakage}. This suggests preparing it adiabatically, starting from a product state with the desired colors. The highest eigenstate could be accessed in the same way~\cite{Winkler_2006}. 

We now note that the transformation $\mathcal U=\exp(i\pi\sum_jjn_j)$ changes the sign of $t$ and leaves all densities unchanged, so that
\begin{equation}\label{eq:topbottom}
\mathcal U\,\mathcal H_1(t,\chi)\,\mathcal U^\dagger=-\mathcal H_1(t,-\chi)~.
\end{equation}
The highest eigenstate for an attractive interaction is thus the lowest one for the corresponding repulsive interaction, with the same densities. Both signs of the interaction are therefore available in the same device.

What is the ground state of $\mathcal H_1$ in this regime? Particles hop only to empty neighboring sites and never pass each other, so that $\mathcal H_1$ conserves the color order. Only $\mathcal H_2$ and $\mathcal H_3$ can change it, through the color exchange $J_{\perp,i}$ and the hops with color exchange of $\mathcal H_3$, on the time scale $\hbar/\tilde J_\perp\approx 6~\mu{\rm s}$ at the operating point of Ref.~\cite{Kim_2026}, where $\tilde J_\perp$ is the color exchange of the color chain defined below, and much longer at smaller $t$. For a given color order, $\mathcal H_1$ describes a chain of spinless hard-core particles, in which only consecutive particles of the same color interact. A repulsive interaction ($\chi>0$) then selects the alternating order $rbrb\cdots$, in which the interaction never acts: the particles move exactly as free fermions. An attractive interaction ($\chi<0$) selects instead the order $r\cdots r\,b\cdots b$, with a single color change, since each additional change removes an attractive bond. Each block is then a chain of spinless particles with hopping $t$ and nearest-neighbor interaction $\chi$, equivalent to an XXZ spin chain, with spin up on occupied and down on empty sites, and anisotropy $\chi/(2t)$~\cite{Giamarchi_2004}. For $\chi<-2t$, in its ferromagnetic regime, the particles of each color condense into a single droplet. The red and blue droplets do not bind, because $\mathcal H_1$ contains no interaction between opposite colors. For the same reason, the chain has no analog of the Luther-Emery liquid of spin-1/2 fermions with an attractive interaction, in which particles of opposite spins pair and the spin excitations become gapped~\cite{Luther_1974,Gao_2007}. Here, particles of opposite colors neither attract each other nor share a site, and an attraction between particles of the same color separates the colors instead of pairing them. The color excitations of the device are gapped as well, as we show below, but because the colors separate.

Figures~\ref{fig:phases}(b)--(d) show the three phases, calculated by the density-matrix renormalization group (DMRG)~\cite{White_1992,Schollwoeck_2005,ITensor_2022} on a chain of $64$ sites, after comparing the lowest states of the candidate color orders. At $\chi=-t$, each additional color change costs about $0.33|\chi|$. At the operating point of Ref.~\cite{Kim_2026}, the terms that change the color order are much smaller than $|\chi_{i,\alpha}|$ (see below). These phases require chains of at least $10$--$20$ sites, in which single-shot snapshots of all transmons would reveal the color order and the droplets directly. On the four sites of the present device, minimal versions are already accessible: two particles of the same color bind for a strong attraction, while a red and a blue particle do not.

{\color{blue}{\it Luttinger liquids and color waves.}}---The authors of Ref.~\cite{Kim_2026} end their work by suggesting that additional ZZ couplings could turn the chain into a paraparticle Luttinger liquid, and that more exotic, possibly nonlocal interactions could give rise to color waves~\cite{Kim_2026,Salinel_2026}. Our Hamiltonian allows us to discuss both points for chains built from the device (Sect.~\ref{sec:SMcolor} of the SM). In a 1D liquid of particles with two internal states, the low-energy excitations are, in general, collective sound waves of two kinds~\cite{Giamarchi_2004}: density waves, in which the total density oscillates, and color waves, in which the densities of the two colors oscillate out of phase, as, e.g., in the case of the acoustic plasmon in a two-component electron system~\cite{Santoro_1988}. Each collective mode has its own velocity, $u_{\rm c}$ and $u_{\rm col}$, and its own Luttinger parameter $K_{\rm c}$ and $K_{\rm col}$, which fixes how correlations decay with distance. If $u_{\rm col} \neq u_{\rm c}$, a local perturbation that couples to both modes splits into two wave packets that move apart, as in the spin-charge separation of electrons in 1D~\cite{Giamarchi_2004,Polini_2007}.

Density waves are gapless already in $\mathcal H_1$, for both signs of $\chi$, except in the droplet phase, $\chi<-2t$. No additional coupling is therefore needed to obtain a Luttinger liquid in the density channel. For a given color order, the particles move as spinless hard-core particles. In the alternating order they are free fermions, with Luttinger parameter $K_{\rm c}=1$ and velocity $u_{\rm c}=2ta\sin(\pi n)/\hbar$, where $a$ is the distance between neighboring sites and $n$ the number of particles per site. At $t/h=1.75~{\rm MHz}$ and $n=1/2$, $u_{\rm c} \approx 22~{\rm sites}/\mu {\rm s}$. In the color-separated order, selected by the attraction of the device, each block is the XXZ chain with anisotropy $\chi/(2t)$ discussed above, which, for the static interaction of the device, gives $u_{\rm c}\approx 20~{\rm sites}/\mu {\rm s}$ and $K_{\rm c} \approx1.09$~\cite{Giamarchi_2004}. ZZ couplings between all neighboring transmons would add an interaction that depends only on the total occupations $n_i$, and would change $K_{\rm c}$ also in the alternating order, as in the models of Ref.~\cite{Schuricht_PRL_2026}.

Colors, however, behave very differently. Since $\mathcal H_1$ conserves the color order, the color of the $k$-th particle from the left never changes. A local change of color does not spread: it is simply carried along by the particle that holds it, and color waves have zero velocity. At $\chi=0$, all the $N!/(N_r!N_b!)$ color orders with $N_r$ red and $N_b$ blue particles are degenerate, exactly like the spin configurations of electrons with an infinite on-site repulsion~\cite{Ogata_1990}, whose physics at low but finite temperature is that of the spin-incoherent Luttinger liquid~\cite{Fiete_2007}. A nonzero $\chi$ selects one order (Fig.~\ref{fig:phases}), but does not set the colors in motion.

Could color waves be found, instead, in the paraparticle operators? The bosonized theory of Ref.~\cite{Salinel_2026} describes color waves through the densities $\psi^\dagger_{i,\alpha}\psi_{i,\alpha}$, and predicts that interactions make them propagate with a velocity different from that of density waves. For the paraparticles of Ref.~\cite{Kim_2026}, however, the JW string of Eq.~\eqref{eq:string} implies  
\begin{equation}\label{eq:flavor}
\psi^\dagger_{i,\alpha}\psi_{j,\alpha}=\mathcal P_\alpha\sum_\gamma\psi^\dagger_{i,\gamma}\psi_{j,\gamma}~,
\end{equation}
where $\mathcal P_\alpha$ projects onto the states in which the leftmost particle has color $\alpha$, and vanishes on the vacuum (Sect.~\ref{sec:SMcolordens} of the SM). The paraparticle color density, $\psi^\dagger_{i,r}\psi_{i,r}-\psi^\dagger_{i,b}\psi_{i,b}=(\mathcal P_r-\mathcal P_b)n_i$, is therefore the total density multiplied by a sign that no density-density interaction can change. Collective waves of the paraparticle color density are therefore density waves. Waves of color must be waves of the color order, and only $\mathcal H_2$ and $\mathcal H_3$ can produce them. 

Since $\mathcal H_2$ and $\mathcal H_3$ are much smaller than $\mathcal H_1$, their effect on the colors can be described by an effective chain for the colors alone, which we call the \emph{color chain}. This chain follows from the Born-Oppenheimer approximation for molecules, with the charges of the particles in the role of the electrons and their colors in the role of the ions. The particles hop on the time scale $\hbar/t\approx0.09~\mu{\rm s}$ at $t/h=1.75~{\rm MHz}$. The color order, instead, changes only through $\mathcal H_2$ and $\mathcal H_3$, on a much longer time scale: in the color chain defined below, the coupling that exchanges the colors of neighboring particles, $\tilde J_\perp$, is about sixty-five times smaller than $t$, which gives $\hbar/\tilde J_\perp\approx6~\mu{\rm s}$. As the electrons adapt instantly to the positions of the ions, the particles move as if the colors were frozen. As the ions move in the energy landscape created by the electrons, the colors feel couplings averaged over the motion of the particles. This is the regime studied by Ogata and Shiba for electrons with an infinite on-site repulsion~\cite{Ogata_1990}, in which the wavefunction is the product of a charge part, that of free spinless fermions, and a spin part, which depends only on the order of the particles. Labeling the particles from left to right, their colors form a chain of $N$ spins $1/2$, with spin up for red and down for blue so that $S^+_\ell$ turns the color of the $\ell$-th particle from blue to red. Averaging $\mathcal H$ over the positions of free fermions at filling $n$ gives, for this chain (Sect.~\ref{sec:SMprojection} of the SM),
\begin{equation}
\mathcal H_{\rm col}=\sum_\ell\left[\tilde J_\perp(S^+_\ell S^-_{\ell+1}+{\rm H.c.}) + \tilde J_zS^z_\ell S^z_{\ell+1}\right]~,
\label{eq:Hcolor}
\end{equation}
plus a uniform field, which is a trivial constant because the numbers of red and blue particles are conserved, and much smaller terms of longer range. Each coupling, marked by a tilde to distinguish it from those of $\mathcal H$, is a sum of interactions of $\mathcal H$, weighted by the probability of the configuration on which they act. For the terms of $\mathcal H_1$ and $\mathcal H_2$, and for couplings that are uniform along the chain ($\chi_{i,\alpha}=\chi_\alpha$, $\delta\chi_{i,\alpha}=\delta\chi_\alpha$, and so on), we find
\begin{align}
\tilde J_z={}&p\,(\chi_r+\chi_b+\delta\chi_r+\delta\chi_b-V^{rb}-V^{br})\nonumber\\
&+2p'\,(T^{rr}+T^{bb}-C^r-C^b)~,\nonumber\\
\tilde J_\perp={}&p\,J_\perp+p'\,(T^{rb}+T^{br})~,
\label{eq:Jtilde}
\end{align}
where $p=n-\sin^2(\pi n)/(\pi^2n)\approx0.30$ is the probability that two consecutive particles sit on neighboring sites, and $p'=\sin^2(\pi n)/(\pi^2n)-\sin(2\pi n)/(2\pi)\approx0.20$ is the weight of a hop across an occupied site, which includes the sign of the JW string. In the hops $T^{rb}$ and $T^{br}$, a particle overtakes one of the other color, so the color order changes. For the coefficients used here, the correlated hops dominate the transverse exchange generated by $\mathcal H_1+\mathcal H_2$. At $t/h=1.75~{\rm MHz}$ they contribute $2.18~{\rm kHz}$ to $\tilde J_\perp/h \approx 2.81~{\rm kHz}$. The direct exchange contributes only $0.62~{\rm kHz}$, because its coefficients on the two bonds of the device have opposite signs and partially cancel upon averaging. $\mathcal H_3$ contains hops of one particle that depend on the occupation of another site. In some of them, the moving particle exchanges its color with that of the occupied site, with amplitudes of about $h\times19~{\rm kHz}$ (Table~\ref{tab:mit}), larger than $J_{\perp,i}$ because the two levels of the doublet add in them instead of canceling (Sect.~\ref{sec:SMcubic} of the SM). Together with the hops of $\mathcal H_3$ that keep the colors, these processes produce, after the rotation $S^\pm_\ell\to(-1)^\ell S^\pm_\ell$, an almost isotropic ferromagnetic coupling between the colors of neighboring particles, which dominates the color exchange. At $t/h=1.75~{\rm MHz}$, $\tilde J_\perp/h \approx 26.7~{\rm kHz}$, instead of $2.8~{\rm kHz}$ with $\mathcal H_1+\mathcal H_2$ only, and $\tilde J_z/h \approx - 266~{\rm kHz}$ at the average static interaction of the device, $\chi/h \approx -0.47~{\rm MHz}$.

The chain~\eqref{eq:Hcolor} has gapless color waves only if $|\tilde J_z|<2|\tilde J_\perp|$~\cite{Giamarchi_2004}. At the static interaction of the device, $\tilde J_z/(2\tilde J_\perp)\approx -5.0$, so that the color chain is an easy-axis ferromagnet. In color language this means that the colors separate, as in Fig.~\ref{fig:phases}(c), and color waves are gapped. Flipping one color inside a separated region costs $|\tilde J_z|-2\tilde J_\perp\approx h\times 0.21~{\rm MHz}$. The idealized chain at the parameters of the device therefore does not host a two-component Luttinger liquid in the sense that its density waves are gapless while its color waves are gapped.

\begin{figure}[t]
\footnotesize
\begin{overpic}[width=\columnwidth]{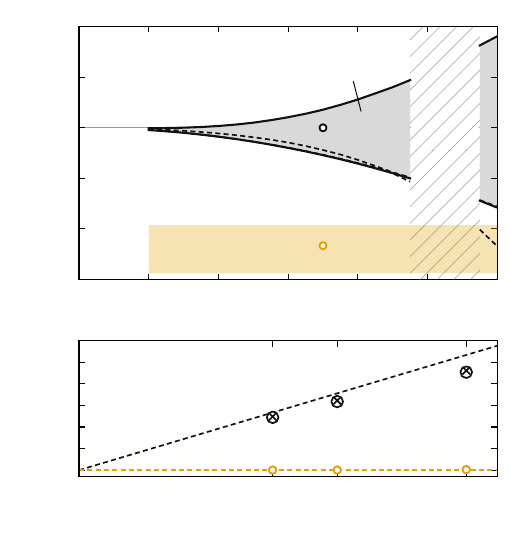}
\input{figures/colour_v46_labels.tex}
\end{overpic}
\caption{Color waves in the idealized chain. (a) The shaded area denotes the region $|\tilde J_z|<2|\tilde J_\perp|$ of parameter space where the color chain, Eq.~\eqref{eq:Hcolor}, has gapless color waves at filling $n=1/2$, plotted as a function of the hopping $t$ and static interaction $\chi \equiv \chi_{i,r}=\chi_{i,b}$. The edges of the region are either calculated with the complete Hamiltonian (solid lines) or with $\mathcal H_1+\mathcal H_2$ only (dashed lines). Below the region the colors separate. Above it they alternate, and in both cases color excitations are gapped. The orange band shows the range of static interactions spanned by the device of Ref.~\cite{Kim_2026}. The hatched band is an excluded near-resonant interval where our perturbative approach either breaks down or becomes unreliable~\cite{Note_resonance}. (b) Energy needed to polarize the colors, $E_2=E(N/2+1,N/2-1)+E(N/2-1,N/2+1)-2E(N/2,N/2)$, where $E(N_r,N_b)$ is the ground-state energy calculated on open chains of $L=2N$ sites, at $t/h=1.75~{\rm MHz}$. Circles: results based on DMRG~\cite{White_1992,Schollwoeck_2005,ITensor_2022} applied to the idealized chain, Eq.~\eqref{eq:Hid}, at the two points marked in (a), $\chi=0$ (black) and the device average $\chi/h \approx - 0.47~{\rm MHz}$ (orange). Crosses: exact diagonalization of the color chain at $\chi=0$, with all its couplings, on open chains of $N$ sites. Dashed lines: the Luttinger-liquid prediction $E_2=\pi\hbar u_{\rm col}n/(K_{\rm col}aN)$ for the gapless chain at $\chi=0$~\cite{Note_E2} (black) and $E_2=0$ for separated colors at the device point (orange).}
\label{fig:colour}
\end{figure}

Gapless color waves require a much weaker static attraction. Since $\tilde J_z$ contains $p(\chi_r+\chi_b)$, they appear for $-0.11\lesssim\chi/h\lesssim0.07~{\rm MHz}$ at $t/h=1.75~{\rm MHz}$, with $\chi_{i,r}=\chi_{i,b}=\chi$, keeping the drive-generated coefficients fixed [Fig.~\ref{fig:colour}(a)]. At the lower edge, the static attraction compensates the repulsion between particles of the same color generated by the drives. The region widens as $t$ grows, but remains far from the static interaction of the device~\cite{Note_resonance}. At $\chi=0$, the contributions of $\mathcal H_1+\mathcal H_2$ and of $\mathcal H_3$ to $\tilde J_z$ largely cancel, and the anisotropy is $\tilde J_z/(2\tilde J_\perp)\equiv\cos(\gamma) \approx 0.20$, i.e.~$\gamma\approx 0.43\pi$, in the standard parametrization of the XXZ chain~\cite{Giamarchi_2004}. The color chain is therefore in its gapless regime, with a moderate anisotropy. The exact solution of the chain then gives the velocity $u_{\rm col}$ and Luttinger parameter $K_{\rm col}$ of the color waves~\cite{Giamarchi_2004}:
\begin{align}\label{eq:us}
u_{\rm col}&=\frac{2\pi a\tilde J_\perp}{h\,n}\,\frac{\pi\sin\gamma}{\gamma}\approx 0.76~\frac{{\rm sites}}{\mu{\rm s}}~,\nonumber\\
K_{\rm col} &=\frac{\pi}{2(\pi-\gamma)}\approx 0.88~.
\end{align}
These values, and the edges of the window, are those of the nearest-neighbor color chain, i.e.~estimates from its XXZ part. The smaller terms of the projection (Sect.~\ref{sec:SMprojection} of the SM) shift them slightly. The factor $1/n$ converts distances along the chain of particles into distances along the chain of sites. Color waves are thus about thirty times slower than density waves. We have checked the color chain by using DMRG~\cite{White_1992,Schollwoeck_2005,ITensor_2022} for $\mathcal H_{\rm id}$ [Fig.~\ref{fig:colour}(b) and Sect.~\ref{sec:SMdmrg} of the SM]. At $\chi=0$, the energy needed to polarize the colors, which measures $u_{\rm col}/K_{\rm col}$~\cite{Note_E2}, decreases as $1/N$ and agrees with that of the color chain within $1.7\%$ on chains of up to $32$ sites, whereas at the static interaction of the device it nearly vanishes, as expected for a ferromagnet.

Reaching this regime requires suppressing the static ZZ coupling between neighboring transmons of the same color by a factor of about four, without disturbing the activated hopping. Static ZZ couplings are routinely canceled in superconducting processors, for example by off-resonant drives~\cite{Mitchell_2021}, which would require a new calibration of the hopping~\cite{Note_ZZ}. In a longer ladder, the two kinds of waves could then be launched by a local density or color perturbation and followed with single-shot snapshots of all transmons, which are already available in the present device~\cite{Kim_2026}, reading the colors along the sequence of particles~\cite{Hilker_2017,Vijayan_2020}. On twenty sites, a density wave crosses the chain in about $1~\mu{\rm s}$, a color wave in about $26~\mu{\rm s}$. This time scale sets two further conditions. First, at filling $n=1/2$, the ten particles must all survive for this time. Since each of them can decay independently, this requires energy relaxation times of the transmons well above $10 \times 26~\mu{\rm s}\approx0.3~{\rm ms}$. Such relaxation times are challenging and require careful fabrication and materials engineering, but they have been reached, up to about $1.7~{\rm ms}$, in state-of-the-art transmons~\cite{Place_2021,Bal_2024,Bland_2025}. Second, slow fluctuations of the transmon frequencies act on the colors as a random field, and must remain small compared with $\tilde J_\perp/h\approx26.7~{\rm kHz}$. Finally, the colors must be prepared at an effective temperature~\cite{Note_Teff} $k_{\rm B}T\ll\tilde J_\perp$. For $\tilde J_\perp\ll k_{\rm B}T\ll t$, the color orders remain thermally disordered and the chain behaves as a spin-incoherent Luttinger liquid~\cite{Fiete_2007}, with no coherent color waves.

{\color{blue}{\it Summary and outlook.}}---In summary, we have derived from a circuit model of the device of Ref.~\cite{Kim_2026} the effective many-body Hamiltonian of interacting paraparticles, treating the static couplings between the transmons exactly and the couplings activated by the drives up to third order. Besides the static attraction between particles of the same color, virtual double occupations generate interactions between particles of opposite colors, color exchange, and correlated hops across occupied sites, all with amplitudes fixed by the circuit model of the device. These processes generate phase shifts beyond the static ZZ description. We have compared their consequences with the measured exchange phases and with an exact simulation of the driven circuit, which follows the calibration protocol and the Ramsey sequence of the experiment. For a red and a blue paraparticle, the exact phase and the data grow with $t$, with the same sign and comparable slopes, whereas for a blue and a red paraparticle the exact simulation does not reproduce the measured growth. An encoded phase shift, defined relative to the calibrated one-body dynamics, shows that the interactions shift the phase of paraparticles of opposite colors, where the static ZZ model gives none. The published data also contain small offsets for opposite colors and, for equal colors, discrepancies of up to $0.07\pi$, at intermediate hopping for two red particles and at large hopping for two blue ones, for which decoherence, the idle neighboring transmons, residual thermal populations, and the uncertainty of the calibration are plausible, but not established, causes~\cite{Kim_private}. We have then shown that a device of the same design, simply operated at a smaller hopping, reaches a regime in which the static interaction dominates and the ground state of the two-color chain is an alternating color configuration of free particles, a color-separated liquid, or a pair of color droplets, depending on the sign and strength of $\chi/t$. In this regime the color order is frozen by $\mathcal H_1$ and changes only through the small terms of $\mathcal H_2$ and $\mathcal H_3$, whose size can be tuned by the detuning within each rung. Longer ladders would therefore allow the study of the slow dynamics of the color order, on top of the fast motion of the particles. The density waves of this chain form a Luttinger liquid already in the static model, whereas the paraparticle color densities are the total density multiplied by a sign that the static model conserves, and color waves are produced only by the virtual processes. In an idealized longer chain with the parameters of the present device, they are gapped, because the static attraction makes the color chain an easy-axis ferromagnet. If the static ZZ coupling is reduced below about $h\times0.1~{\rm MHz}$, color waves become gapless and travel about thirty times more slowly than density waves, so that the chain is expected to become a two-component Luttinger liquid with a strong separation of charge and color. More generally, our results show that superconducting simulators of paraparticles are naturally interacting systems, whose interactions can be tuned by the blockade gap, the hopping amplitude, and the detuning between neighboring transmons, the exact same knobs that define the encoding.

{\color{blue}{\it Acknowledgements.}}---I am indebted to Max Hays for introducing me to paraparticles and the superconducting analog simulator during a recent visit to MIT. I am really grateful to G.~Kim and M.~Hays for answering my questions on the experiment and for sharing the circuit parameters of the device. The author conceived and directed this work and checked all its stages. The large language models Claude Opus 5.5 Extra (Anthropic) and GPT-6 Astra Light (OpenAI) assisted with the analytical derivations and the preparation of the manuscript, and were used for the numerical calculations and the analysis of the published experimental data. While this work was being finalized, we became aware of Ref.~\cite{Giridhar_2026}, which shows that free paraparticles, described in our notation by the hopping term alone of the idealized Hamiltonian, i.e.~Eq.~(\ref{eq:Hid}) with $\chi=0$ and $\bar{\mathcal H}_2=\bar{\mathcal H}_3=0$, form a ``flavor-incoherent'' Luttinger liquid, consistent with the degeneracy of all color orders that we find in this limit.

\clearpage
\onecolumngrid
\setcounter{equation}{0}
\setcounter{table}{0}
\setcounter{figure}{0}
\setcounter{section}{0}
\setcounter{secnumdepth}{2}
\renewcommand{\theequation}{S\arabic{equation}}
\renewcommand{\thetable}{S\arabic{table}}
\renewcommand{\thefigure}{S\arabic{figure}}
\renewcommand{\thepage}{S\arabic{page}}
\renewcommand{\theHequation}{S.\arabic{equation}}
\renewcommand{\theHtable}{S.\arabic{table}}
\renewcommand{\theHsection}{S.\arabic{section}}
\renewcommand{\theHsubsection}{S.\arabic{section}.\arabic{subsection}}
\setcounter{page}{1}
\pdfbookmark[0]{Supplemental Material}{supplemental}
\begin{center}
{\large\bfseries Supplemental Material for\\[3pt]
``Beyond ideal paraparticles in superconducting circuits''}\par
\medskip Marco Polini
\end{center}
\setlength{\abovedisplayskip}{8pt plus 2pt minus 2pt}
\setlength{\belowdisplayskip}{8pt plus 2pt minus 2pt}
\setlength{\textfloatsep}{12pt plus 2pt minus 2pt}
\setlength{\floatsep}{12pt plus 2pt minus 2pt}

\section{The paraparticle chain in the device}
\label{sec:SMsite}
In this Section we review how the paraparticle chain is realized in the experiment of Ref.~\cite{SMKim_2026}, and add what our analysis needs, i.e.~the local and paraparticle operators, the static interaction and the activated hopping, the resonance conditions that prevent double occupation, the phases of the couplings, and the parameters of the device, together with the circuit model that we use in all our calculations (Sect.~\ref{sec:SMmodel}). The main text contains only a short summary of this construction.

\subsection{Units and notation}
\label{sec:SMnotation}
All Hamiltonians and couplings in this work are energies. Kim {\it et al.}~\cite{SMKim_2026} quote their hopping as an angular frequency, which we define as $J_{\rm MIT}$, and give $J_{\rm MIT}/(2\pi)$ in MHz. Introducing $\nu = J_{\rm MIT}/(2\pi)$, the two conventions are related by
\begin{equation}
 t=\hbar J_{\rm MIT}=h\nu~,\qquad
 \chi_{i,\alpha}=h\chi^{(f)}_{i,\alpha}~,\qquad
 g_i=h g_i^{(f)}~.
 \label{eq:units}
\end{equation}
where the superscript $(f)$ denotes ordinary frequencies (not angular frequencies). For example, $\nu=1.75~{\rm MHz}$ means $t=h\times1.75~{\rm MHz}$. In the tables we quote energies divided by $h$.  When an index is dropped, as for the anharmonicity $A$ of the main text, the quantity is taken to be the same on all sites and for both colors. A quantity defined on a bond, such as $\kappa_{i,\alpha}$, $t_{i,\alpha}$, $\chi_{i,\alpha}$, $\delta\chi_{i,\alpha}$, $V_i^{rb}$, or $J_{\perp,i}$, carries the index $i$ of the left site of the bond $(i,i+1)$.

\subsection{The rung and the local operators}
\label{sec:SMalgebra}
Each site $i$ is a rung of two transmons, a red and a blue one, coupled by a static exchange interaction $g_i$ [Fig.~\ref{fig:device}(b)]. A transmon~\cite{SMKoch_2007} is essentially an anharmonic oscillator with levels $E_0<E_1<E_2<E_3<\dots$. The paraparticle site is built from the three lowest levels. With three particles, however, virtual processes can bring three excitations onto the same transmon, which then reaches its third excited level. The circuit model discussed in Sect.~\ref{sec:SMmodel}, from which all our calculations start, keeps this level. It enters directly the exact simulation of the six transmons of the three-site exchange chain, and the effective Hamiltonian $\mathcal H$ indirectly, only through its three-particle coefficients, i.e.~the static three-particle interactions in $\Delta\mathcal H_{\rm static}$ (Sect.~\ref{sec:SMstatic}) and the three-particle terms of $\mathcal H_3$ (Sect.~\ref{sec:SMcubic}). 
A ``particle'' of color $\alpha$ on site $i$ is a single excitation of transmon $(i,\alpha)$, with bare transition energy $\epsilon_{i,\alpha}=(E_1-E_0)_{i,\alpha}$ and anharmonicity
\begin{equation}
 A_{i,\alpha} \equiv \underbrace{(E_1-E_0)_{i,\alpha}}_{\epsilon_{i, \alpha}} - (E_2-E_1)_{i,\alpha}>0~.
 \label{eq:anharmonicity}
\end{equation}
The anharmonicity is positive because the $1\to2$ transition of a transmon costs less energy than its $0\to1$ transition. In the transmon regime, $A\simeq E_{\rm C}$, where $E_{\rm C}=e^2/(2C_\Sigma)$  is the charging energy~\cite{SMKoch_2007}. In the device, $A_{i,\alpha}\sim h\times240~{\rm MHz}$~\cite{SMKim_2026}. As we will see below, having two particles of the same color $\alpha$ on the same site---a process that would require the second excited state at energy $(E_2)_{i,\alpha}$---is prevented by the large $A_{i,\alpha}$. Keeping a red and a blue particle apart requires a further ingredient, and this is what fixes the operating point of the device. Kim et al.~\cite{SMKim_2026} tune the frequency of the blue transmon of each rung until the detuning between the two transmons equals the anharmonicity of the red one, $\epsilon_{i,r}-\epsilon_{i,b}=A_{i,r}$. In practice, they locate this point by sweeping the blue frequency and maximizing the measured blockade~\cite{SMKim_2026}. At this point the doubly excited state $|11\rangle_i$, with one excitation on each transmon, has the same energy as $|20\rangle_i$, in which the red transmon is doubly excited. The coupling $g_i$ then mixes these two states completely, and splits them into a doublet, which lies at an energy $\zeta_i\simeq\sqrt2\,g_i$ above and below that of two separated particles. Away from this point the two states would be only weakly mixed, and the energy cost would be much smaller. The gap $\zeta_i/h=17.1$--$22.4~{\rm MHz}$~\cite{SMKim_2026} is what prevents a red and a blue particle from sitting on the same site. The single excitations of the two transmons, instead, are detuned by $A_{i,r}\gg g_i$ and are only slightly mixed, so that the two colors are $|r\rangle_i\simeq|10\rangle_i$ and $|b\rangle_i\simeq|01\rangle_i$. The equality between the detuning within a rung and the anharmonicity, both $\sim h\times240~{\rm MHz}$, is therefore not a coincidence, but the defining condition of a paraparticle site.

Once double occupation is excluded, each rung becomes a single site with three states: the vacuum $|0\rangle_i$ and the two colors $|r\rangle_i$ and $|b\rangle_i$. We define the operator $b^\dagger_{i,\alpha}=|\alpha\rangle_i\langle0|_i$, which creates a particle of color $\alpha=r,b$ on the empty site $i$, and the operator $n_{i,\alpha}=b^\dagger_{i,\alpha}b_{i,\alpha}$, which is the projector onto $|\alpha\rangle_i$, i.e.~the number ($0$ or $1$) of particles of color $\alpha$ on site $i$. These operators commute on different sites and obey the constraint $n_{i,r}+n_{i,b} \leq \openone_i$. Their relation to the paraparticle operators is given in Sect.~\ref{sec:SMpara}. Kim et al.~\cite{SMKim_2026} describe each site as a three-level system and use the operators $\sigma^\pm_{i,\alpha}$. Our local operators are the same, $b^\dagger_{i,\alpha}=\sigma^+_{i,\alpha}$ and $b_{i,\alpha}=\sigma^-_{i,\alpha}$.

Because the two colors share the same vacuum, the operators of the main text obey, on each site,
\begin{align}
 b^\dagger_{i,\alpha}b^\dagger_{i,\beta}&=0~,\qquad
 b_{i,\alpha}b^\dagger_{i,\beta}=\delta_{\alpha\beta}(\openone-n_i)~,\nonumber\\
 b^\dagger_{i,\alpha}b_{i,\beta}&=|\alpha\rangle_i\langle\beta|_i~.
 \label{eq:localalgebra}
\end{align}
These relations cannot be reproduced by two independent bosonic modes.

\subsection{Paraparticle operators}
\label{sec:SMpara}
The paraparticle operators are obtained from the local ones by attaching a string, which acts on the colors of all the particles to the left. Following Eqs.~(S30)--(S35) of the Supplemental Material of Ref.~\cite{SMKim_2026}, we define the color-space matrix with operator entries
\begin{align}
 [T_k]_{\alpha\beta}&=\delta_{\alpha\beta}(\openone-n_k)
 -b^\dagger_{k,\alpha}b_{k,\beta}~,\nonumber\\
 \psi^\dagger_{i,\alpha}&=\sum_\beta[T_1\cdots T_{i-1}]_{\alpha\beta}
 b^\dagger_{i,\beta}~.
 \label{eq:string}
\end{align}
For $i=1$ the product is the identity in color space. Each occupied site in the string supplies a minus sign and transfers the color index, and the matrix product yields the exchange algebra of Eq.~(1) of Ref.~\cite{SMKim_2026},
\begin{align}
 \psi^\dagger_{i,\alpha}\psi^\dagger_{j,\beta}
 &=-\psi^\dagger_{j,\alpha}\psi^\dagger_{i,\beta}~,\nonumber\\
 \psi_{i,\alpha}\psi^\dagger_{j,\beta}
 &=\delta_{\alpha\beta}\left(\delta_{ij}\openone-
 \sum_\gamma\psi^\dagger_{j,\gamma}\psi_{i,\gamma}\right)~,
 \label{eq:paraalgebra}
\end{align}
together with their Hermitian conjugates. Unlike the fermionic case, the first relation exchanges the site indices without exchanging the color slots: this is the matrix-valued exchange rule realized by the experiment. It also implies $\psi^\dagger_{i,\alpha}\psi^\dagger_{i,\beta}=0$ for all colors. Of course, the individual transmons do not themselves acquire exotic exchange statistics: the circuit emulates the paraparticle algebra through this operator mapping. The total density and the hopping between neighboring sites take the same form in the two languages,
\begin{align}
 \sum_\alpha\psi^\dagger_{i,\alpha}\psi_{i,\alpha}&=n_i~,\nonumber\\
 \sum_\alpha\psi^\dagger_{i,\alpha}\psi_{i+1,\alpha}
 &=\sum_\alpha b^\dagger_{i,\alpha}b_{i+1,\alpha}~,
 \label{eq:mapobservables}
\end{align}
so that the hopping term in the Hamiltonian $\mathcal H_1$ in Eq.~(\ref{eq:H1}) is quadratic in paraparticle operators. On states created in increasing site order, the local colors coincide with the ordered sequence of paraparticle colors. This is why the local occupations $n_{i,\alpha}$ have a simple interpretation in terms of the color order, even though $b^\dagger_{i,\alpha}$ is not the paraparticle creation operator $\psi^\dagger_{i,\alpha}$, and $n_{i,\alpha}$ is not equal to $\psi^\dagger_{i,\alpha}\psi_{i,\alpha}$.

\subsection{Static interaction and activated hopping}
\label{sec:SMstatic}
The static interaction $\chi_{i,\alpha}$ and the hopping $t$ have the same microscopic origin, i.e.~the capacitive coupling $\kappa_{i,\alpha}$ between the neighboring transmons $(i,\alpha)$ and $(i+1,\alpha)$ on the same leg. This should not be confused with the coupling $g_i$ within a rung. 
Neighboring transmons on the same leg are detuned by $\Delta^{\rm leg}_{i,\alpha} \equiv \epsilon_{i,\alpha}-\epsilon_{i+1,\alpha}$, which is much larger than $\kappa_{i,\alpha}$. They cannot exchange a real excitation, but virtual transfers shift the energy of a pair of excitations. To second order in $\kappa_{i, \alpha}$, the conditional energy shift, or static ZZ interaction, $\chi_{i,\alpha}=E_{11}-E_{10}-E_{01}+E_{00}$, where $E_{nm}$ is the eigenenergy of the coupled pair that is adiabatically connected to the uncoupled state $|n,m\rangle$ as $\kappa_{i,\alpha}$ is switched on, is
\begin{align}
 \chi_{i,\alpha}\simeq2|\kappa_{i,\alpha}|^2
 \left[\frac{1}{A_{i,\alpha}-\Delta^{\rm leg}_{i,\alpha}}
 +\frac{1}{A_{i+1,\alpha}+\Delta^{\rm leg}_{i,\alpha}}\right]~.
 \label{eq:staticchi}
\end{align}
The two terms describe virtual transitions from $|1,1\rangle$ to $|2,0\rangle$ and to $|0,2\rangle$, where the two entries now refer to the two neighboring transmons on the same leg. The single-excitation shifts cancel in the combination $\chi$. Eq.~\eqref{eq:staticchi} holds if the coupling is small compared with the detuning and with both double-excitation detunings. For equal anharmonicities $A$, it reduces to $\chi\simeq-4|\kappa|^2A/[(\Delta^{\rm leg})^2-A^2]$, which is attractive for $|\Delta^{\rm leg}|>A$, precisely as it happens at the operating points of Ref.~\cite{SMKim_2026}. The sign may change when the detuning is reduced, and the expansion fails close to a vanishing denominator. In Eq.~(\ref{eq:H1}) of the main text we use the values of $\chi_{i,\alpha}$ calculated by Kim et al.~\cite{SMKim_2026} for their device (Table S5 of that work):
\begin{align}
 (\chi_{1,r},\chi_{2,r})/h&=(-0.491,-0.575)~{\rm MHz}~,\nonumber\\
 (\chi_{1,b},\chi_{2,b})/h&=(-0.413,-0.385)~{\rm MHz}~.
 \label{eq:SMchi}
\end{align}
The exact diagonalization of the static Hamiltonian of the six transmons of our circuit model (Sect.~\ref{sec:SMmodel}) gives the correction $\Delta\mathcal H_{\rm static}$ of Eq.~\eqref{eq:H1}, whose explicit form we give at the end of this Section.

Real hopping is activated by modulating the frequency of one transmon of the bond. For a sinusoidal modulation, the resonant sideband of the coupling gives~\cite{SMKim_2026}
\begin{equation}
 t_{i,\alpha}\simeq\kappa_{i,\alpha}\, J_1(\Omega_{i,\alpha}/\xi_{i,\alpha})~,
 \label{eq:activatedt}
\end{equation}
up to the drive phase. Here, $\Omega_{i,\alpha}$ is the amplitude of the modulation (an angular frequency), $\xi_{i,\alpha}=|\Delta^{\rm leg}_{i,\alpha}|/\hbar$ its frequency, and $J_1$ the Bessel function of the first kind of order one. Indeed, if the frequency of transmon $(i+1,\alpha)$ is modulated as $\bar\epsilon_{i+1,\alpha}/\hbar+\Omega_{i,\alpha}\cos(\xi_{i,\alpha}\tau+\varphi_{i,\alpha})$, where $\tau$ is the time, the coupling $\kappa_{i,\alpha}b^\dagger_{i,\alpha}b_{i+1,\alpha}$ acquires, in the frame rotating with the two transmons, the factor
\begin{equation}
\exp[i\Delta^{\rm leg}_{i,\alpha}\tau/\hbar-i(\Omega_{i,\alpha}/\xi_{i,\alpha})\sin(\xi_{i,\alpha}\tau+\varphi_{i,\alpha})]=\sum_mJ_m(\Omega_{i,\alpha}/\xi_{i,\alpha})\exp[i(\Delta^{\rm leg}_{i,\alpha}/\hbar-m\xi_{i,\alpha})\tau-im\varphi_{i,\alpha}]~.
\end{equation}
In writing the previous equation we have used the Jacobi-Anger expansion, $e^{-ix\sin\theta}=\sum_{m=-\infty}^{+\infty}J_m(x)\,e^{-im\theta}$ for real $x$ and $\theta$, where $J_m$ is the Bessel function of the first kind of order $m$. Here, $x=\Omega_{i,\alpha}/\xi_{i,\alpha}$ and $\theta=\xi_{i,\alpha}\tau+\varphi_{i,\alpha}$.

For $\Delta^{\rm leg}_{i,\alpha}>0$, only the term $m=1$ is static, which gives Eq.~\eqref{eq:activatedt} with the phase $e^{-i\varphi_{i,\alpha}}$. All the others oscillate at multiples of $\xi_{i,\alpha}$ and average out. This is Eq.~(S20) of Ref.~\cite{SMKim_2026}, where our $\kappa_{i,\alpha}$ is called $g$. For $\Delta^{\rm leg}_{i,\alpha}<0$, the term $m=-1$ is static instead, and its sign is absorbed in the phases of the operators. The other sidebands, $m\neq1$, are off resonance. We include them in our calculation, together with the sidebands of every other coupling of a modulated transmon, including the rung coupling $g_i$. The sideband $m=0$ multiplies the static coupling by $J_0(\Omega_{i,\alpha}/\xi_{i,\alpha})$, and therefore reduces the static interaction while the drives are on. This reduction is part of $\delta\chi_{i,\alpha}$ in Eq.~\eqref{eq:H2} of the main text (Sect.~\ref{sec:SMshift}). 

Equation~\eqref{eq:activatedt} assumes that the frequency of the transmon is modulated sinusoidally, with constant amplitude. In the actual experiment, the drives are sinusoidal \emph{flux} modulations of one transmon of each bond (Sect.~S2\,E of Ref.~\cite{SMKim_2026}), applied as rectangular pulses, i.e.~with constant amplitude and switched on and off abruptly~\cite{SMKim_private}. Since the frequency of a transmon depends nonlinearly on the flux, Eq.~\eqref{eq:SMflux}, the resulting frequency modulation is not purely sinusoidal (Sect.~S2\,E of Ref.~\cite{SMKim_2026}). It also contains harmonics of the modulation frequency and shifts the average frequency of the transmon (Sect.~\ref{sec:SMmodel}). Equation~\eqref{eq:activatedt} is therefore only an estimate, and we do not use it to set the drives. We calibrate their frequencies and amplitudes with the published protocol of the experiment (Sect.~\ref{sec:SMcalib}), and keep the full waveform, with its harmonics and the shift of the average frequency, in the circuit model.

In the experiment, $t/h$ ranges from $0.5$ to $3~{\rm MHz}$~\cite{SMKim_2026}. The drive is resonant with the transition $E_1-E_0$ of the receiving transmon. If this transmon already hosts a particle of the same color, the drive would have to excite its transition $E_2-E_1$, which is detuned by $A_{i,\alpha}\gg t$: two particles of the same color therefore never occupy the same site. For particles of opposite colors the detuning is $\zeta_i\gg t$.

The static correction of Eq.~\eqref{eq:H1} of the main text is, on the three-site exchange chain,
\begin{equation}
\Delta\mathcal H_{\rm static}=\sum_{i=1,2}\sum_{\alpha\beta}s^{\alpha\beta}_in_{i,\alpha}n_{i+1,\beta}+\sum_{\alpha\beta}s'^{\,\alpha\beta}n_{1,\alpha}n_{3,\beta}+\sum_{\alpha\beta\gamma}s^{\alpha\beta\gamma}n_{1,\alpha}n_{2,\beta}n_{3,\gamma}~,
\label{eq:dHstatic}
\end{equation}
where the coefficients are the connected static energies of the six transmons of our circuit model (Sect.~\ref{sec:SMmodel}), i.e.~the static energy of each configuration minus the static energies of its parts. The only exception is $s^{\alpha\alpha}_i$: the first line of Eq.~(\ref{eq:H1}) of the main text already contains the static interaction $\chi_{i,\alpha}$ of Kim et al., Eq.~\eqref{eq:SMchi}, so $s^{\alpha\alpha}_i$ is only the difference between our connected energy and $\chi_{i,\alpha}$. This difference, of $2$--$4~{\rm kHz}$, arises because the leg couplings are fitted to $\chi_{i,\alpha}$ on each row of three transmons alone (Sect.~\ref{sec:SMmodel}), while the full circuit also contains the rung couplings $g_i$. Table~\ref{tab:SMdHstatic} lists all the coefficients. As a check, the static energy of three particles of the same color is $-1.060~{\rm MHz}$ (red) and $-0.790~{\rm MHz}$ (blue), against $-1.065$ and $-0.797~{\rm MHz}$ calculated by Kim et al.~\cite{SMKim_2026}.

\begin{table}[tbp]
\caption{Coefficients of $\Delta\mathcal H_{\rm static}$, Eq.~\eqref{eq:dHstatic}, on the three-site exchange chain, divided by $h$, in kHz. They are obtained from the exact diagonalization of the static Hamiltonian of the six transmons, Eq.~\eqref{eq:SMmodel}, and do not depend on $t$.}
\label{tab:SMdHstatic}
\begin{ruledtabular}
\begin{tabular}{lrr@{\qquad\qquad}lr}
Pair coefficient & $i=1$ & $i=2$ & Coefficient & Value\\
\hline
$s^{rr}_i$ & $+2.10$ & $+2.66$ & $s'^{\,rr}$ & $+1.17$\\
$s^{bb}_i$ & $+3.60$ & $+3.60$ & $s'^{\,bb}$ & $+0.81$\\
$s^{rb}_i$ & $-3.14$ & $-3.83$ & $s'^{\,rb}$ & $-0.39$\\
$s^{br}_i$ & $-3.36$ & $-3.67$ & $s'^{\,br}$ & $+0.01$\\
\hline
Three-particle coefficient & & & & \\
\hline
$s^{rrr}$ & \multicolumn{2}{r}{$-0.28$} & $s^{bbb}$ & $+0.20$\\
$s^{rrb}$ & \multicolumn{2}{r}{$-1.46$} & $s^{bbr}$ & $-0.47$\\
$s^{brr}$ & \multicolumn{2}{r}{$+0.74$} & $s^{rbb}$ & $+0.37$\\
$s^{rbr}$ & \multicolumn{2}{r}{$0.00$} & $s^{brb}$ & $-0.01$\\
\end{tabular}
\end{ruledtabular}
\end{table}

\subsection{Phases of the couplings}
\label{sec:SMphases}
Each drive has its own phase, so that the hopping on bond $(i,i+1)$ of leg $\alpha$ is, in general, $t_{i,\alpha}=|t|e^{i\varphi_{i,\alpha}}$, with $\mathcal H_1\ni t_{i,\alpha}b^\dagger_{i,\alpha}b_{i+1,\alpha}+{\rm H.c.}$ On an open chain the transformation $b_{i,\alpha}\to e^{i\theta_{i,\alpha}}b_{i,\alpha}$, with $\theta_{i+1,\alpha}-\theta_{i,\alpha}=-\varphi_{i,\alpha}$, makes all the hopping amplitudes real. All the other couplings are then real as well. The static interactions are real, and every coefficient of $\mathcal H_2$ and $\mathcal H_3$ is a sum of products of hopping amplitudes, whose phases are removed by the same transformation, and of matrix elements of the rung Hamiltonian, which are real. In particular, a process that exchanges the colors of two particles, such as $J_{\perp,i}$, contains one hop on each leg, and its phase $\varphi_{i,r}-\varphi_{i,b}$ is removed together with those of the two hops. A phase that cannot be removed requires a closed chain. On a ring, the total phase of each color, $\Phi_\alpha=\sum_i\varphi_{i,\alpha}$, cannot be gauged away: it acts as a color-selective magnetic flux threading the ring, which a particle of color $\alpha$ feels when it goes around the ring, and which processes that exchange colors feel through $\Phi_r-\Phi_b$. Identical rungs, for which paths through the red and the blue drives of the same bond interfere, would also leave a phase. Neither occurs in the device of Ref.~\cite{SMKim_2026}.

\subsection{Parameters of the device}
\label{sec:SMparams}

Table~\ref{tab:SMinputs} lists the parameters of the three rungs of the exchange chain of Ref.~\cite{SMKim_2026} that we use in all our calculations, including those of the main text. They are inferred from the public device data of Ref.~\cite{SMKim_2026}. Frequencies in this table are ordinary frequencies, in MHz: $\nu=t/h=1.75~{\rm MHz}$, $g_i^{(f)}=g_i/h$, and $\eta_{i,\alpha}=A_{i,\alpha}/h>0$. The static interactions between neighboring sites calculated by Kim et al.~\cite{SMKim_2026}, which enter Eq.~(\ref{eq:H1}) of the main text, are given in Eq.~\eqref{eq:SMchi}. The anharmonicities in Table~\ref{tab:SMinputs} refer to the operating point of each transmon, \emph{not} to its ``sweet spot''. The sweet spot is the flux at which the frequency of a tunable transmon is maximal and equal to $f^{\rm max}_u$ of Eq.~\eqref{eq:SMflux}. There, the frequency is insensitive to flux noise to first order. Since the anharmonicity also depends weakly on the flux, its value at the operating point differs slightly from that at the sweet spot. The blue anharmonicities are calculated for transmons ${\rm QB}_5$--${\rm QB}_7$ at their operating frequencies from the sweet-spot parameters of Table~S1 of Ref.~\cite{SMKim_2026}. To obtain them, we average the spectrum of each transmon over its offset charge $n_g$, i.e.~the charge, in units of $2e$, induced on its island by the electrostatic environment. The offset charge varies continuously and is not controlled in the experiment. The transmon levels are periodic in $n_g$, with period $1$, and depend on it weakly, the higher levels most strongly. In practice, we take the mean of the spectra at the two extremes of this dependence, $n_g=0$ and $n_g=1/2$. The red anharmonicities, the rung couplings $g_i$, and the bare detunings $f_{i,r}-f_{i,b}$ are fixed by the measured blockade. Here ``bare'' refers to the two transmons of a rung without their coupling $g_i$, and ``dressed'' to the eigenstates of the rung with it. The bare frequencies $f_{i,\alpha}$ reproduce the bare detuning and preserve the sum of the two dressed single-excitation frequencies of each rung. The digits displayed specify the calculation, not the experimental precision.

\begin{table}[tbp]
\caption{Parameters of the three rungs of the exchange chain of Ref.~\cite{SMKim_2026}, inferred from the published device data and used in all our calculations, with $(i,r)\equiv\mathrm{QB}_i$ and $(i,b)\equiv\mathrm{QB}_{i+4}$. All entries except the site index are ordinary frequencies in MHz. Together with the leg couplings of Sect.~\ref{sec:SMmodel} and the calibration of the drives of Sect.~\ref{sec:SMcalib}, they specify the model completely.}
\label{tab:SMinputs}
\begin{ruledtabular}
\begin{tabular}{crrrrr}
Site $i$ & $f_{i,r}$ & $f_{i,b}$ & $\eta_{i,r}$ & $\eta_{i,b}$ & $g_i^{(f)}$\\
\hline
1 & 3199.4025 & 2955.2975 & 244.7057 & 242.7186 & 12.0915 \\
2 & 3898.9173 & 3668.2827 & 231.7398 & 223.3669 & 15.8392 \\
3 & 3249.2680 & 3011.1320 & 238.8883 & 226.7073 & 13.2229 \\
\end{tabular}
\end{ruledtabular}
\end{table}

\begingroup
\subsection{Circuit model}
\label{sec:SMmodel}
All our calculations start from the following model of the six transmons of the exchange chain, i.e.~the circuit model of Ref.~\cite{SMKim_2026} with each transmon described as a Duffing oscillator~\cite{SMBlais_2021,SMCiani_2025}:
\begin{equation}\label{eq:SMmodel}
\mathcal H_{\rm circ}(\tau)= \sum_{i,\alpha}\Big[\epsilon_{i,\alpha}(\tau)\,n_{i,\alpha}-\frac{A_{i,\alpha}}{2}n_{i,\alpha}(n_{i,\alpha}-1)\Big]+\sum_ig_i(a^\dagger_{i,r}a_{i,b}+{\rm H.c.})+\sum_{i=1,2}\sum_\alpha\kappa_{i,\alpha}(a^\dagger_{i,\alpha}a_{i+1,\alpha}+{\rm H.c.})~,
\end{equation}
where $a_{i,\alpha}$ annihilates an excitation of transmon $(i,\alpha)$ and $n_{i,\alpha}=a^\dagger_{i,\alpha}a_{i,\alpha}$ counts them. In this Section only, $n_{i,\alpha}$ can exceed one. Each transmon keeps its four lowest levels, which is exact for up to three excitations, since Eq.~\eqref{eq:SMmodel} conserves their number. The bare frequencies, anharmonicities, and rung couplings are those of Table~\ref{tab:SMinputs}. The leg couplings, $(\kappa_{1,r},\kappa_{2,r})/h=(15.025,15.209)~{\rm MHz}$ and $(\kappa_{1,b},\kappa_{2,b})/h=(14.351,12.888)~{\rm MHz}$, are fixed by requiring that each row of three transmons, diagonalized exactly, reproduces the static interactions $\chi_{1,\alpha}$ and $\chi_{2,\alpha}$ calculated by Kim et al.~\cite{SMKim_2026}, Eq.~\eqref{eq:SMchi}, with the definition $\chi_{i,\alpha}=E_{11}-E_{10}-E_{01}+E_{00}$ of Sect.~\ref{sec:SMstatic} applied to the two transmons of each bond. Idle transmons, the gray ones in Fig.~\ref{fig:device}(a) of the main text, are omitted.

We now specify the time-dependent part of Eq.~\eqref{eq:SMmodel}. During the exchange, Kim et al.~modulate the flux of one transmon on each bond (Sect.~S2\,E of Ref.~\cite{SMKim_2026}), namely of the four transmons of the two edge rungs: the tone of transmon $(1,\alpha)$ activates the hopping on bond $(1,2)$ of leg $\alpha$, and that of $(3,\alpha)$ the hopping on bond $(2,3)$. The two middle transmons are not modulated. The flux of each modulated transmon $u$ is $\Phi_u(\tau)=\Phi_u^{\rm op}-\delta\Phi_u\cos(\xi_u\tau)$ for $0\leq\tau\leq t_{\rm E}$, with $\tau$ measured from the switch-on of the drives (Sect.~\ref{sec:SMramsey}). The envelope is rectangular, with constant amplitude and no ramps~\cite{SMKim_private}. All four tones are switched on together and switched off together. In our simulation, they all start with zero phase. The frequency of a modulated transmon follows Eq.~(S2) of Ref.~\cite{SMKim_2026},
\begin{equation}\label{eq:SMflux}
f_u(\Phi)=\big(f^{\rm max}_u+E_{C,u}/h\big)\big[d_u^2+(1-d_u^2)\cos^2(\pi\Phi/\Phi_0)\big]^{1/4}-E_{C,u}/h~,
\end{equation}
where $f^{\rm max}_u=\sqrt{8E_{C,u}E_{J,u}}/h-E_{C,u}/h$ and $d_u=|E^{\rm L}_{J,u}-E^{\rm R}_{J,u}|/E_{J,u}$, with $E_{J,u}=E^{\rm L}_{J,u}+E^{\rm R}_{J,u}$. The charging energy $E_{C,u}$ and the Josephson energies $E^{\rm L}_{J,u}$ and $E^{\rm R}_{J,u}$ of the two junctions have been provided by the authors~\cite{SMKim_private}. Table~\ref{tab:SMflux} lists them. The operating flux $\Phi_u^{\rm op}$, on the branch $0<\Phi/\Phi_0<1/2$, is fixed by $f_u(\Phi_u^{\rm op})=\epsilon_u/h$, the bare frequency of Table~\ref{tab:SMinputs}. In Eq.~\eqref{eq:SMmodel}, the modulated transmon then has
\begin{equation}\label{eq:time_dependent_modulation}
\epsilon_u(\tau)=\epsilon_u+h[f_u(\Phi_u(\tau))-f_u(\Phi_u^{\rm op})]~,
\end{equation}
which we expand in harmonics of $\xi_u$ up to the twelfth. We neglect the dependence of the anharmonicities and of the couplings on the flux. Since $f_u$ depends nonlinearly on the flux, $\epsilon_u(\tau)$ contains higher harmonics and a shift of the average frequency, by $-0.12$ to $-0.29~{\rm MHz}$ at $t/h=0.5~{\rm MHz}$ and by $-4.2$ to $-11.1~{\rm MHz}$ at $3~{\rm MHz}$. Both are included in all the calculations of Fig.~\ref{fig:exchange} of the main text and of Sect.~\ref{sec:SMencoded}. The modulation frequencies $\xi_u$ and the flux amplitudes $\delta\Phi_u$ are the only parameters that depend on $t$. They are fixed by the calibration of Sect.~\ref{sec:SMcalib}, and Table~\ref{tab:SMdrives} lists them at three values of $t$. Together with Table~\ref{tab:SMinputs} and the leg couplings given above, Tables~\ref{tab:SMflux} and~\ref{tab:SMdrives} specify Eq.~\eqref{eq:SMmodel} completely.

\begin{table}[tbp]
\caption{Flux-to-frequency parameters of the four modulated transmons, Eq.~\eqref{eq:SMflux}, divided by $h$, in MHz, and operating flux. QB is the qubit label of Ref.~\cite{SMKim_2026}. The charging and Josephson energies have been provided by the authors~\cite{SMKim_private}. The quantities $f^{\rm max}$, $d$, and $\Phi^{\rm op}$ follow from them and from the bare frequencies of Table~\ref{tab:SMinputs}. $f^{\rm max}$ is the maximum frequency of the approximate flux-to-frequency map, Eq.~\eqref{eq:SMflux}, not a measured value.}
\label{tab:SMflux}
\begin{ruledtabular}
\begin{tabular}{ccrrrrrr}
Transmon & QB & $E_C/h$ & $E^{\rm L}_J/h$ & $E^{\rm R}_J/h$ & $f^{\rm max}$ & $d$ & $\Phi^{\rm op}/\Phi_0$\\
\hline
$(1,r)$ & 1 & $201.699$ & $7442.227$ & $3617.071$ & $4022.662$ & $0.34588$ & $0.301375$\\
$(3,r)$ & 3 & $197.359$ & $7359.025$ & $3247.814$ & $3894.930$ & $0.38760$ & $0.277082$\\
$(1,b)$ & 5 & $201.068$ & $7405.765$ & $3491.476$ & $3985.662$ & $0.35920$ & $0.343545$\\
$(3,b)$ & 7 & $190.549$ & $7368.335$ & $3261.729$ & $3834.914$ & $0.38632$ & $0.317253$\\
\end{tabular}
\end{ruledtabular}
\end{table}
\begin{table}[tbp]
\caption{Drives calculated with our calibration of the circuit model (Sect.~\ref{sec:SMcalib}) at three values of the hopping: modulation frequency $\xi_u/(2\pi)$, in MHz, and flux amplitude $\delta\Phi_u/\Phi_0$ of the tone of each modulated transmon, with the bond and the leg that it drives. The last two columns give, at $t/h=1.75~{\rm MHz}$, the amplitude of the first harmonic of $\epsilon_u(\tau)/h$ and the shift of its average, in MHz.}
\label{tab:SMdrives}
\begin{ruledtabular}
\begin{tabular}{ccrrrrrrrr}
 & & \multicolumn{2}{c}{$t/h=0.5~{\rm MHz}$} & \multicolumn{2}{c}{$t/h=1.75~{\rm MHz}$} & \multicolumn{2}{c}{$t/h=3~{\rm MHz}$} & \multicolumn{2}{c}{$t/h=1.75~{\rm MHz}$}\\
Transmon & Bond, leg & $\xi_u/(2\pi)$ & $\delta\Phi_u/\Phi_0$ & $\xi_u/(2\pi)$ & $\delta\Phi_u/\Phi_0$ & $\xi_u/(2\pi)$ & $\delta\Phi_u/\Phi_0$ & first harm. & shift\\
\hline
$(1,r)$ & $(1,2)$, $r$ & $701.281$ & $0.00883$ & $704.369$ & $0.03127$ & $711.086$ & $0.05502$ & $165.6$ & $-3.32$\\
$(3,r)$ & $(2,3)$, $r$ & $651.333$ & $0.00955$ & $654.748$ & $0.03383$ & $662.091$ & $0.05961$ & $152.1$ & $-3.64$\\
$(1,b)$ & $(1,2)$, $b$ & $713.455$ & $0.00899$ & $714.729$ & $0.03186$ & $717.383$ & $0.05629$ & $176.3$ & $-1.48$\\
$(3,b)$ & $(2,3)$, $b$ & $657.809$ & $0.01053$ & $660.489$ & $0.03747$ & $666.244$ & $0.06673$ & $181.7$ & $-2.91$\\
\end{tabular}
\end{ruledtabular}
\end{table}
\subsection{Calibration of the drives}
\label{sec:SMcalib}

We implement the bond-by-bond calibration of the experiment (Sect.~S2\,E and Fig.~S9 of Ref.~\cite{SMKim_2026}) as follows. The numerical settings below, i.e.~the time window, the sampling, and the tolerances, are ours. For each bond only its tone is on, and the modulated end transmon is prepared in its one-excitation static eigenstate. At fixed amplitude, we sweep the modulation frequency and choose the value that maximizes the transfer to the middle transmon at $\tau=h/(4t)$. We then compute the populations of the two transmons on $[0,5h/(4t)]$, at equally spaced times with spacing of at most $0.05~{\rm ns}$, and fit both with $c_0+c_1\cos(4\pi t_k\tau/h)+c_2\sin(4\pi t_k\tau/h)$, with a common frequency and separate coefficients for each population. The common frequency defines the hopping $t_k$ obtained at the $k$-th iteration. The amplitude is rescaled by $t/t_k$, and the two steps are repeated until $|t_k-t|/h<1~{\rm Hz}$ and the parameters change by less than $10~{\rm Hz}$ in frequency and $10^{-8}\Phi_0$ in amplitude. Halving the sampling interval or sampling at midpoints changes $t_k/h$ by at most $2.4\times10^{-8}~{\rm MHz}$. This calibration fixes the hopping on each bond, but not the relative onsite energies of the three sites. Measured from their average for each color, in the frame of $\mathcal H$, the onsite energies lie between $-0.145$ and $+0.130~{\rm MHz}$ (in units of $h$) over the $81$ values of $t$ of Fig.~\ref{fig:exchange} of the main text, and vary irregularly with $t$ (Sect.~\ref{sec:SMencoded}). The corrections to the hopping satisfy $|\delta t_{i,\alpha}|/h\lesssim1.2~{\rm kHz}$, and the hop across the empty middle site $|\tau_{1,\alpha}|/h\lesssim0.22~{\rm kHz}$. In the Ramsey protocol, whose two branches contain different numbers of particles, we keep the complete one-particle Hamiltonian, including the average onsite energies.

\endgroup

\section{\texorpdfstring{Expansion and the term $\mathcal H_2$}{Expansion and the term H2}}
\label{sec:SMsecond}
This Section explains how the expansion is organized and gives the leading-order expressions of the coefficients of $\mathcal H_2$ of the main text, with their values for the device of Ref.~\cite{SMKim_2026} (Table~\ref{tab:mit}).

\subsection{Organization of the expansion}
\label{sec:SMexpansion}
Because $t\ll\zeta_i$, double occupation of a rung is off resonance: two particles on neighboring sites cannot really meet on the same site. They can, however, meet virtually, and these brief encounters are the origin of all the interactions discussed in this work. The encounters of opposite colors produced by the drives last a time of the order of $\hbar/\zeta_i$, the others a much shorter time, since their detunings are hundreds of MHz. We take them into account by a Schrieffer-Wolff transformation~\cite{SMBravyi_2011}, in its quasi-degenerate form~\cite{SMWinkler_2003}, of the driven circuit model of Sect.~\ref{sec:SMmodel}. We first diagonalize exactly a time-independent reference Hamiltonian: the static part of Eq.~\eqref{eq:SMmodel}, which contains the rung couplings, the leg couplings, and the anharmonicities, with the frequency of each modulated transmon shifted by the average shift caused by its modulation (Sect.~\ref{sec:SMmodel}). Its eigenstates that are connected continuously to the configurations with at most one particle per rung, when the leg couplings are switched on, are the retained states. The static interactions, instead, are defined with the drives off, i.e.~from the static part of Eq.~\eqref{eq:SMmodel} without these shifts (Sect.~\ref{sec:SMstatic}), which also defines the encoded states of the preparation and of the readout. The effect of the average shifts is therefore part of the drive-generated terms of $\mathcal H$ and of the endpoint maps (Sect.~\ref{sec:SMfour}). In the frame that co-moves with the modulation, every coupling of a modulated transmon acquires the sidebands of Sect.~\ref{sec:SMstatic}, and the Hamiltonian becomes a Fourier series, $\sum_{\bf n}H_{\bf n}e^{i{\bf n}\cdot\bm\xi\tau}$, where the four components of ${\bf n}$ count the photons of the four tones. In the extended space of states and photon numbers~\cite{SMEckardt_2015}, each retained configuration carries the photon label that makes the resonant hops energy conserving. The perturbation is the difference between this Hamiltonian and the reference Hamiltonian, and vanishes when the drives are off. Separately in each sector of fixed $N_r$ and $N_b$, we eliminate its matrix elements between the retained states and all the other states, including the photon-shifted copies of the retained states, by the Schrieffer-Wolff transformation up to third order, with the formulas of Appendix B of Ref.~\cite{SMWinkler_2003}, which allow for small energy differences among the retained states (there, the method is called ``canonical van Vleck perturbation theory''). The result is a time-independent effective Hamiltonian on the retained states, which we evaluate numerically. We write it as $\mathcal H^{[0]}+\mathcal H^{[1]}+\mathcal H^{[2]}+\mathcal H^{[3]}$, where $\mathcal H^{[k]}$ is of order $k$ in the couplings activated by the drives and $\mathcal H^{[0]}$ contains the energies of the reference Hamiltonian. The terms $\mathcal H_1$, $\mathcal H_2$, and $\mathcal H_3$ of the main text are groups of operators, not orders: the coefficient of each operator collects its contributions from all the orders $k\leq3$. We keep the sidebands $|m|\leq4$ of each tone: between $t/h=0.5$ and $3~{\rm MHz}$, adding those with $|m|=5$ changes no matrix element by more than $10^{-7}~{\rm kHz}$, and removing those with $|m|=4$ by at most $4\times10^{-5}~{\rm kHz}$. Each order brings one more coupling activated by the drives, of order $t$, together with the energy of the virtual state that is visited: $\zeta_i$ when particles of opposite colors meet, the anharmonicity $A_{i,\alpha}$ when particles of the same color meet, and the detunings of the off-resonant sidebands. The static part of a modulated coupling, reduced by the factor $J_0(\Omega_{i,\alpha}/\xi_{i,\alpha})$, is an exception: it enters at first order, with an amplitude quadratic in $t$ (Sect.~\ref{sec:SMshift}). The largest of these ratios, $t/\zeta_i$, is about $0.1$ at $t/h=1.75~{\rm MHz}$. One state escapes this counting. When a red particle has a blue particle on each side, the two blue particles can virtually join it on its site, in a state with two excitations on the red transmon and one on the blue one. The tuning that creates the blockade doublet places this state only $h\times(4$--$7.5)~{\rm MHz}$ above the three separated particles. It enters at fourth order, through amplitudes of order $t^2/\zeta_i$, but its small detuning makes it the leading correction to our Hamiltonian at large $t$ (Sect.~\ref{sec:SMvalid}).

\subsection{\texorpdfstring{Coefficients of $\mathcal H_2$}{Coefficients of H2}}
\label{sec:SMcoefftwo}

To leading order, every coefficient of $\mathcal H_2$ is a matrix element of the propagator of a single rung hosting two excitations. For these leading-order formulas only, we use ordinary frequencies, $\nu=t/h$, $f_{j,\alpha}=\epsilon_{j,\alpha}/h$, $g_j^{(f)}=g_j/h$, and $\eta_{j,\alpha}=A_{j,\alpha}/h$ (the latter equals the angular-frequency anharmonicity of Ref.~\cite{SMKim_2026} divided by $2\pi$). We define the detunings within a rung
\begin{align}
 \Delta_j&=f_{j,r}-f_{j,b}~,\quad
 \delta_j=\Delta_j-\eta_{j,r}~,\quad
 \Lambda_j=\Delta_j+\eta_{j,b}~.
 \label{eq:detunings}
\end{align}
In the basis $(|20\rangle,|11\rangle,|02\rangle)$, where the two entries count the excitations of the red and of the blue transmon, the two-excitation block of rung $j$, measured from $f_{j,r}+f_{j,b}$, reads
\begin{equation}
 D_j=\begin{pmatrix}
 \delta_j&\sqrt2g_j^{(f)}&0\\
 \sqrt2g_j^{(f)}&0&\sqrt2g_j^{(f)}\\
 0&\sqrt2g_j^{(f)}&-\Lambda_j
 \end{pmatrix}~.
 \label{eq:doublet}
\end{equation}
At the operating point of Ref.~\cite{SMKim_2026}, $\delta_j$ is close to zero: $|11\rangle$ and $|20\rangle$ then hybridize into the blockade doublet, at $\pm\zeta_j\simeq\pm\sqrt2\,g_j$. In our parameter set (Table~\ref{tab:SMinputs}), the rung parameters are inferred from the measured gaps by requiring the two levels of the doublet to lie exactly at $\pm\sqrt2\,g_j^{(f)}$, in frequency units. This gives $\delta_j=-2(g_j^{(f)})^2/\Lambda_j=-0.60$, $-1.11$, and $-0.75~{\rm MHz}$ on the three rungs: the small offset from $\delta_j=0$ compensates the level repulsion from $|02\rangle$, which lies $\Lambda_j\approx450$--$490~{\rm MHz}$ below. Let $h_{j,2}^{(f)}=(f_{j,r}+f_{j,b})\openone+D_j$, and let $\varepsilon_{j,x}^{(f)}$ and $|x\rangle_j$ be the eigenvalues and eigenstates of the $2\times2$ single-excitation matrix of the rung, with diagonal entries $f_{j,r},f_{j,b}$ and off-diagonal entry $g_j^{(f)}$. These ``dressed'' states already include the mixing within the rung.

When a particle of color $x$ hops onto rung $j$, which is occupied by a particle of color $y$, the rung enters its two-excitation block in the state
\begin{equation}
 |d_j^{x;y}\rangle=
 \frac{a^\dagger_{j,x}|y\rangle_j}{c_{j,x}}~,\qquad
 c_{j,x}={}_j\langle0|a_{j,x}|x\rangle_j~.
 \label{eq:doors}
\end{equation}
where $a_{j,x}$ is the annihilation operator of the transmon before projection. The factors $c_{j,x}$ account for the calibration of the hopping between dressed single-excitation states. With real local eigenstates, the coefficients follow from the resolvent of the rung:
\begin{align}
 R_j^{(f)}(E)&=(E\openone-h_{j,2}^{(f)})^{-1}~,\nonumber\\
 \mathcal U_j^\alpha&=\langle d_j^{\alpha;\alpha}|
 R_j^{(f)}(2\varepsilon_{j,\alpha}^{(f)})|d_j^{\alpha;\alpha}\rangle~,\nonumber\\
 \mathcal G_j^{wx}&=\langle d_j^{w;\bar w}|
 R_j^{(f)}(\varepsilon_{j,r}^{(f)}+\varepsilon_{j,b}^{(f)})
 |d_j^{x;\bar x}\rangle~.
 \label{eq:resolventcoeff}
\end{align}
The inverse matrix sums the contributions of all virtual states, each weighted by its energy denominator, so that $\mathcal G$ and $\mathcal U$ have units of inverse frequency. To leading order in the mixing within a rung,
\begin{align}
 G_j&=\langle11|(-D_j)^{-1}|11\rangle
 =\frac{\delta_j\Lambda_j}{2(g_j^{(f)})^2(\Lambda_j-\delta_j)}~,\nonumber\\
 \mathcal G_j^{rr}&\simeq G_j+2/\Delta_j~,\quad
 \mathcal G_j^{rb}=\mathcal G_j^{br}\simeq G_j+1/\Delta_j~,\nonumber\\
 \mathcal G_j^{bb}&\simeq G_j~,\qquad \mathcal U_j^\alpha\simeq2/\eta_{j,\alpha}~.
 \label{eq:GU}
\end{align}
The quantity $G_j$ is the propagator of the doublet at the energy of two separated particles. Its two branches contribute with opposite signs, and $G_j$ vanishes for $\delta_j=0$; the remaining terms come from the small admixture of the two colors within each rung. In terms of these matrix elements, the coefficients of Eq.~\eqref{eq:H2} of the main text read
\begin{align}
 \delta\chi_{i,\alpha}&=h\nu^2(\mathcal U_i^\alpha+\mathcal U_{i+1}^\alpha)~,\nonumber\\
 V_i^{rb}&=h\nu^2(\mathcal G_{i+1}^{rr}+\mathcal G_i^{bb})~,\nonumber\\
 V_i^{br}&=h\nu^2(\mathcal G_i^{rr}+\mathcal G_{i+1}^{bb})~,\nonumber\\
 J_{\perp,i}&=h\nu^2(\mathcal G_{i+1}^{rb}+\mathcal G_i^{br})~,\label{eq:dictionarybond}\\
 T_j^{\alpha\alpha}&=h\nu^2\mathcal U_j^\alpha~,\quad
 T_j^{\alpha\bar\alpha}=h\nu^2\mathcal G_j^{\alpha\alpha}~,\nonumber\\
 C_j^\alpha&=h\nu^2\mathcal G_j^{\bar\alpha\alpha}~.
 \label{eq:dictionarythree}
\end{align}
These relations contain only the leading virtual process, in which the resonant sideband of a drive brings two particles onto the same rung. The other sidebands of the drives give further contributions, with their own matrix elements and detunings. The factor $h\nu^2=t^2/h$ converts the matrix elements, which are in frequency units, into the energies of the main text. The values in Table~\ref{tab:mit} are obtained instead from the numerical expansion of Sect.~\ref{sec:SMexpansion}, which contains all the drive channels, the static interactions to all orders, and the third-order corrections to the processes of $\mathcal H_2$. There, $T_j^{\alpha\beta}$ is the change of the transfer amplitude caused by the particle on the central site: the complete amplitude for crossing it is $T_j^{\alpha\beta}+\tau_{j-1,\alpha}$, where $\tau_{j-1,\alpha}$ is the one-particle hop of $\Delta\mathcal H_{\rm 1p}$, which Eq.~\eqref{eq:dictionarythree} does not contain. At the operating point, $\delta_j=-2(g_j^{(f)})^2/\Lambda_j$ gives $G_j\simeq-1/\Lambda_j$: of the doublet, only the level repulsion from $|02\rangle$ survives. Since $\Delta_j\simeq\eta_{j,r}$ and $\Lambda_j\simeq\eta_{j,r}+\eta_{j,b}$, for equal anharmonicities $\eta=A/h$ Eqs.~\eqref{eq:GU}--\eqref{eq:dictionarythree} give $\delta\chi_{i,\alpha}\simeq4t^2/A$ and $V_i^{rb}\simeq V_i^{br}\simeq J_{\perp,i}\simeq t^2/A$, independent of $g_j$. For the same-color repulsion, these expressions agree within a few percent with the numerical values, once the contribution of the modulation discussed in Sect.~\ref{sec:SMshift} is added. For the couplings between opposite colors they fail, because the near cancellation of the two levels of the doublet makes these couplings sensitive to the sidebands of the rung couplings, which Eqs.~\eqref{eq:dictionarybond} and \eqref{eq:dictionarythree} do not contain. The two transmons of an edge rung are modulated by different tones, and the rung coupling acquires sidebands at the difference of their frequencies, $4$--$12~{\rm MHz}$, close to the levels of the doublet at $\pm\zeta_i$. We test this sensitivity by modifying the Fourier expansion of the two rung couplings of the edge rungs before the expansion. If only their components with equal indices of the two tones are kept, which retains the components at multiples of the difference of the two tone frequencies, $V_i^{rb}$ and $V_i^{br}$ lie between $-4.2$ and $12.2~{\rm kHz}$ and $J_{\perp,i}$ between $-1.7$ and $11.2~{\rm kHz}$. If only their static components are kept, $V_i^{rb}$ and $V_i^{br}$ lie between $-3.3$ and $11.8~{\rm kHz}$ and $J_{\perp,i}$ between $-1.2$ and $11.6~{\rm kHz}$. In both cases $\delta\chi_{i,\alpha}$ changes by less than $0.1~{\rm kHz}$. With all the components, Table~\ref{tab:mit}, $V_i^{rb}$ and $V_i^{br}$ range from $-12.2$ to $20.5~{\rm kHz}$ and $J_{\perp,i}$ from $-3.5$ to $7.7~{\rm kHz}$. The modulation of the rung couplings therefore changes the couplings between opposite colors substantially, but their dependence on the bond and on the orientation of the pair persists without it. These tests modify the model and do not decompose the couplings into independent contributions.

\begin{table}[!t]
\caption{Coefficients of the effective Hamiltonian for the three-site exchange chain of Ref.~\cite{SMKim_2026}, at its operating point, $t/h=1.75~{\rm MHz}$. All entries are energies divided by $h$, in kHz. The static couplings $\chi$ are those calculated by Kim et al.~(Table S5 of Ref.~\cite{SMKim_2026}). The corrections to them are in Table~\ref{tab:SMdHstatic}. All the other entries are calculated from the circuit model of Sect.~\ref{sec:SMmodel}, with the drives calibrated as in Sect.~\ref{sec:SMcalib}, with nothing fitted to the exchange phase. They are generated by the drives, and include the third-order corrections to the processes of Eq.~\eqref{eq:H2}. In parentheses, the part of $\delta\chi_{i,\alpha}$ due to the reduction of the static coupling by the modulation, and the change of the static interaction caused by the shift of the average transmon frequencies (Sect.~\ref{sec:SMshift}). The coefficients refer to the gauge with real positive hopping and to the separate Schrieffer-Wolff transformation of each color sector. The last block gives, for each kind of coefficient of $\mathcal H_3$, the range of the absolute values; the complete list is in Table~\ref{tab:SMallcubic}.}
\label{tab:mit}
\begin{ruledtabular}
\begin{tabular}{lrr}
Bond coefficient divided by $h$ & $(1,2)$ & $(2,3)$\\
\hline
$t/h$ &1750&1750\\
$\chi_{i,r}/h$ &$-491$&$-575$\\
$\chi_{i,b}/h$ &$-413$&$-385$\\
$\delta\chi_{i,r}/h$ &69.0 (13.4; 5.2)&72.9 (14.8; 7.2)\\
$\delta\chi_{i,b}/h$ &65.8 (12.4; 1.8)&71.0 (13.9; 3.9)\\
$V_i^{rb}/h$ &5.4&$-4.1$\\
$V_i^{br}/h$ &$-12.2$&20.5\\
$J_{\perp,i}/h$ &$-3.5$&7.7\\
\hline
Three-site coefficient divided by $h$ &\multicolumn{2}{c}{center $j=2$}\\
\hline
$T_2^{rr}/h$ &\multicolumn{2}{c}{26.9}\\
$T_2^{bb}/h$ &\multicolumn{2}{c}{27.8}\\
$T_2^{rb}/h$ &\multicolumn{2}{c}{24.3}\\
$T_2^{br}/h$ &\multicolumn{2}{c}{$-13.5$}\\
$C_2^r/h$ &\multicolumn{2}{c}{4.3}\\
$C_2^b/h$ &\multicolumn{2}{c}{6.5}\\
\hline
Coefficient of $\mathcal H_3$, $|\cdot|/h$ &\multicolumn{2}{c}{range}\\
\hline
$a$: hop, opposite colors &\multicolumn{2}{c}{18.42--20.20}\\
$c$: hop with color exchange &\multicolumn{2}{c}{18.30--19.86}\\
$w$: three-particle density &\multicolumn{2}{c}{0.05--30.36}\\
$e$: conditional color exchange &\multicolumn{2}{c}{3.05--12.25}\\
$a$: hop, equal colors &\multicolumn{2}{c}{0.22--0.35}\\
$v$: next-nearest-neighbor density &\multicolumn{2}{c}{0.027--0.101}\\
$e'$: next-nearest-neighbor color exchange &\multicolumn{2}{c}{0.003--0.003}\\
\end{tabular}
\end{ruledtabular}
\end{table}

\subsection{Same-color shift}
\label{sec:SMshift}
The positive sign of $\delta\chi$ has a simple explanation. For two particles of the same color on neighboring rungs, the resonant drive removes, in the rotating frame, the frequency mismatch between the two transmons. The intermediate state with both excitations on rung $i$, i.e.~with transmon $(i,\alpha)$ in its second excited state, then lies lower by approximately $A_{i,\alpha}$, and it is reached with the matrix element $\sqrt2t$ (the factor $\sqrt2$ is the oscillator matrix element for raising an occupation from one to two). The resulting second-order shift of the initial state is $|\sqrt2t|^2/A_{i,\alpha}$. Adding the second process, in which both excitations meet on rung $i+1$, we find
\begin{align}
 \delta\chi_{i,\alpha}&\simeq2t^2\left(\frac1{A_{i,\alpha}}+
 \frac1{A_{i+1,\alpha}}\right)~,\label{eq:shiftmain}\\
 \frac{\delta\chi_{i,\alpha}}{|\chi_{i,\alpha}|}
 &\simeq\frac{2t^2}{|\chi_{i,\alpha}|}
 \left(\frac1{A_{i,\alpha}}+\frac1{A_{i+1,\alpha}}\right)~.
 \label{eq:ratiomain}
\end{align}
Unlike the static process of Eq.~\eqref{eq:staticchi}, here the resonant drive supplies the frequency mismatch between neighboring transmons: this explains the different denominators and the opposite sign. For identical anharmonicities, $\delta\chi\simeq4t^2/A_\alpha$. The modulation adds a second contribution. While the drives are on, the static part of the leg coupling is $\kappa_{i,\alpha}J_0(\Omega_{i,\alpha}/\xi_{i,\alpha})$ instead of $\kappa_{i,\alpha}$ (Sect.~\ref{sec:SMstatic}). Since $\chi_{i,\alpha}\propto\kappa_{i,\alpha}^2$, the static attraction becomes $\chi_{i,\alpha}J_0^2\simeq\chi_{i,\alpha}[1-(\Omega_{i,\alpha}/\xi_{i,\alpha})^2/2]$, and with $t\simeq\kappa_{i,\alpha}\Omega_{i,\alpha}/(2\xi_{i,\alpha})$ at leading order this gives
\begin{equation}\label{eq:dchimod}
\delta\chi^{\rm mod}_{i,\alpha}\simeq\frac{2t^2}{\kappa_{i,\alpha}^2}|\chi_{i,\alpha}|~,
\end{equation}
i.e.~$13.3$, $15.2$, $12.3$, and $14.2~{\rm kHz}$ on the four bonds at $t/h=1.75~{\rm MHz}$, in agreement with the numerical values in parentheses in Table~\ref{tab:mit}. The flux modulation also shifts the average frequency of the modulated transmons (Sect.~\ref{sec:SMmodel}), and therefore changes the static interaction while the drives are on, by $1.8$--$7.2~{\rm kHz}$ (second number in parentheses in Table~\ref{tab:mit}). Altogether, $\delta\chi/|\chi|\simeq0.13$--$0.19$, meaning that the drives reduce the static attraction by $13$--$19\%$.

\section{\texorpdfstring{The term $\mathcal H_3$}{The term H3}}
\label{sec:SMcubic}

In this Section we write down the operator form of the term $\mathcal H_3$ of the effective Hamiltonian, Eq.~(\ref{eq:fullH}) of the main text, which collects the interactions generated by the drives that do not have the form of Eq.~\eqref{eq:H2}. We first write it in terms of the local operators of the main text and explain the physical processes it contains (Sect.~\ref{sec:SMops}). We then explain how its coefficients are obtained from the expansion (Sect.~\ref{sec:SMcoeff}), give their values for the device of Kim et al.~\cite{SMKim_2026} (Sect.~\ref{sec:SMmagnitudes}), and discuss the accuracy and the regime of validity of $\mathcal H$ (Sect.~\ref{sec:SMvalid}).

\subsection{Operator form and physical processes}
\label{sec:SMops}
We use the same local states $|0\rangle_i,|r\rangle_i,|b\rangle_i$ as in the main text, with $b^\dagger_{i,\alpha}=|\alpha\rangle_i\langle0|_i$ and $n_{i,\alpha}=b^\dagger_{i,\alpha}b_{i,\alpha}$. Each site hosts at most one particle, operators on different sites commute, and $\bar r=b$, $\bar b=r$. All Hamiltonians and couplings are energies. To write these processes compactly we introduce the color-conversion operator $S_i^{\alpha\beta}=b^\dagger_{i,\alpha}b_{i,\beta}$, with $S_i^{\alpha\alpha}=n_{i,\alpha}$. Eliminating the virtual doubly occupied states up to third order, we find
\begin{align}
 \mathcal H_3={}&\sum_{i,\alpha,\beta}v_i^{\alpha\beta}n_{i,\alpha}n_{i+2,\beta}\nonumber\\
 &+\sum_{i,\alpha,\beta,\gamma}w_i^{\alpha\beta\gamma}
 n_{i,\alpha}n_{i+1,\beta}n_{i+2,\gamma}\nonumber\\
 &+\sum_{i,s,\gamma}'\left(e_{i;s}^{\gamma}
 S_i^{rb}S_{i+1}^{br}n_{s,\gamma}+{\rm H.c.}\right)\nonumber\\
 &+\sum_i\Big[\Big(e'_i+\sum_\gamma e'^{\gamma}_in_{i+1,\gamma}\Big)S_i^{rb}S_{i+2}^{br}+{\rm H.c.}\Big]\nonumber\\
 &+\sum_{p<q,s,\alpha,\beta}'\left(a_{pq;s}^{\alpha\beta}
 b^\dagger_{q,\alpha}n_{s,\beta}b_{p,\alpha}+{\rm H.c.}\right)\nonumber\\
 &+\sum_{p<q,s,\alpha}'\left(c_{pq;s}^{\alpha}
 b^\dagger_{q,\bar\alpha}S_s^{\alpha\bar\alpha}b_{p,\alpha}
 +{\rm H.c.}\right)\nonumber\\
 &+\sum_{\substack{p<q,s<v\\\alpha,\beta,\gamma,\delta,\epsilon,\lambda}}'
 \left(d_{pq;sv}^{\alpha\beta\gamma;\delta\epsilon\lambda}
 b^\dagger_{q,\alpha}S_s^{\beta\epsilon}S_v^{\gamma\lambda}
 b_{p,\delta}+{\rm H.c.}\right)~.
 \label{eq:H3}
\end{align}
The primed sums run over distinct sites, which lie within at most four consecutive sites; in the $e$ term, $s=i-1$ or $i+2$; in the $a$ and $c$ terms, the geometry $q=p+2$, $s=p+1$ of $T_j^{\alpha\beta}$ and $C_j^\alpha$ is excluded. The geometries allowed for the hops are specified below. All color indices take the values $r,b$, and $d$ vanishes unless its creation and annihilation indices contain the same number of particles of each color. All coefficients are real energies (Sect.~\ref{sec:SMsite}). The third-order corrections to the operators of Eq.~\eqref{eq:H2} of the main text, such as the correction $u_{i,\alpha}n_{i,\alpha}n_{i+1,\alpha}$ to the same-color interaction and the hops across an occupied site, are included in its coefficients (Table~\ref{tab:mit}) and are therefore not part of $\mathcal H_3$, which contains no terms confined to a single nearest-neighbor bond. Since the static couplings are included exactly, the coefficients $w$ and $e$ contain, besides third-order processes, the processes of second order in the drives in which the virtual pair feels the static interaction of a third particle.

Each line of Eq.~\eqref{eq:H3} has a simple physical meaning. The first line is the density interaction between next-nearest neighbors generated by the drives, which adds to the static one of $\Delta\mathcal H_{\rm static}$ and acts whatever the middle site holds. The second line is a genuine three-particle density interaction, while the third one exchanges the colors of two neighboring particles, conditional on the presence of a third particle, and the fourth one exchanges the colors of two next-nearest neighbors, with an amplitude that depends on the middle site. The amplitudes $a$ and $c$ describe the hop of one particle conditioned on the occupation of another site: $a$ keeps both colors, while $c$ exchanges the color of the moving particle with that of the occupied site. These hops are absent from $\mathcal H_2$: hops between neighboring sites conditioned on the occupation of a third site, and hops over longer distances. Finally, $d$ describes a hop coupled to the occupations or to the colors of two other sites. $\mathcal H_3$ therefore contains both two- and three-particle interactions, but no connected four-particle term. On the three-site exchange chain of Ref.~\cite{SMKim_2026}, the largest $a$ and $c$ amplitudes are about $h\times20~{\rm kHz}$, and a three-particle density interaction reaches $h\times30~{\rm kHz}$ (Table~\ref{tab:cubic}). The $d$ processes require four sites and do not act on that chain.

\subsection{Microscopic coefficients}
\label{sec:SMcoeff}

The expansion of Sect.~\ref{sec:SMexpansion} gives, for each sector of the three-site chain, the terms $\mathcal H^{[1]}$, $\mathcal H^{[2]}$, and $\mathcal H^{[3]}$ of the effective Hamiltonian. It contains all the static interactions, which are included exactly, and all the drive channels. To extract the coefficients of Eq.~\eqref{eq:H3}, we must remove the contributions of particles that do not take part in a process. As in any linked-cluster expansion, a product of the weight of a virtual pair and an unrelated process far away cancels in the Schrieffer-Wolff transformation. On the three-site chain, the operators listed below exhaust the calculated Hamiltonian. On a longer chain, the leading local processes generate two- and three-particle terms on at most four sites; the idealized chain of the main text is a model of this kind.

We represent a local configuration by the set $I$ of its occupied site--color pairs, $|I\rangle=\prod_{(i,\alpha)\in I}b^\dagger_{i,\alpha}|\mathrm{vac}\rangle$, let $F_{IJ}=\langle I|\mathcal H-\mathcal H^{(1)}|J\rangle-\langle I|\mathcal H_0-\mathcal H_0^{(1)}|J\rangle$, where $\mathcal H^{(1)}$ is the embedding of the one-particle effective Hamiltonian (here and below, a superscript in parentheses counts particles, while one in square brackets, as in $\mathcal H^{[k]}$, gives the perturbative order), and $\mathcal H_0$ and $\mathcal H_0^{(1)}$ are the same quantities with the drives off. $F$ thus contains only the terms generated by the drives; the static terms, obtained in the same way from $\mathcal H_0-\mathcal H_0^{(1)}$, are the static interactions of $\mathcal H_1$, i.e.~$\chi_{i,\alpha}$ and $\Delta\mathcal H_{\rm static}$ (Sect.~\ref{sec:SMstatic}). We define
\begin{align}
 \Gamma^{(2)}_{I;J}&=F_{I J}~,\nonumber\\
 \Gamma^{(3)}_{I;J}&=F_{I J}
 -\sum_{x\in I\cap J}\Gamma^{(2)}_{I\setminus x;J\setminus x}~.
 \label{eq:irreducible}
\end{align}
The first line refers to two-particle configurations, the second one to three-particle configurations. The two subscripts of $\Gamma$ refer to the bra and the ket, as in $F_{IJ}=\langle I|\dots|J\rangle$. In the latter, $x$ is a particle with the same site and color in the bra and in the ket, $I\setminus x$ is the configuration $I$ with the particle $x$ removed, and the subtraction removes the two-particle process in which $x$ is a mere spectator. The superscripts count particles, not perturbative orders. For the coefficients of $\mathcal H_3$ we take all contributions, up to third order in the drives, to $\Gamma^{(3)}$ and to the entries of $\Gamma^{(2)}$ whose operator form is not that of Eq.~\eqref{eq:H2} of the main text. Because constrained operators on different sites commute, there are no permutation signs or factorials in this ordered-site convention.

Writing $(i\alpha,j\beta,\ldots)$ for an unordered set of distinct occupied sites, the coefficients of Eq.~\eqref{eq:H3}, together with $\delta\chi_{i,\alpha}$ of Eq.~\eqref{eq:H2} of the main text, as an example, are
\begin{align}
 \delta\chi_{i,\alpha}&=\Gamma^{(2)}_{(i\alpha,(i+1)\alpha);(i\alpha,(i+1)\alpha)}~,\nonumber\\
 w_i^{\alpha\beta\gamma}&=\Gamma^{(3)}_{I;I}~,\quad
 I=(i\alpha,(i+1)\beta,(i+2)\gamma)~,\nonumber\\
 e_{i;s}^{\gamma}&=\Gamma^{(3)}_{(ir,(i+1)b,s\gamma);(ib,(i+1)r,s\gamma)}~,\nonumber\\
 v_i^{\alpha\beta}&=\Gamma^{(2)}_{(i\alpha,(i+2)\beta);(i\alpha,(i+2)\beta)}~,\nonumber\\
 e'_i&=\Gamma^{(2)}_{(ir,(i+2)b);(ib,(i+2)r)}~,\quad e'^{\gamma}_i=\Gamma^{(3)}_{(ir,(i+1)\gamma,(i+2)b);(ib,(i+1)\gamma,(i+2)r)}~,\nonumber\\
 a_{pq;s}^{\alpha\beta}&=\Gamma^{(2)}_{(q\alpha,s\beta);(p\alpha,s\beta)}~,\nonumber\\
 c_{pq;s}^{\alpha}&=\Gamma^{(2)}_{(q\bar\alpha,s\alpha);(p\alpha,s\bar\alpha)}~,\nonumber\\
 d_{pq;sv}^{\alpha\beta\gamma;\delta\epsilon\lambda}
 &=\Gamma^{(3)}_{(q\alpha,s\beta,v\gamma);(p\delta,s\epsilon,v\lambda)}~.
 \label{eq:cubicdictionary}
\end{align}
Together, Eqs.~\eqref{eq:irreducible} and~\eqref{eq:cubicdictionary} give each coefficient, sign included, from the matrices of the expansion. They also fix the operator convention: terms proportional to a vacancy projector have been expanded by using $|0\rangle\langle0|=\openone-n_r-n_b$. Grouping the terms with vacancy projectors instead would move weight between the two- and the three-particle lines, without changing the Hamiltonian.

For the leading local processes, the allowed geometries further restrict Eq.~\eqref{eq:H3}. In the part proportional to $t^3$, $a$ and $c$ connect either neighboring sites $p,q$, with $s=p-1$ or $q+1$, or sites with $q=p+3$, with $s=p+1$ or $p+2$. In the part proportional to $t^2\chi$, the only two-particle hopping process has the geometry $q=p+2$, $s=p+1$, and is included in $T_j^{\alpha\alpha}$. The density terms $u,w$ and the conditional exchange $e$ are proportional to $t^2\chi$. The $d$ terms occupy four consecutive sites: their $t^3$ contribution has $q=p+3$, while their $t^2\chi$ contribution has $q=p+2$, the remaining sites $s,v$ providing the two occupied factors. Individual color components can vanish. A simultaneous transfer between two disjoint pairs of sites does not occur at this order on a chain with nearest-neighbor hopping. These restrictions describe the leading local processes of the circuit, with the static interaction counted to first order; with the static couplings treated exactly, a longer chain also has smaller terms of longer range or with more particles. When the coefficients are used as free parameters of a model, they need not obey the relations imposed by the device.

\subsection{Numerical values and examples}
\label{sec:SMmagnitudes}
We use the parameters of Sect.~\ref{sec:SMparams}. The detunings $\Delta_i$, $\delta_i$, and $\Lambda_i$, the two-excitation block $D_i$ of rung $i$, and the propagator $G_i$ are those of Eqs.~\eqref{eq:detunings}, \eqref{eq:doublet}, and~\eqref{eq:GU}. The numerical coefficients are obtained from the expansion of Sect.~\ref{sec:SMexpansion}. 

The following examples show which denominators control the processes of $\mathcal H_3$. The first is the correction $u_{i,\alpha}$ to the same-color interaction mentioned in Sect.~\ref{sec:SMops}. Because of the drives, two neighboring particles of the same color spend a small fraction $\mu_{i,\alpha}$ of the time virtually on the same transmon, $(i,\alpha)$ or $(i+1,\alpha)$, where they do not feel the static interaction $\chi_{i,\alpha}$. This changes $\delta\chi_{i,\alpha}$ by $u_{i,\alpha}$, with
\begin{align}
 u_{i,\alpha}&\simeq-\chi_{i,\alpha}\mu_{i,\alpha}~,\nonumber\\
 \mu_{i,\alpha}&\simeq2t^2
 \left(A_{i,\alpha}^{-2}+A_{i+1,\alpha}^{-2}\right)~.
 \label{eq:u3}
\end{align}
An attractive $\chi$ therefore gives a positive $u$, which is much smaller than the second-order $\delta\chi$ because it contains an additional factor of order $|\chi|/A$. It is included in $\delta\chi_{i,\alpha}$.

For particles of opposite colors, the relevant quantity is the weight of the virtual doublet, which, in energy units, is
\begin{equation} \label{eq:omega}
\mathcal W_{E,j}=\langle11|R_{E,j}^{\,2}|11\rangle \simeq\frac1{2g_j^2}
\end{equation}
at the operating point, to leading order in the mixing within the rung. Here, $R_{E,j}$ is measured from the energy of the separated pair, and $g_j$ is an energy. Equivalently, $\mathcal W_{E,j}=\mathcal W_j/h^2$, where, in frequency units,
\begin{equation}
\mathcal W_j\simeq G_j^2+ \frac{\Lambda_j^2}{2(g_j^{(f)})^2(\Lambda_j-\delta_j)^2}~.
\label{eq:Wleading}
\end{equation}
This expression neglects the small $|02\rangle$ contribution and the dressing of the states reached by the hop. The two branches of the doublet, with opposite energy denominators, can nearly cancel in the second-order propagator $G_j$, but not in the weight $\mathcal W_{E,j}$, which is a sum of squares. For this reason, a coefficient of $\mathcal H_3$ can be larger than some of the coefficients of $\mathcal H_2$ between opposite colors.

On sites $1,2,3$, the processes $|r0b\rangle\to|0rb\rangle$ and $|r0b\rangle\to|0br\rangle$ have amplitudes $a_{12;3}^{rb}$ and $c_{12;3}^{r}$, respectively. Neglecting the differences between the dressed states reached by the hops, we find
\begin{equation}
 a_{12;3}^{rb}\simeq c_{12;3}^{r}
 \simeq-\frac{t^3}{2}(2\mathcal W_{E,2}+\mathcal W_{E,3})~.
 \label{eq:hop3example}
\end{equation}
The full calculation gives $a_{12;3}^{rb}/h=-18.42~{\rm kHz}$ and $c_{12;3}^{r}/h=-18.30~{\rm kHz}$ at $t/h=1.75~{\rm MHz}$. These are two-particle corrections, although they act on three sites.

A genuine three-particle example is $w_1^{rbr}n_{1,r}n_{2,b}n_{3,r}$. The configuration $|rbr\rangle$ has no static same-color bond energy. A virtual doublet on site $2$, however, has a large $|20\rangle$ component, which interacts with the remaining red neighbor. Let $\chi^{(2)}_{i,r}$ be the static interaction between a doubly excited red transmon on site 2 and a single excitation of its red neighbor on bond $i$. To leading order,
\begin{equation}
w_1^{rbr}\simeq t^2\mathcal W_{E,2}(\chi^{(2)}_{1,r}+\chi^{(2)}_{2,r})~.
\label{eq:w3example}
\end{equation}
If the doubly excited transmon interacted as two separate excitations, $\chi^{(2)}_{i,r}$ would be $2\chi_{i,r}$. The exact diagonalization of two neighboring transmons gives instead $\chi^{(2)}_{1,r}/h=-2.22~{\rm MHz}$ and $\chi^{(2)}_{2,r}/h=-3.02~{\rm MHz}$, i.e.~$4.6$ and $5.2$ times $\chi_{i,r}$, because a state with three excitations on the neighboring transmon lies only about $240~{\rm MHz}$ away. With these values Eq.~\eqref{eq:w3example} gives $-32~{\rm kHz}$, and the full calculation gives $w_1^{rbr}/h=-30.4~{\rm kHz}$. The coefficient $w_1^{rrr}/h=-1.9~{\rm kHz}$ also involves states with three excitations on one transmon, in particular the third excited level of the blue transmon of rung~2, which lies only $11~{\rm MHz}$ from $|rrr\rangle$ in our Duffing model. The three-particle coefficients therefore depend on levels that the published data do not fix (Sect.~\ref{sec:SMmodelunc}). Exchanging red and blue does not leave the resonant virtual states invariant, and indeed $w_1^{brb}/h=-0.05~{\rm kHz}$. The cubic density interaction depends strongly on the colors.

Altogether, $\mathcal H_3$ has 31 terms on this three-site chain (counting a term and its Hermitian conjugate once); their values are all fixed by the device. Rebuilding the effective Hamiltonian of the chain from Eqs.~\eqref{eq:H1}--\eqref{eq:H2} and~\eqref{eq:H3} of the main text and the SM, with all their coefficients, reproduces the matrices of the expansion within $4\times10^{-9}~{\rm kHz}$ in every sector: the operators of these equations exhaust $\mathcal H$ on this chain. The four-site $d$ couplings require the frequencies and couplings of a four-site layout, and cannot be obtained by appending an unspecified fourth rung to the exchange chain. With the three measured gaps $\zeta_i/h=17.1$, $22.4$, and $18.7~{\rm MHz}$, the characteristic scales $t^3/\zeta^2$ and $t^2|\chi|/\zeta^2$ are about $h\times(11$--$18)~{\rm kHz}$ and $h\times(2$--$6)~{\rm kHz}$, respectively. These are dimensional estimates: the coefficient of an individual $d$ term depends on the matrix elements of the hops and on possible cancellations.

Table~\ref{tab:cubic} summarizes the sizes of the coefficients of $\mathcal H_3$ by process, and Table~\ref{tab:SMallcubic} lists all of them, with their signs, on the three-site chain. The operator form of $\mathcal H_3$, Eq.~\eqref{eq:H3}, and the definitions of its coefficients, Eq.~\eqref{eq:cubicdictionary}, hold for any ladder of this design. The values in the two tables apply to the device of Ref.~\cite{SMKim_2026} at $t/h=1.75~{\rm MHz}$, i.e.~to one point in the parameter space of the model.

\begin{table}[!t]
\caption{Coefficients of $\mathcal H_3$ on the three-site exchange chain of Ref.~\cite{SMKim_2026}, at $t/h=1.75~{\rm MHz}$, grouped by process. NN stands for nearest neighbor. Entries are absolute values divided by $h$, in kHz; the ranges cover the nonzero coefficients of each group, counting a term and its Hermitian conjugate once. Their signs are given in Table~\ref{tab:SMallcubic}.}
\label{tab:cubic}
\begin{ruledtabular}
\begin{tabular}{lrr}
Coefficient group & Number & $|\text{coefficient}|/h$\\
\hline
$a$: NN hop, equal colors &4&$0.22$--$0.35$\\
$a$: NN hop, opposite colors &4&$18.42$--$20.20$\\
$c$: hop with color exchange &4&$18.30$--$19.86$\\
$w$: three-particle density &8&$0.05$--$30.36$\\
$e$: conditional color exchange &4&$3.05$--$12.25$\\
$v$: next-nearest-neighbor density &4&$0.027$--$0.101$\\
$e'$: next-nearest-neighbor color exchange &3&$0.003$--$0.003$\\
$d$: four-site processes &0&---\\
\end{tabular}
\end{ruledtabular}
\end{table}
\begin{table}[tbp]
\caption{All the coefficients of $\mathcal H_3$ on the three-site exchange chain, 31 counting a term and its Hermitian conjugate once. Values are signed energies divided by $h$, in kHz, at $t/h=1.75~{\rm MHz}$; the corresponding operators are those of Eq.~\eqref{eq:H3}. The four-site $d$ terms are absent on this chain.}
\label{tab:SMallcubic}
\begin{ruledtabular}
\begin{tabular}{lr@{\qquad\qquad}lr}
Coefficient & Value/$h$ & Coefficient & Value/$h$\\
\hline
$a_{12;3}^{rr}$ & $-0.25$ & $w^{rrr}_1$ & $-1.88$ \\
$a_{12;3}^{bb}$ & $-0.22$ & $w^{rrb}_1$ & $-6.09$ \\
$a_{12;3}^{rb}$ & $-18.42$ & $w^{rbr}_1$ & $-30.36$ \\
$a_{12;3}^{br}$ & $-18.47$ & $w^{rbb}_1$ & $+6.34$ \\
$a_{23;1}^{rr}$ & $-0.35$ & $w^{brr}_1$ & $-7.80$ \\
$a_{23;1}^{bb}$ & $-0.23$ & $w^{brb}_1$ & $-0.05$ \\
$a_{23;1}^{rb}$ & $-19.93$ & $w^{bbr}_1$ & $+6.14$ \\
$a_{23;1}^{br}$ & $-20.20$ & $w^{bbb}_1$ & $+3.43$ \\
$c_{12;3}^{r}$ & $-18.30$ & $e_{1;3}^{r}$ & $-12.25$ \\
$c_{12;3}^{b}$ & $-18.33$ & $e_{1;3}^{b}$ & $+3.13$ \\
$c_{23;1}^{r}$ & $-19.86$ & $e_{2;1}^{r}$ & $-9.82$ \\
$c_{23;1}^{b}$ & $-19.84$ & $e_{2;1}^{b}$ & $+3.05$ \\
$v_1^{rr}$ & $-0.101$ & $e'_1$ & $-0.003$ \\
$v_1^{rb}$ & $+0.031$ & $e'^{r}_1$ & $+0.003$ \\
$v_1^{br}$ & $-0.027$ & $e'^{b}_1$ & $+0.003$ \\
$v_1^{bb}$ & $-0.079$ & & \\\
\end{tabular}
\end{ruledtabular}
\end{table}
\subsection{Accuracy and regime of validity}
\label{sec:SMvalid}

We check the expansion in three ways. First, with the drives switched off, every block reduces to the static energies. Second, after the gauge transformation of Sect.~\ref{sec:SMphases}, all matrix elements are real within $10^{-12}~{\rm MHz}$. Third, and most importantly, $\mathcal H$ reproduces the exchange phase of the exact simulation of the driven circuit within $0.007\pi$ for $t/h<2~{\rm MHz}$ and $0.026\pi$ up to $3~{\rm MHz}$ (Sect.~\ref{sec:SMexact}).

The largest deviation occurs for two blue particles at large $t$. An enhanced correction beyond third order arises from a rung state with three excitations, mostly two on the red transmon and one on the blue one. In the Duffing model its energy exceeds that of one red and two blue separated particles by exactly $\delta_i$, Eq.~\eqref{eq:detunings}, the same detuning that makes $|11\rangle$ resonant with $|20\rangle$. Level repulsion from the states with one red and two blue excitations, and with three red excitations, on the same transmon pair places it $h\times4.1$, $7.5$, and $5.2~{\rm MHz}$ above the separated particles on the three rungs, far below $\zeta_i$. It is reached when a red particle has a blue particle on each side, as in the reference configuration $|brb\rangle$ of Fig.~\ref{fig:exchange}(b): one blue particle enters the doublet, and the second one joins the $|20\rangle$ component of the doublet. The two branches of the doublet add in this amplitude, of order $t^2/\zeta_i$, instead of cancelling. The resulting fourth-order energy, of order $(t^2/\zeta_i)^2/\varepsilon_i^{(3)}$ with $\varepsilon_i^{(3)}$ the detuning of this state, is larger than $t(t/\zeta_i)^3$ by a factor of order $A/\zeta_i\approx10$. The condition $(t^2/\zeta_i)/\varepsilon_i^{(3)}\ll1$, which complements $t/\zeta_i\ll1$, gives $0.02$--$0.04$ at $t/h=1.75~{\rm MHz}$ and $0.05$--$0.13$ at $3~{\rm MHz}$. Our Hamiltonian is not changed by this state, but its accuracy for configurations with a red particle between two blue ones is limited by it. With three levels per transmon, the state with three red excitations is missing, and the state discussed here is placed too close, at $2$--$4~{\rm MHz}$, which overstates its effect. This rung resonance is distinct from the state in which the blue transmon of rung~2 is in its third excited level, which lies $11~{\rm MHz}$ from $|rrr\rangle$ in our Duffing model and $38$--$42~{\rm MHz}$ from it with the cosine third levels of Sect.~\ref{sec:SMmodelunc}.

Several static eigenstates outside the retained space, in the sectors with two and with three particles, lie within $5~{\rm MHz}$ of retained configurations once the photons of the drives are counted. They are weakly coupled, and their effect on the exchange phase is contained in the comparison with the exact simulation. Including them among the retained states does not give a closed model, because they have their own resonant partners.

Choosing the coefficients of $\mathcal H$ independently defines a broader many-body model. Not all such choices are accessible in the device of Ref.~\cite{SMKim_2026}.

\begingroup

\section{Exact simulation of the driven circuit}
\label{sec:SMexact}

To understand the experimental results of Ref.~\cite{SMKim_2026}, we simulate its Ramsey protocol (Sect.~\ref{sec:SMramsey}), with the drives calibrated as in Sect.~\ref{sec:SMcalib}. Kim et al.~describe the protocol in Fig.~3(d) of their main text and in Sect.~S6 of their Supplemental Material, in particular in Fig.~S11 and Eqs.~(S47)--(S52). The protocol has three stages: the preparation, the exchange, and the readout. The evolution during the exchange can be computed in three ways: i) with the circuit Hamiltonian, Eq.~\eqref{eq:SMmodel}, which we call the exact simulation; ii) with our effective Hamiltonian $\mathcal H$, Eq.~\eqref{eq:fullH} of the main text; and iii) with the static ZZ model of Ref.~\cite{SMKim_2026}, i.e.~the first line of Eq.~\eqref{eq:H1} of the main text. Figure~\ref{fig:exchange} of the main text compares the three calculations with the experimental data.

The preparation and the readout are the same in the three calculations, and are always computed with the circuit Hamiltonian, Eq.~\eqref{eq:SMmodel}, with the drives off. The preparation consists of the $\pi$ pulses on sites 1 and 3 and of the $\pi/2$ pulse on the middle red transmon. The readout consists of the wait, the second $\pi/2$ pulse with phase $\phi$, and the measurement of the population of the middle red transmon, i.e.~the probability that it is excited, as a function of $\phi$ (Sect.~\ref{sec:SMramsey}). The reference with the drives off, which gives $\phi_0^{\rm off}$, is also computed with the circuit and is common to the three calculations. In the exact simulation, the circuit evolution continues during the exchange. For $\mathcal H$, the circuit state at switch-on is mapped onto the encoded states with the endpoint maps of the Schrieffer-Wolff transformation, propagated with $\mathcal H$, and mapped back to the circuit at switch-off (Sect.~\ref{sec:SMfour}). For the static ZZ model, the state is projected onto the encoded states, propagated, and returned to the circuit. We make this choice for two reasons. First, the differences between the three curves of Fig.~\ref{fig:exchange} of the main text then come \emph{only} from the dynamics during the exchange, and not from the treatment of the control pulses. Second, the effective models describe the chain only while the drives are on: they do not describe the control pulses, the leakage that these cause, or the readout of a transmon population. Computing the preparation and the readout with the circuit also reproduces what is measured in the experiment, including the shift of the energy of the auxiliary particle by the drives (Sect.~\ref{sec:SMgeometry}).

\subsection{Ramsey protocol}
\label{sec:SMramsey}
The sequence follows the experiment~\cite{SMKim_2026,SMKim_private}. Raised-cosine control pulses of $100~{\rm ns}$, resonant with the conditional transitions and calibrated on the circuit, prepare the two particles on sites 1 and 3 ($\pi$ pulses on $[0,0.1]~\mu{\rm s}$) and put the middle transmon in a superposition ($\pi/2$ pulse on $[0.2,0.3]~\mu{\rm s}$). The drives are on from $0.42~\mu{\rm s}$ for the time $t_{\rm E}$. After a wait of $124~{\rm ns}$, a second $\pi/2$ pulse with phase $\phi=0^\circ,\ldots,345^\circ$, in steps of $15^\circ$, is applied, and the population of the middle red transmon is fitted with $a+b\cos(\phi-\phi_0)$. The exchange phase is $\theta_{\rm E}=\phi_0^{\rm on}-\phi_0^{\rm off}$, where the reference has the drives off. The circuit is integrated in the laboratory frame with up to four excitations at relative tolerance $10^{-11}$. 

\subsection{Effective models}
\label{sec:SMfour}

In this Section we explain how the effective models enter the calculation of the exchange phase. The static ZZ model gives the dotted gray lines of Fig.~\ref{fig:exchange} of the main text, while the effective Hamiltonian $\mathcal H$ yields the green open diamonds. For the static ZZ model, the circuit state at switch-on is simply projected onto the encoded states. This is not possible for $\mathcal H$. $\mathcal H$ is obtained from the circuit Hamiltonian by the Schrieffer-Wolff transformation (Sect.~\ref{sec:SMexpansion} and Refs.~\cite{SMBravyi_2011,SMWinkler_2003}), and it therefore acts on dressed states, i.e.~on the encoded configurations together with small admixtures of the eliminated states. At switch-on, the circuit state must be transformed into these dressed states, and at switch-off the propagated state must be transformed back to the laboratory frame of the circuit, where the readout takes place. We call these two transformations the ``endpoint maps''. In practice, the initial configuration is dressed by the exponentiated first-order generator of the Schrieffer-Wolff transformation, the eliminated states that it reaches evolve with their unperturbed energies and first-order couplings, and the laboratory-frame amplitudes at switch-off are reconstructed with the inverse transformation. We keep the eliminated states whose first-order amplitude exceeds a threshold, $2\times10^{-6}$ by default. Since the reference Hamiltonian of the exchange contains the average frequency shifts of the modulated transmons (Sect.~\ref{sec:SMexpansion}), the encoded state prepared with the drives off also has components on eliminated static eigenstates. We keep all of these states as well, independently of the threshold. When one of them is a photon-shifted copy of a retained configuration, we keep the complete copy of its color sector, so that the hopping within the copy is not truncated. Table~\ref{tab:SMfour} lists the largest deviations from the exact simulation. Only the complete $\mathcal H$, which contains the processes generated by the drives, follows the exact phases.
\begin{table}[tbp]
\caption{Largest deviation $|\theta_{\rm E}-\theta_{\rm E}^{\rm exact}|/\pi$ from the exact simulation of the driven circuit, over the four initializations and the $81$ equally spaced values of $t/h$ from $0.5$ to $3~{\rm MHz}$, in steps of $1/32~{\rm MHz}$, of Fig.~\ref{fig:exchange} of the main text, with the same calibration, preparation, control pulses, and readout. The last row is a diagnostic: the exact evolution projected onto the encoded states at switch-on and switch-off (Sect.~\ref{sec:SMconv}).}
\label{tab:SMfour}
\begin{ruledtabular}
\begin{tabular}{lcc}
Model & $t/h<2~{\rm MHz}$ & $2\leq t/h\leq3~{\rm MHz}$\\
\hline
static ZZ model of Ref.~\cite{SMKim_2026} & 0.050 & 0.105\\
complete $\mathcal H$ & 0.007 & 0.026\\
\hline
exact evolution, projected (diagnostic) & 0.002 & 0.004\\
\end{tabular}
\end{ruledtabular}
\end{table}
\subsection{Convergence and validation}
\label{sec:SMconv}

Increasing the total number of excitations from four to five changes the exact phases by less than $1.5\times10^{-5}\pi$ over the full grid. Where we also test six excitations, the further change is below $3.2\times10^{-8}\pi$. During the exchange, up to $8\%$ of the weight leaves the encoded states. Projecting the exact evolution onto them at switch-on and switch-off changes $\theta_{\rm E}$ by at most $3.9\times10^{-3}\pi$, and by more than $10^{-3}\pi$ at $127$ of the $324$ points of Fig.~\ref{fig:exchange} of the main text ($81$ values of $t$, for each of the four initializations). These changes are not removed from the comparison. The endpoint maps of $\mathcal H$ are checked by repeating the calculation with the thresholds $10^{-6}$ and $5\times10^{-7}$. These checks pass at all points except one, discussed next. At $t/h=1.46875~{\rm MHz}$ for two blue particles, the default threshold, $2\times10^{-6}$, is not converged: three finer thresholds, $5\times10^{-7}$, $2\times10^{-7}$, and $10^{-7}$, agree within $6\times10^{-6}\pi$ but differ from the default by $7.6\times10^{-4}\pi$, and Fig.~\ref{fig:exchange} of the main text shows the value at $10^{-7}$. We check the threshold and excitation convergence at the nine values $t/h=0.5,0.8125,\ldots,3~{\rm MHz}$ (every tenth point of the grid), where the three thresholds agree within $5\times10^{-4}\pi$, and the selection of the retained states at all $81$ values of $t$. We also extend the convergence checks to all the points of Fig.~\ref{fig:exchange} of the main text and, for the points flagged in that check, extend the excitation cutoff to six excitations, which changes the phases by less than a further $3.2\times10^{-8}\pi$.

\subsection{Comparison with the experimental data}
\label{sec:SMdata}

This Section collects the comparison of Fig.~\ref{fig:exchange} of the main text with the experimental data. Below $t/h=2~{\rm MHz}$, $\mathcal H$ departs from the exact simulation by at most $0.0072\pi$ and the static ZZ model by up to $0.05\pi$ (Table~\ref{tab:SMfour}).

\emph{Same colors}. For two red particles, the exact simulation agrees with the data within $0.02\pi$ for $t/h\gtrsim2.3~{\rm MHz}$, where the static ZZ model lies below them, but lies above them by about $0.04\pi$ on average, and up to $0.07\pi$, for $t/h\approx0.6$--$2.2~{\rm MHz}$, where the static ZZ model is closer. For two blue particles and $t/h\gtrsim2.3~{\rm MHz}$, the exact simulation lies below the data by $0.044\pi$ on average and by up to $0.065\pi$, whereas the static ZZ model lies above them by $0.041\pi$ on average. Here, the difference between the exact simulation and $\mathcal H$, up to $0.026\pi$, is consistent with enhanced higher-order processes involving the near-resonant rung state with three excitations of Sect.~\ref{sec:SMvalid}.

\emph{Opposite colors}. In our protocol, the static ZZ model lies within $0.006\pi$ of $\pi$; with ideal preparation and readout it gives exactly $\pi$. In the red-blue case, the exact phase is $\theta_{\rm E}/\pi=1.006$, $1.030$, and $1.032$ at $t/h=0.5$, $1.75$, and $3~{\rm MHz}$, respectively. Straight-line fits over the range of the experiment give slopes of $0.007\pi$ per MHz for the exact simulation, $0.009\pi$ per MHz for $\mathcal H$, and $(0.010\pm0.002)\pi$ per MHz for the data, where the uncertainty reflects the scatter of the experimental points. In the blue-red case, the slopes are $0.000\pi$ per MHz (exact simulation), $-0.003\pi$ per MHz ($\mathcal H$), and $(0.013\pm0.003)\pi$ per MHz (data). The experimental data lie below the exact curves by about $0.013\pi$ (red-blue) and $0.004\pi$ (blue-red) on average, offsets whose origin we were not able to identify. The two cases differ because the device is not symmetric under inversion: its two bonds have different couplings and are driven by different tones. For example, the two red particles of the reference configuration sit on bond $(1,2)$ in the red-blue case and on bond $(2,3)$ in the blue-red case.

\emph{Sensitivity to the circuit model}. The third excited levels of the transmons are an extrapolation of the measured spectra; replacing them by those of a cosine transmon changes the exact phases by at most $0.0025\pi$ at the tested operating points and offset charges, with the calibration and control pulses held fixed (Sect.~\ref{sec:SMmodelunc}), much less than the differences between the calculations and the data.

\emph{Encoded analysis and geometric part}. In the encoded analysis of Sect.~\ref{sec:SMencoded}, the interaction-induced phase shift of two red particles levels off at $0.12$--$0.13\pi$ at large $t$, instead of decreasing like the static ZZ shift ($0.06\pi$ at $3~{\rm MHz}$), and that of two blue particles changes sign near $t/h\approx2.36~{\rm MHz}$ in the circuit, and near $2.5~{\rm MHz}$ for the effective curves. For opposite colors, the interaction-induced shift is nonzero, whereas it vanishes for the static ZZ model: it grows from $0.008\pi$ to $0.033\pi$ in the red-blue case, and rises to about $0.025\pi$ near $t/h\approx2.6~{\rm MHz}$ before decreasing to $0.013\pi$ in the blue-red case. The departure of the opposite-color phase from $\pi$ is mainly dynamical at $t/h=1.75~{\rm MHz}$; at $3~{\rm MHz}$ its geometric part reaches $0.022\pi$ in the red-blue case, comparable to the dynamical part (Sect.~\ref{sec:SMgeometry}).

\subsection{Uncertainty of the circuit model}
\label{sec:SMmodelunc}

The static interactions between neighboring particles are fixed by the values of Kim et al.~by construction. Levels with more excitations are less certain. The red anharmonicities implied by the measured blockade exceed those obtained from the sweet-spot parameters of Table~S1 of Ref.~\cite{SMKim_2026} by $3.5$--$6.6~{\rm MHz}$. The higher levels have not been measured beyond the avoided crossing between $|20\rangle$ and $|11\rangle$. The authors of Ref.~\cite{SMKim_2026} have provided the circuit parameters of the transmons and the charge couplings~\cite{SMKim_private}.  With these parameters, the cosine-transmon charge couplings correspond to rung and leg couplings $2$--$5\%$ larger than ours, which would overshoot the measured blockade maxima by $0.7$--$0.9~{\rm MHz}$ and the static interactions of Kim et al.~by $4$--$7\%$. We therefore keep the couplings fitted to the published data. The third excited levels of the cosine transmons depart from the Duffing ladder by $-8$ to $-28~{\rm MHz}$ at offset charge $0$ and by up to $-90~{\rm MHz}$ at offset charge $1/2$, because of their charge dispersion. Adding these departures to the third levels of our model, with the calibration and the control pulses held fixed, for $n_g=0$, for $n_g=1/2$, and for the average of the two departures, changes the exact exchange phases of Fig.~\ref{fig:exchange} of the main text by up to about $0.0024\pi$ at $t/h=1.75~{\rm MHz}$ and $0.0021\pi$ at $3~{\rm MHz}$, most for two red particles. The three-particle coefficients of $\mathcal H_3$ are more sensitive: at $t/h=1.75~{\rm MHz}$, $w_1^{rrr}/h$ changes from $-1.9$ to $+2.1$--$2.6~{\rm kHz}$ and $w_1^{rbr}/h$ from $-30.4$ to $-33.5$--$-34.1~{\rm kHz}$, while the coefficients of $\mathcal H_2$ do not change. This is a sensitivity test, not a calculation with the complete cosine circuit. The idle transmons of the device are omitted. Their static effect is absorbed in the frequencies of Table~\ref{tab:SMinputs}, and terms mediated by them are not included.

\subsection{Linear growth for opposite colors}
\label{sec:SMlinear}

For two particles of opposite colors, Figs.~\ref{fig:exchange}(c) and (d) of the main text show that the exact simulation and $\mathcal H$ depart from $\pi$ by up to $0.04\pi$, and that in the red-blue case the computed and measured phases grow with $t$, with the same sign and comparable slopes. Several processes contribute to this departure. In this Section we identify the one that grows linearly with $t$ and gives the largest contribution in $\mathcal H$ for $t/h\lesssim2~{\rm MHz}$: the change, produced by the drives, of the energy of the reference configuration. To isolate it from the other contributions to the curves of Fig.~\ref{fig:exchange} of the main text, we analyze it with $\mathcal H$ alone, with ideal preparation and readout and no control pulses.

In the red-blue case, $rb$, real hops are blocked in the reference configuration, $|rrb\rangle$, but virtual ones are not. When the drives are on, each particle can visit a neighboring occupied site and come back [Fig.~\ref{fig:device}(d) of the main text]. This changes the energy of the reference configuration by $\delta\chi_{1,r}+V_2^{rb}$, plus smaller three-particle terms, a shift that is absent when the drives are off. The static energy $\chi_{1,r}$, instead, is the same in both cases and cancels. The shift is proportional to $t^2$ and acts for a time $t_{\rm E}=h/(2\sqrt2\,t)$, so that the phase that the reference branch adds to $\theta_{\rm E}$, which we call $\Delta\theta_{\rm ref}$, grows linearly with $t$:
\begin{equation}
\frac{\Delta\theta_{\rm ref}}{\pi}\mathrel\simeq\frac{\delta\chi_{1,r}+V_2^{rb}}{\sqrt2\,t}\mathrel\simeq\sqrt2\,t\left(\frac{2}{A}+\frac{|\chi_{1,r}|}{\kappa_{1,r}^2}\right)~.
\label{eq:phaseestimate}
\end{equation}
The last expression neglects $V_2^{rb}/h\approx-4~{\rm kHz}$ and uses the leading-order form of $\delta\chi_{1,r}$, Eqs.~\eqref{eq:shiftmain} and~\eqref{eq:dchimod}. Its first term is the repulsion between particles of the same color, which at leading order does not depend on $g_i$, and its second term the reduction of the static attraction by the modulation. At $t/h=1.75~{\rm MHz}$, both expressions give $\Delta\theta_{\rm ref}\approx0.026\pi$, with the values of Table~\ref{tab:mit}.

To test this estimate, we remove the drive-generated interactions of $\mathcal H$ from one branch at a time, keeping the one-particle part and the static interactions. Table~\ref{tab:SMbranch} gives the resulting changes of $\theta_{\rm E}$. Their sum differs from the difference between $\mathcal H$ and the model with all the static interactions, Eq.~\eqref{eq:H1} of the main text, by at most $4\times10^{-5}\pi$. For $rb$, the reference branch carries $0.024\pi$ at $t/h=1.75~{\rm MHz}$, close to Eq.~\eqref{eq:phaseestimate}. It grows linearly with $t$ up to $t/h\approx2~{\rm MHz}$, and then saturates, at $0.027$--$0.028\pi$; for $br$ it decreases again at large $t$. Equation~\eqref{eq:phaseestimate} therefore holds only for $t/h\lesssim2~{\rm MHz}$. The moving branch of $rb$ and $br$ carries little, between $-0.002\pi$ and $+0.012\pi$. For $rr$ and $bb$, the moving branch contributes about $-0.019\pi$ at $1.75~{\rm MHz}$. The reference branch of $rr$, $|rrr\rangle$, contains two same-color pairs and carries the largest positive contribution, while that of $bb$, $|brb\rangle$, has none and carries little for $t/h\lesssim1.75~{\rm MHz}$; at larger $t$ it becomes negative, $-0.062\pi$ at $3~{\rm MHz}$, where a red particle between two blue ones approaches the near-resonant rung state of Sect.~\ref{sec:SMvalid}.

\begin{table}[tbp]
\caption{Contributions of the drive-generated terms of $\mathcal H$ to $\theta_{\rm E}/\pi$, carried by the reference branch (ref.) and by the moving branch (mov.), for the four initializations, calculated with $\mathcal H$ alone, with ideal preparation and readout and without endpoint maps.}
\label{tab:SMbranch}
\begin{ruledtabular}
\begin{tabular}{lrrrrrrrr}
 & \multicolumn{2}{c}{$rr$} & \multicolumn{2}{c}{$bb$} & \multicolumn{2}{c}{$rb$} & \multicolumn{2}{c}{$br$}\\
$t/h$ (MHz) & ref. & mov. & ref. & mov. & ref. & mov. & ref. & mov.\\
\hline
0.5 & 0.016 & $-0.005$ & 0.001 & $-0.005$ & 0.007 & $-0.001$ & 0.008 & $-0.001$\\
1.0 & 0.032 & $-0.011$ & 0.000 & $-0.011$ & 0.014 & $-0.002$ & 0.015 & $-0.002$\\
1.75 & 0.057 & $-0.019$ & $-0.007$ & $-0.019$ & 0.024 & $-0.001$ & 0.021 & $-0.002$\\
2.5 & 0.081 & $-0.028$ & $-0.031$ & $-0.028$ & 0.028 & 0.004 & 0.015 & 0.002\\
3.0 & 0.098 & $-0.034$ & $-0.062$ & $-0.033$ & 0.027 & 0.012 & 0.002 & 0.009\\
\end{tabular}
\end{ruledtabular}
\end{table}

\section{Geometry of the exchange phase}
\label{sec:SMgeometry}

\emph{Aharonov-Anandan phase.} Let $|\psi(\tau)\rangle$ evolve with a time-independent Hamiltonian $\mathcal H$, and suppose that at the time $T$ it returns to the ray of the initial state, $|\psi(T)\rangle=e^{i\phi}|\psi(0)\rangle$. Aharonov and Anandan~\cite{SMAharonov_1987} showed that
\begin{equation}
\phi=-\frac1\hbar\int_0^T\langle\psi(\tau)|\mathcal H|\psi(\tau)\rangle\,d\tau+\beta~,
\label{eq:SMAA}
\end{equation}
where the first term is the dynamical phase and $\beta$ depends only on the closed curve traced by the ray in projective Hilbert space: it is a geometric phase, which does not require an adiabatic evolution. For a noncyclic evolution, $\beta=\arg\langle\psi(0)|\psi(T)\rangle+\hbar^{-1}\int_0^T\langle\mathcal H\rangle d\tau$ remains geometric, the open curve being closed by a geodesic~\cite{SMSamuel_1988}. For two free particles on three sites, $\mathcal H_1$ with $\chi_{i,\alpha}=0$, the moving branch returns to $-|\psi(0)\rangle$ at $T=t_{\rm E}$, while the reference branch does not move. Since $\langle\psi(0)|\mathcal H_1|\psi(0)\rangle=0$, the ideal value $\theta_{\rm E}=\pi$ is entirely geometric.

\emph{Quantization.} The hopping Hamiltonian $\mathcal H_{\rm hop}$ is real and changes sign under $\mathcal U=\exp(i\pi\sum_jjn_j)$, Eq.~\eqref{eq:topbottom} of the main text at $\chi=0$, and the initial configuration is a real eigenstate of $\mathcal U$, $\mathcal U|\psi(0)\rangle=u_0|\psi(0)\rangle$. Then $\mathcal U|\psi(\tau)\rangle=u_0e^{i\mathcal H_{\rm hop}\tau/\hbar}|\psi(0)\rangle=u_0|\psi(\tau)\rangle^*$. If the evolution is cyclic, $|\psi(T)\rangle=e^{i\phi}|\psi(0)\rangle$, this gives $e^{i\phi}=e^{-i\phi}$, i.e.~$\phi=0$ or $\pi$. Moreover, $\langle\psi(0)|\mathcal H_{\rm hop}|\psi(0)\rangle=-\langle\psi(0)|\mathcal H_{\rm hop}|\psi(0)\rangle=0$, so that the dynamical phase vanishes and $\beta=\phi$ is quantized. Reality alone is not sufficient: the bipartite symmetry is needed as well, i.e.~the change of sign of $\mathcal H_{\rm hop}$ under $\mathcal U$, which holds because every hop connects a site with even $j$ to one with odd $j$. The static interactions break it, and the terms generated by the drives break it weakly. The quantity $\beta$ is then no longer quantized.

\emph{Decomposition of the exchange phase.} We evaluate $\theta_{\rm E}$ with the time-independent $\mathcal H$, without endpoint maps. Each branch starts from a configuration $c$, and its energy $\langle c|\mathcal H|c\rangle$ is conserved. We define the dynamical part of $\theta_{\rm E}$ as
\begin{equation}
\theta_{\rm dyn}=-\frac{t_{\rm E}}{\hbar}\Big[\langle\mathcal H\rangle_{\rm mov}-\langle\mathcal H\rangle_{\rm ref}\Big]_{\rm on}+\frac{t_{\rm E}}{\hbar}\Big[E_{\rm mov}-E_{\rm ref}\Big]_{\rm off}~,
\label{eq:SMdyn}
\end{equation}
where the energies are measured in the frame in which the energy of a particle of each color on the middle site vanishes, and the second term is the connected static energy subtracted by the reference with the drives off. We write $\theta_{\rm E}=\theta_{\rm geo}+\theta_{\rm dyn}+\theta_{\rm ov}+\theta_{\rm aux}$, where $\theta_{\rm geo}=\gamma_{\rm mov}-\gamma_{\rm ref}$ is the difference of the open-path phases of the two branches, $\gamma=\arg\langle c|\psi(t_{\rm E})\rangle+t_{\rm E}\langle\mathcal H\rangle_c/\hbar$, $\theta_{\rm ov}$ is the phase of the overlap between the two branches that remains after the phases $\arg\langle c|\psi(t_{\rm E})\rangle$ of the two branches are removed, and $\theta_{\rm aux}=t_{\rm E}(\epsilon^{\rm on}_{2,r}-\epsilon^{\rm off}_{2,r})/\hbar$ is the shift of the energy of the auxiliary particle by the drives. The four terms are computed separately, and they reproduce $\theta_{\rm E}$ within $10^{-12}\pi$. Here $|\theta_{\rm ov}|\leq4\times10^{-5}\pi$ and $\theta_{\rm aux}$ ranges from $-0.0004\pi$ to $-0.0025\pi$. Table~\ref{tab:SMgeo} lists $\theta_{\rm geo}$ and $\theta_{\rm dyn}$. For opposite colors, $\theta_{\rm geo}$ departs from $\pi$ by at most $0.006\pi$ at $t/h=0.5~{\rm MHz}$, $0.010\pi$ at $1.75~{\rm MHz}$, and $0.022\pi$ at $3~{\rm MHz}$: at large $t$, the terms generated by the drives break the bipartite symmetry enough that the geometric and dynamical parts are comparable. For two blue particles, $\theta_{\rm dyn}$ is small for $t/h\lesssim1.75~{\rm MHz}$, and the departure from $\pi$ is geometric; at $3~{\rm MHz}$, $\theta_{\rm dyn}=-0.071\pi$, from the energy shift of the reference branch (Table~\ref{tab:SMbranch}). For two red particles, both parts contribute: the geometric part, of order $\chi/t$, dominates at small $t$, and the dynamical part, linear in $t$, at large $t$.

\emph{Fubini-Study distance.} For each branch, the distance between the ray of the initial configuration $c$ and that of the evolved state is $d_{\rm FS}=\arccos|\langle c|\psi(t_{\rm E})\rangle|$. It vanishes for a cyclic evolution. Anandan and Aharonov showed that the length of the curve traced by the state in projective Hilbert space is $\hbar^{-1}\int\Delta E\,d\tau$, where $\Delta E$ is the energy uncertainty: this geometric statement holds for any evolution, adiabatic or not~\cite{SMAnandan_1990,SMGao_RMP_2026}. The Fubini-Study metric has been measured in superconducting qubits~\cite{SMTan_2019}. In our case $d_{\rm FS}$ measures how far the interactions make the exchange noncyclic. For the moving branch, it decreases with $t$ for same colors, from $0.23$ to $0.03$--$0.04$ ($rr$), as $\chi/t$ decreases, and increases for opposite colors, from $0.01$--$0.04$ to $0.15$--$0.17$, as the drive-generated terms grow (Table~\ref{tab:SMgeo}). For the reference branch, it stays below $0.02$ for $t/h\leq1.75~{\rm MHz}$, and reaches $0.12$ ($bb$) and $0.14$ ($br$) at $3~{\rm MHz}$.

\begin{table}[t]
\caption{Geometric and dynamical parts of the exchange phase, in units of $\pi$, and Fubini-Study distance of the moving branch, for the complete $\mathcal H$ without endpoint maps.}
\label{tab:SMgeo}
\begin{ruledtabular}
\begin{tabular}{lrrrrrrrrr}
 & \multicolumn{3}{c}{$t/h=0.5~{\rm MHz}$} & \multicolumn{3}{c}{$1.75~{\rm MHz}$} & \multicolumn{3}{c}{$3~{\rm MHz}$}\\
 & $\theta_{\rm geo}$ & $\theta_{\rm dyn}$ & $d_{\rm FS}$ & $\theta_{\rm geo}$ & $\theta_{\rm dyn}$ & $d_{\rm FS}$ & $\theta_{\rm geo}$ & $\theta_{\rm dyn}$ & $d_{\rm FS}$\\
\hline
$rr$ & 1.352 & 0.014 & 0.230 & 1.097 & 0.051 & 0.029 & 1.021 & 0.088 & 0.042\\
$bb$ & 1.262 & $-0.001$ & 0.110 & 1.064 & $-0.012$ & 0.051 & 1.027 & $-0.071$ & 0.044\\
$rb$ & 1.001 & 0.006 & 0.041 & 1.010 & 0.018 & 0.053 & 1.022 & 0.018 & 0.172\\
$br$ & 1.006 & 0.007 & 0.011 & 1.001 & 0.016 & 0.070 & 1.004 & $-0.007$ & 0.148\\
\end{tabular}
\end{ruledtabular}
\end{table}
\section{Encoded phase shift relative to the calibrated one-body dynamics}
\label{sec:SMencoded}

The phases of Fig.~\ref{fig:exchange} of the main text vary irregularly from one value of $t$ to the next, by up to $0.03\pi$, and the measured phase reflects both the interacting evolution and the experimental preparation and readout. To clarify the effects beyond the static ZZ description, we analyze the same calculations, with the same calibrated device model, through an encoded phase shift. This is a purely theoretical analysis, complementary to Fig.~\ref{fig:exchange} of the main text, and it is not compared with the experimental data.

\begin{figure}[t]
\centering
\footnotesize
\begin{overpic}[width=3.4in]{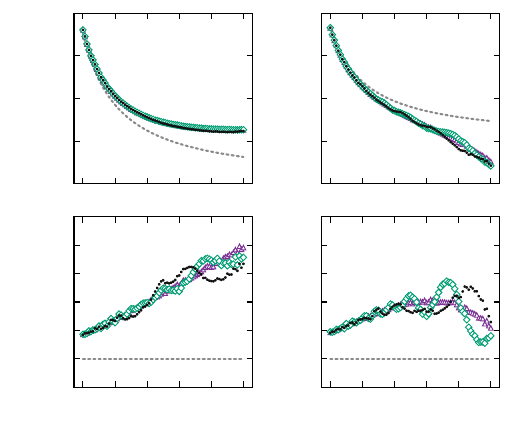}
\put(13.50,50.76){\makebox(0,0)[r]{$0.0$}}
\put(13.50,59.11){\makebox(0,0)[r]{$0.1$}}
\put(13.50,67.46){\makebox(0,0)[r]{$0.2$}}
\put(13.50,75.81){\makebox(0,0)[r]{$0.3$}}
\put(13.50,84.16){\makebox(0,0)[r]{$0.4$}}
\put(2.20,67.46){\makebox(0,0){\rotatebox{90}{$\delta\theta/\pi$}}}
\put(47.70,80.26){\makebox(0,0)[r]{(a) red--red}}
\put(62.00,50.76){\makebox(0,0)[r]{$-0.1$}}
\put(62.00,59.11){\makebox(0,0)[r]{$0.0$}}
\put(62.00,67.46){\makebox(0,0)[r]{$0.1$}}
\put(62.00,75.81){\makebox(0,0)[r]{$0.2$}}
\put(62.00,84.16){\makebox(0,0)[r]{$0.3$}}
\put(96.20,80.26){\makebox(0,0)[r]{(b) blue--blue}}
\put(13.50,10.85){\makebox(0,0)[r]{$-0.01$}}
\put(13.50,16.41){\makebox(0,0)[r]{$0.00$}}
\put(13.50,21.98){\makebox(0,0)[r]{$0.01$}}
\put(13.50,27.55){\makebox(0,0)[r]{$0.02$}}
\put(13.50,33.12){\makebox(0,0)[r]{$0.03$}}
\put(13.50,38.68){\makebox(0,0)[r]{$0.04$}}
\put(13.50,44.25){\makebox(0,0)[r]{$0.05$}}
\put(16.26,9.11){\makebox(0,0)[t]{$0.5$}}
\put(22.56,9.11){\makebox(0,0)[t]{$1$}}
\put(28.85,9.11){\makebox(0,0)[t]{$1.5$}}
\put(35.15,9.11){\makebox(0,0)[t]{$2$}}
\put(41.44,9.11){\makebox(0,0)[t]{$2.5$}}
\put(47.74,9.11){\makebox(0,0)[t]{$3$}}
\put(32.00,2.17){\makebox(0,0){$t/h$ (MHz)}}
\put(2.20,27.55){\makebox(0,0){\rotatebox{90}{$\delta\theta/\pi$}}}
\put(16.30,40.35){\makebox(0,0)[l]{(c) red--blue}}
\put(62.00,10.85){\makebox(0,0)[r]{$-0.01$}}
\put(62.00,16.41){\makebox(0,0)[r]{$0.00$}}
\put(62.00,21.98){\makebox(0,0)[r]{$0.01$}}
\put(62.00,27.55){\makebox(0,0)[r]{$0.02$}}
\put(62.00,33.12){\makebox(0,0)[r]{$0.03$}}
\put(62.00,38.68){\makebox(0,0)[r]{$0.04$}}
\put(62.00,44.25){\makebox(0,0)[r]{$0.05$}}
\put(64.76,9.11){\makebox(0,0)[t]{$0.5$}}
\put(71.06,9.11){\makebox(0,0)[t]{$1$}}
\put(77.35,9.11){\makebox(0,0)[t]{$1.5$}}
\put(83.65,9.11){\makebox(0,0)[t]{$2$}}
\put(89.94,9.11){\makebox(0,0)[t]{$2.5$}}
\put(96.24,9.11){\makebox(0,0)[t]{$3$}}
\put(80.50,2.17){\makebox(0,0){$t/h$ (MHz)}}
\put(64.80,40.35){\makebox(0,0)[l]{(d) blue--red}}
\end{overpic}
\caption{Interaction-induced encoded phase shift $\delta\theta$ as a function of the hopping energy $t$, for the four initializations of the three-site exchange chain of Ref.~\cite{SMKim_2026}: (a) two red paraparticles; (b) two blue; (c) red on site 1 and blue on site 3; (d) blue on site 1 and red on site 3. The auxiliary particle on site 2 is red. The phase is that of an ideal interferometer acting on the encoded paraparticle states, with instantaneous preparation and readout and no control pulses; it is not the measured device phase, and no experimental points are shown. Black dots: exact simulation of the driven circuit. Green open diamonds: complete effective Hamiltonian $\mathcal H$ with endpoint maps. Purple open triangles: bulk $\mathcal H$, without endpoint maps. For these three, $\delta\theta=\arg(Z\,Z_{\rm base}^*)$, Eq.~\eqref{eq:SMdeltatheta}. Dotted gray lines: static ZZ model of Ref.~\cite{SMKim_2026}, plotted as $\theta_{\rm ZZ}-\pi$, i.e.~relative to the ideal chain rather than to the one-body baseline. The two effective curves use the same Hamiltonian but differ in their treatment of switching the drives on and off, as described in Sect.~\ref{sec:SMfour}. Symbols mark the $81$ computed values of $t/h$, from $0.5$ to $3~{\rm MHz}$ in steps of $1/32~{\rm MHz}$. At $t/h=1.46875~{\rm MHz}$ in (b), the green diamond uses the finer threshold $10^{-7}$ (Sect.~\ref{sec:SMconv}). The vertical scales differ between the same-color panels (a), (b) and the opposite-color panels (c), (d).}
\label{fig:SMencoded}
\end{figure}

\emph{Observable}. We consider an ideal interferometer acting on the encoded states, with instantaneous preparation and readout and no control pulses. For the initialization $(\alpha,\beta)$, the two branches start from the encoded static eigenstates connected to $|\alpha0\beta\rangle$ and to $|\alpha r\beta\rangle$, and evolve for the time $t_{\rm E}$. Let $|ABC\rangle=|A\rangle_1|B\rangle_2|C\rangle_3$, with $A,B,C=0,r,b$, denote a configuration of the three sites, and let $\psi_2(x0y)$ and $\psi_3(xry)$ be the amplitudes of the two branches at $t_{\rm E}$ on the encoded static eigenstates connected to $|x0y\rangle$ and to $|xry\rangle$, respectively. We define the coherence
\begin{equation}\label{eq:SMC}
C =\sum_{x,y=r,b}\psi_2(x0y)\,\psi_3(xry)^*~.
\end{equation}
The second $\pi/2$ pulse of the Ramsey protocol (Sect.~\ref{sec:SMramsey}), here an ideal instantaneous rotation of the middle red transmon, couples $|x0y\rangle$ to $|xry\rangle$, so $C$ is the interference term that it reads out; the sum over $x$ and $y$ includes the small amplitudes of color-changing processes. We compute $C$ twice, with the drives on, $C_{\rm on}$, and with the drives off, $C_{\rm off}$, and define
\begin{equation}\label{eq:SMZ}
Z=\frac{C_{\rm on}}{C_{\rm off}}~.
\end{equation}
The argument of $Z$, $\theta=\arg Z$, is the encoded counterpart of the exchange phase $\theta_{\rm E}=\phi_0^{\rm on}-\phi_0^{\rm off}$ of Sect.~\ref{sec:SMramsey}: as the drives-off sweep in the experiment, the division by $C_{\rm off}$ removes the dynamical phase that the two branches accumulate without the drives. For the ideal chain, $Z=-1$. We call $|C_{\rm on}|$ the ``contrast''. It equals $1$ for the ideal chain and is reduced by leakage out of the encoded states. $C_{\rm on}$ and $C_{\rm off}$, and hence $Z$, are always computed with the same model. We use five models: i) the exact circuit, integrated in the laboratory frame; ii) the effective Hamiltonian $\mathcal H$ with the endpoint maps of Sect.~\ref{sec:SMfour}; iii) the ``bulk'' effective Hamiltonian $\mathcal H$, \emph{without} endpoint maps, in which the encoded configurations evolve with $\mathcal H$ in the frame of the drives and are returned to the laboratory frame by the phases of their photon labels; iv) the static ZZ model, for which we write $\theta_{\rm ZZ}=\arg Z$; and v) the one-body baseline defined below.

\emph{Baseline and definition}. Even without interactions, the calibrated chain does not give exactly $\pi$: after calibration, the onsite energies of the three sites differ slightly, the drives generate a small hopping between next-nearest neighbors, and they also shift the energy of the auxiliary particle. To separate these one-body effects from the interactions, we introduce a non-interacting reference, which we call the ``one-body baseline''. Each particle moves with the one-particle part of $\mathcal H$, i.e.~with the onsite energies and the nearest- and next-nearest-neighbor hopping that a single particle experiences in the calibrated device, with the only constraint that two particles cannot occupy the same site. Apart from the next-nearest-neighbor hop, which is very small, these are free paraparticles, since the nearest-neighbor hopping is quadratic in the paraparticle operators, Eq.~\eqref{eq:mapobservables}. All the interactions are removed: the static interactions, the processes of $\mathcal H_2$ and $\mathcal H_3$, and the additional amplitude $T_j^{\alpha\beta}$ for hopping across an occupied site. We compute $Z_{\rm base}$ with the same procedure as for the bulk $\mathcal H$: the two branches evolve with the baseline in the frame of the drives and are returned to the laboratory frame by the phases of their photon labels, so that phases that depend only on the frame cancel in the comparison. For $C_{\rm off}$, each configuration accumulates the phase of the sum of the static energies of its particles, taken one at a time, i.e.~without the static interactions. We then define the encoded phase shift
\begin{equation}\label{eq:SMdeltatheta}
\delta\theta_X=\arg\big(Z_XZ_{\rm base}^*\big)~.
\end{equation}
This is the phase of model $X$ relative to that of the baseline, i.e.~the phase that the interactions add to the one-body dynamics of the calibrated chain. It is a theoretical diagnostic. It is not a modified statistics, and it cannot be subtracted from the measured phases of Fig.~\ref{fig:exchange} of the main text, which also contain the effects of the control pulses; moreover, one-body and interaction effects do not simply add, since the one-body terms also act during the interacting evolution. For the static ZZ model, whose one-particle part is the ideal chain, the natural reference is $\pi$ itself, and we show $\theta_{\rm ZZ}-\pi$. It vanishes for opposite colors, since the static ZZ interaction acts only between particles of the same color.

\emph{The one-body baseline}. For the ideal chain, i.e.~with equal onsite energies and uniform nearest-neighbor hopping, the baseline gives exactly $\pi$. In the calibrated device it departs from $\pi$ for the three reasons given above, which we now quantify. The calibration fixes the hopping on each bond, but not the relative onsite energies of the three sites (Sect.~\ref{sec:SMcalib}). We describe them by the detunings of the end sites from the middle site, $d_{1\alpha}=\epsilon_{1,\alpha}-\epsilon_{2,\alpha}$ and $d_{3\beta}=\epsilon_{3,\beta}-\epsilon_{2,\beta}$, where $\alpha$ and $\beta$ are the colors of the particles that start on sites 1 and 3. In the frame of $\mathcal H$, these detunings lie between $-h\times0.17$ and $h\times0.19~{\rm MHz}$ and vary irregularly with $t$, by up to $h\times(0.20$--$0.24)~{\rm MHz}$ between neighboring values of $t$. The hopping $\tau_{1,\alpha}$ between the next-nearest neighbors 1 and 3, Eq.~\eqref{eq:dH1p} of the main text, is much smaller, $|\tau_{1,\alpha}|/h\lesssim0.22~{\rm kHz}$. To first order in the detunings and in $\tau_{1,\alpha}$,
\begin{equation}
\frac{\theta_{\rm base}-\pi}{\pi}\simeq\frac{2t_{\rm E}}{h}\big(\epsilon^{\rm on}_{2,r}-\epsilon^{\rm off}_{2,r}\big)+\frac{t_{\rm E}}{2h}\big(d_{1\alpha}+d_{3\beta}\big)-\delta_{\alpha\beta}\frac{t_{\rm E}}{h}\lambda_\alpha~,
\label{eq:SMbaseline}
\end{equation}
where $\epsilon^{\rm on}_{2,r}$ and $\epsilon^{\rm off}_{2,r}$ are the energies of the auxiliary red particle on site 2 with the drives on and off, and $\lambda_\alpha={\rm Re}\,\tau_{1,\alpha}$. The three terms have a simple meaning. The first is the phase that the auxiliary particle accumulates in the three-particle branch because the drives shift its energy; it is the phase $\theta_{\rm aux}$ of Sect.~\ref{sec:SMgeometry}. The second is the onsite energy felt by the two moving particles, averaged over the ideal exchange. The third is the next-nearest-neighbor hopping, averaged in the same way; it contributes only for equal colors. Small corrections to the nearest-neighbor hopping do not contribute at this order, because their average over the ideal exchange vanishes. Equation~\eqref{eq:SMbaseline} reproduces the computed baseline within $1.1\times10^{-5}\pi$ at all the points of Fig.~\ref{fig:exchange} of the main text, i.e.~for all $81$ values of $t$ and all four initializations.

\emph{Results}. Figure~\ref{fig:SMencoded} shows the encoded phase shift $\delta \theta_X$ for three models (i.e.~the exact circuit, $\mathcal H$ with endpoint maps, and the bulk $\mathcal H$) together with $\theta_{\rm ZZ}-\pi$ for the static ZZ model. (a) For two red particles, the three interacting curves start at $0.361\pi$ at $t/h=0.5~{\rm MHz}$, close to the static ZZ value, $0.352\pi$. At large $t$ they level off at $0.12$--$0.13\pi$, whereas the static ZZ shift keeps decreasing, to $0.063\pi$ at $3~{\rm MHz}$. The circuit and both effective curves agree within $0.006\pi$. (b) For two blue particles, the curves are close to the static ZZ model at small $t$ ($0.266\pi$ against $0.271\pi$). They then fall below it and change sign: the circuit curve between $t/h=2.34375$ and $2.375~{\rm MHz}$, the effective curves at larger hopping, near $2.5~{\rm MHz}$. The circuit curve reaches $-0.058\pi$ at $3~{\rm MHz}$, where the static ZZ shift is still $+0.047\pi$. Here the circuit and $\mathcal H$ differ most: by up to $0.024\pi$ with the endpoint maps, near $2.5~{\rm MHz}$, and by up to $0.016\pi$ without. (c) For a red and a blue particle, the static ZZ model gives zero, while the interacting curves grow from $0.008\pi$ at $0.5~{\rm MHz}$ to $0.033$--$0.039\pi$ at $3~{\rm MHz}$, roughly linearly up to about $2~{\rm MHz}$; above that, the circuit and the effective curves differ by up to $0.008\pi$. This nearly linear growth is the encoded counterpart of the trend in Fig.~\ref{fig:exchange}(c) of the main text, seen in both the calculations and the data. Since $\delta\theta$ is measured from the one-body baseline, it is caused by the interactions. The main contribution comes from the drive-induced interactions felt by the frozen reference configuration $|r\,r\,b\rangle$, $\delta\chi_{1,r}$ between the two red particles and $V_2^{rb}$ between the red and the blue one. Since both scale as $t^2/A$ and $t_{\rm E}\propto1/t$, the phase that they produce, $(\delta\chi_{1,r}+V_2^{rb})\,t_{\rm E}/\hbar$, grows linearly with $t$ (Sect.~\ref{sec:SMlinear}). (d) For a blue and a red particle, the static ZZ model again gives zero, but the shape differs from (c), because the device is not symmetric under inversion (see the main text). The curves grow from $0.009\pi$ to about $0.02\pi$ at $1.5$--$2.2~{\rm MHz}$. Above $2.2~{\rm MHz}$ they separate: the circuit curve peaks at $0.025\pi$ near $2.6~{\rm MHz}$ and decreases to $0.013\pi$ at $3~{\rm MHz}$, and the endpoint-mapped curve differs from it by up to $0.017\pi$.

Compared with the encoded phases of the exact circuit before the subtraction, the largest second differences between neighboring values of $t$ drop from $0.036$--$0.047\pi$ to $0.003$--$0.006\pi$. Subtracting the baseline therefore substantially reduces, but does not eliminate, the oscillatory structure. Structure remains, especially in (c) and (d) at strong hopping, where the effective model is least accurate, and its origin is not uniquely established. The endpoint maps do not systematically improve the agreement with the circuit, and the finite-order effective model should not be regarded as exact at strong hopping.

\emph{Checks}. We verify that the ideal chain gives $\pi$ and that the static ZZ model gives $\pi$ for opposite colors, and we check the selection of the retained states and the convergence of the endpoint maps with the threshold. At $t/h=1.46875~{\rm MHz}$ for two blue particles, the endpoint-mapped curve uses the threshold $10^{-7}$, as in Fig.~\ref{fig:exchange} of the main text. The smallest contrast with the drives on is $0.88$.
\endgroup

\begingroup
\section{The idealized chain and its realizability}
\label{sec:SMlong}

In this Section we define the idealized long chain of the main text and discuss how far a longer ladder of the same design is from it.

\emph{Definition.} The idealized chain, Eq.~\eqref{eq:Hid} of the main text, keeps the one-particle part of the ideal chain: equal onsite energies and uniform nearest-neighbor hopping $t$, i.e.~$\Delta\mathcal H_{\rm 1p}=0$. Its static interaction is $\chi\sum_{i,\alpha}n_{i,\alpha}n_{i+1,\alpha}$, the same on every bond and for both colors, and $\Delta\mathcal H_{\rm static}$ is neglected, as in the main text. Its drive-generated interactions are taken from $\mathcal H$ of the three-site exchange chain at the same $t$, with the coefficients of Table~\ref{tab:mit}. These are obtained with the calibration protocol of the experiment and include the reduction of the static interactions while the drives are on (Sect.~\ref{sec:SMstatic}). To obtain a chain with the same coefficients on every bond, we average each coefficient over the two bonds of the exchange chain and over its mirror image under inversion. In the gauge of Sect.~\ref{sec:SMphases}, with real positive hopping, all of them are real. Equal onsite energies are an idealization: with the calibration protocol of the experiment, the relative onsite energies of the device are not small (Sect.~\ref{sec:SMencoded}). We then scan $\chi$, as in Fig.~\ref{fig:colour}(a) of the main text, keeping the drive-generated terms at their device values for each $t$. The device point is $\chi/h=-0.466~{\rm MHz}$, the average of the values of $\chi_{i,\alpha}$ calculated by Kim et al.~\cite{SMKim_2026}. This scan explores a family of models: in a real device, a different static coupling would also change the drive-generated terms that contain it. Finally, the idealized chain does not contain the four-site terms $d$ of Eq.~\eqref{eq:H3}, which require a four-site layout (Sect.~\ref{sec:SMmagnitudes}).

\emph{Near-resonance at large hopping}. Near $t/h\approx2.6~{\rm MHz}$, perturbation theory breaks down for one configuration of the three-site exchange chain, $|bbb\rangle$, with a blue particle on each site. In the frame rotating with the drives, its energy differs by one quantum of the drive of the blue bond $(1,2)$ from that of a state with three excitations on the middle blue transmon (about $98\%$ of its weight near the crossing), an eigenstate of the reference Hamiltonian of Sect.~\ref{sec:SMexpansion}, which contains the average frequency shifts caused by the modulation. The drive couples the two states with matrix element $g_{\rm res}$, which grows from $g_{\rm res}/h=0.13~{\rm MHz}$ at $t/h=1.75~{\rm MHz}$ to $0.21~{\rm MHz}$ at $3~{\rm MHz}$. Their detuning $\Delta_{\rm res}$ changes sign between $t/h=2.5$ and $2.75~{\rm MHz}$. At $t/h=2.625~{\rm MHz}$, $\Delta_{\rm res}/h\approx-9~{\rm kHz}$, and this state cannot be eliminated perturbatively. The resonance enters the three-particle density interaction $w_1^{bbb}$ of Eq.~\eqref{eq:H3}, and through it the idealized chain. The term $|g_{\rm res}|^2/\Delta_{\rm res}$ is a resonantly enhanced contribution to the second-order part $w_1^{bbb[2]}$, and drives the breakdown of perturbation theory near the crossing. Table~\ref{tab:SMres} gives two measures of how well perturbation theory works for this coefficient: $|g_{\rm res}/\Delta_{\rm res}|$, and the ratio $|w_1^{bbb[3]}/w_1^{bbb[2]}|$ of its third- to second-order parts. They concern this one coefficient only and do not guarantee convergence for the others. We omit the points $t/h=2.5$, $2.625$, and $2.75~{\rm MHz}$ from Fig.~\ref{fig:colour}(a) of the main text. The hatched band, $2.375<t/h<2.875~{\rm MHz}$, simply spans the interval between the retained points (it is not the width of the resonance). Inside the band, no coefficient is interpolated. Outside it, the ratio of third- to second-order parts drops again, to $0.45$ at $t/h=2.375~{\rm MHz}$, $0.44$ at $2.875~{\rm MHz}$, and $0.25$ at $3~{\rm MHz}$. On both sides of the band, Fig.~\ref{fig:colour}(a) describes the idealized chain as defined above. What becomes less accurate close to the band is how well the idealized chain describes the circuit. We omit the same interval from the dashed lines, calculated with $\mathcal H_1+\mathcal H_2$ only, although $w_1^{bbb}$ belongs to $\mathcal H_3$. The position of the resonance depends on the energy $E_3$ of the third excited level of the transmons, which we extrapolate from the measured spectra (Sect.~\ref{sec:SMmodelunc}). At $t/h=1.75~{\rm MHz}$, where we carry out the DMRG calculations of Fig.~\ref{fig:colour}(b), $|g_{\rm res}/\Delta_{\rm res}|\approx0.035$, and this channel is well detuned. Its perturbative elimination is therefore valid there.

\begin{table}[tbp]
\caption{Diagnostics of the near-resonance of $|bbb\rangle$: ratio of the coupling to the detuning, $|g_{\rm res}/\Delta_{\rm res}|$, and ratio of the third- to the second-order part of the three-particle density interaction $w_1^{bbb}$, $|w_1^{bbb[3]}/w_1^{bbb[2]}|$. The rows $t/h=2.5$, $2.625$, and $2.75~{\rm MHz}$ are excluded from Fig.~\ref{fig:colour}(a) of the main text.}
\label{tab:SMres}
\begin{ruledtabular}
\begin{tabular}{lcc}
$t/h$ (MHz) & $|g_{\rm res}/\Delta_{\rm res}|$ & $|w_1^{bbb[3]}/w_1^{bbb[2]}|$\\
\hline
1.75 & 0.035 & 0.115\\
2.25 & 0.086 & 0.301\\
2.375 & 0.132 & 0.452\\
2.5 & 0.253 & 0.843\\
2.625 & $\approx22$ & 68.2\\
2.75 & 0.275 & 0.805\\
2.875 & 0.160 & 0.442\\
3.0 & 0.101 & 0.245\\
\end{tabular}
\end{ruledtabular}
\end{table}

\emph{Realizability}. A longer ladder cannot simply repeat the three rungs of the device of Ref.~\cite{SMKim_2026}. As illustrative layouts, we consider two patterns that repeat with a period of four rungs, with alternating low and high frequencies and different detunings on the four bonds of the unit cell, so that each tone can address its own bond. A period of two rungs would repeat the bond detunings and would not provide this frequency selectivity. Each rung of the unit cell is built on a rung of the device, its template, which provides the anharmonicities, the rung coupling $g_i$, and the detuning between the red and the blue transmon; the blue frequency moves with the red one. In the first pattern, the frequencies $f_{i,r}$ of the red transmons of the four rungs of the unit cell are $3070$, $3898$, $3200$, and $3800~{\rm MHz}$, with the rungs 1, 2, 3, and 2 of the device as templates (Table~\ref{tab:SMinputs}). In the second pattern, the first three rungs are those of the device, and the fourth has $f_{4,r}=3850~{\rm MHz}$, with rung 2 as template. On each leg, the leg coupling is the average of the two values of the device, $\kappa_{i,\alpha}$ of Eq.~\eqref{eq:SMmodel}. For each pattern, we diagonalize exactly the static part of Eq.~\eqref{eq:SMmodel}, without drives, on clusters of five and six rungs, starting at each of the four positions of the unit cell, and evaluate the static interactions that do not involve the end rungs of the cluster; the two cluster sizes agree within $0.05~{\rm kHz}$. The static interaction between neighboring red particles, $\chi_{i,r}$, changes from bond to bond by up to a factor of two: $\chi_{i,r}/h$ ranges from $-339$ to $-683~{\rm kHz}$ in the first pattern and from $-496$ to $-672~{\rm kHz}$ in the second, while the idealized chain uses a single value, $\chi/h=-466~{\rm kHz}$ at the device point. The terms of $\Delta\mathcal H_{\rm static}$, divided by $h$, remain small: $-2$ to $-5~{\rm kHz}$ for neighboring particles of opposite colors, at most $3.6~{\rm kHz}$ in magnitude for next-nearest neighbors, and at most $1.9~{\rm kHz}$ in magnitude for three particles. A new effect appears, however. Transmons four rungs apart have the same frequency, so a particle can move between them through the static leg couplings alone, without any drive. This hopping requires four successive hops along a leg, and is therefore of fourth order in the leg couplings. We obtain it from the one-particle static Hamiltonian of the infinite ladder, whose eight bands follow from an $8\times8$ Bloch Hamiltonian: the first Fourier component of each band is the hopping between neighboring unit cells. Its magnitude, divided by $h$, is $0.4$--$2.7~{\rm kHz}$, and its sign depends on the band. It turns the period-four chain into a lattice with Bloch bands. The idealized chain neglects all these effects. It also neglects the differences between bonds of the drive-generated terms, which can only be calculated once the drives of the longer ladder are calibrated.

\emph{Separation of time scales.} The projection onto the color chain, Sect.~\ref{sec:SMprojection}, requires that the colors change much more slowly than the particles move, as in the Born-Oppenheimer approximation for molecules, with the charges of the particles in the role of the electrons and their colors in the role of the ions~\cite{SMOgata_1990}. At $t/h=1.75~{\rm MHz}$ and $\chi=0$, the ratio of the two energy scales is $t/\tilde J_\perp\approx 65$. At the static interaction of the device, $|\chi|/t\approx0.27$ is not small and the projection is less accurate, but the color chain is then deep in its ferromagnetic phase, and this does not affect the conclusion.
\endgroup

\section{Density and color waves}
\label{sec:SMcolor}

In this Section we first show that the paraparticle color densities carry no information beyond the total density. We then explain how the color chain of the main text, Eq.~(\ref{eq:Hcolor}), is obtained from $\mathcal H$, list its couplings, and compare it with DMRG calculations~\cite{SMWhite_1992,SMSchollwoeck_2005,SMITensor_2022} for the idealized chain.

\subsection{Paraparticle color densities}
\label{sec:SMcolordens}
Equation~\eqref{eq:string} shows how $\psi^\dagger_{i,\alpha}$ acts on a configuration of the chain: it adds a particle on site $i$, every particle to the left of site $i$ hands its color to the next particle on its right, and the leftmost particle takes the color $\alpha$. For example, $\psi^\dagger_{4,r}|b0r0\rangle=|r0br\rangle$. In other words, $\psi^\dagger_{i,\alpha}$ inserts $\alpha$ at the beginning of the color order, i.e.~of the sequence of the colors of the particles, read from left to right. Accordingly, $\psi_{j,\alpha}$ removes the particle on site $j$ together with the first color of the order, which must be $\alpha$. In the product $\psi^\dagger_{i,\alpha}\psi_{j,\alpha}$ the first color is removed and then restored: the color order is unchanged and only the position of one particle changes. This gives Eq.~\eqref{eq:flavor} of the main text, which we also verify with explicit matrices on chains of four sites. The same conclusion follows from Eq.~\eqref{eq:paraalgebra}, which gives $\sum_i\psi^\dagger_{i,\alpha}\psi_{i,\alpha}\psi^\dagger_{j,\beta}=\delta_{\alpha\beta}\psi^\dagger_{j,\beta}(\openone+\hat N)$, with $\hat N=\sum_in_i$. The paraparticle number of color $\alpha$, $\sum_i\psi^\dagger_{i,\alpha}\psi_{i,\alpha}$, is therefore $\hat N\mathcal P_\alpha$. All $N$ particles count as color $\alpha$ when the leftmost one has color $\alpha$, and none otherwise. It is not the number $\sum_in_{i,\alpha}$ of excitations on the leg of color $\alpha$. In particular, the color-wave operators of Ref.~\cite{SMSalinel_2026} are $\mathcal P_r-\mathcal P_b$ times the density-wave operators. Since $\mathcal P_\alpha$ commutes with every interaction that depends only on the total occupations $n_i$, the color waves of Ref.~\cite{SMSalinel_2026} propagate with the velocity of density waves for the paraparticles realized in Ref.~\cite{SMKim_2026}. The color waves of the main text are, instead, waves of the color order, described by the color chain of Sect.~\ref{sec:SMprojection}.

\subsection{Projection onto the color chain}
\label{sec:SMprojection}

We use the idealized chain of Sect.~\ref{sec:SMlong} at $t/h=1.75~{\rm MHz}$. Since all its coefficients come from the three-site exchange chain, its Hamiltonian is a sum of terms $c\,|J\rangle\langle I|$, each acting on at most three consecutive sites, where $|I\rangle$ and $|J\rangle$ are configurations of those sites, as in Sect.~\ref{sec:SMcoeff}.

The one-particle part of $\mathcal H_1$ moves the particles, which never pass each other, with uniform hopping $t$, whatever their colors. Through the JW transformation, they become free spinless fermions $f_i$. At filling $n$, their ground state is a Fermi sea, with one-body correlations
\begin{equation}\label{eq:SMCl}
C_\ell=\langle f^\dagger_if_{i+\ell}\rangle=(-1)^\ell\,\frac{\sin(\pi n\ell)}{\pi\ell}~,\qquad C_0=n~,
\end{equation}
where the factor $(-1)^\ell$ comes from the sign of $t$ in Eq.~\eqref{eq:H1} of the main text. The colors are a separate degree of freedom: we describe them by spins $S_\ell$, one for each particle, counted from the left. In terms of the local operators, $S^+_\ell=\sum_i\Pi_{\ell,i}\,b^\dagger_{i,r}b_{i,b}$ and $S^z_\ell=\sum_i\Pi_{\ell,i}(n_{i,r}-n_{i,b})/2$, where $\Pi_{\ell,i}$ projects onto the configurations with exactly $\ell-1$ particles to the left of site $i$. These operators are nonlocal in the sites, but local in the label of the particles. As in the well-known Born-Oppenheimer approximation mentioned in the main text, we average all the other terms of $\mathcal H$, i.e.~the static interaction $\chi$ and the drive-generated terms, over the fast motion of the particles in the Fermi sea. This averaging is first-order perturbation theory in $\chi$ and in the drive-generated terms, and requires them to be small compared with $t$. The condition is best satisfied at $\chi=0$; at the static interaction of the device, $|\chi|/t\approx0.27$. A term $c\,|J\rangle\langle I|$ moves particles from the occupied sites of $I$ to those of $J$, and replaces the colors of the particles it involves, read from left to right, by those of $J$. Its average is $c\,\langle\bar I|\rho_m|\bar J\rangle$, where $\bar I$ and $\bar J$ are the occupation patterns of $I$ and $J$, and $\rho_m$ is the reduced density matrix of $m$ consecutive sites in the Fermi sea, which follows from Eq.~\eqref{eq:SMCl}. Hard-core particles and fermions have the same reduced density matrices in the basis of site occupations, because a term that conserves the number of particles in the block does not see the string of the JW transformation. The average is an energy per site. Dividing it by the number of particles per site, $n$, gives the contribution of the term per particle, i.e.~per site of the color chain, $c\,\langle\bar I|\rho_m|\bar J\rangle/n$, as an operator acting on the colors of the consecutive particles it involves. For example, the static interaction $\chi n_{i,\alpha}n_{i+1,\alpha}$ becomes $p\chi$ times the projector onto equal colors of two consecutive particles, with
\begin{equation}
p=\frac{\langle n_in_{i+1}\rangle}{n}=n-\frac{\sin^2(\pi n)}{\pi^2n}~,
\end{equation}
and a particle that hops across an occupied site contributes with the weight $B/n$, where
\begin{equation}
B=\langle b^\dagger_{i+2}n_{i+1}b_i\rangle=C_1^2-nC_2=\frac{\sin^2(\pi n)}{\pi^2}-\frac{n\sin(2\pi n)}{2\pi}
\end{equation}
includes the minus sign of the fermion string across the occupied site. The terms of $\mathcal H_1$ and $\mathcal H_2$ give Eq.~(\ref{eq:Jtilde}) of the main text, with $p'=B/n$. At $n=1/2$, $p \approx 0.2974$ and $p'=2/\pi^2 \approx 0.2026$. The color order is unchanged by $T^{\alpha\alpha}$ and $C^\alpha$, which therefore contribute to $\tilde J_z$, and exchanged by $T^{\alpha\bar\alpha}$, which contributes to $\tilde J_\perp$. In the simple model of Sect.~\ref{sec:SMcoefftwo}, with identical rungs and only the dominant virtual process, the coefficients obey $T^{\alpha\alpha}\approx\delta\chi_\alpha/2$ and $T^{rb}+T^{br}\approx C^r+C^b\approx J_\perp\approx(V^{rb}+V^{br})/2$, which give $\tilde J_\perp\approx(p+p')J_\perp$. We use these relations only for this estimate: the idealized chain uses the complete coefficients of the device, which we project with Eq.~(\ref{eq:Jtilde}) of the main text.

The result is a translation-invariant operator on the colors. Its nearest-neighbor part has the form of Eq.~(\ref{eq:Hcolor}), together with a uniform field $\propto S^z_\ell$. This field only fixes the energy difference between the two colors. It is a constant for fixed numbers $N_r$ and $N_b$ of red and blue particles, since $\sum_\ell S^z_\ell=(N_r-N_b)/2$, and cancels in the energy $E_2$ of Fig.~\ref{fig:colour}(b). With $\mathcal H_1+\mathcal H_2$, there are no other terms. $\mathcal H_3$ adds terms acting on three consecutive particles, up to $h\times0.3~{\rm kHz}$. At the static interaction of the device, their total weight is $0.7\%$ of that of the nearest-neighbor terms. Table~\ref{tab:SMcolor} lists the couplings. The terms of $\mathcal H_3$ add $\Delta\tilde J_\perp/h=23.9~{\rm kHz}$ and $\Delta\tilde J_z/h=-46.9~{\rm kHz}$, at both values of $\chi$. Taken alone, they would give $\Delta\tilde J_z/(2\Delta\tilde J_\perp)\approx-0.98$, i.e.~an almost isotropic ferromagnetic chain. The rotation $S^\pm_\ell\to(-1)^\ell S^\pm_\ell$ changes the sign of $\tilde J_\perp$ without changing the spectrum. At $\chi=0$, the chain of $\mathcal H_1+\mathcal H_2$ has alternating colors and a gap, with $\tilde J_z/(2\tilde J_\perp)=10.3$; $\mathcal H_3$ brings it into the gapless region, with $\tilde J_z/(2\tilde J_\perp)\approx0.20$. Table~\ref{tab:SMwindow} gives this region for several values of $t$. With $\mathcal H_1+\mathcal H_2$, it is narrow and lies at $\chi<0$, with edges that grow roughly as $t^2$ at small $t$. $\mathcal H_3$ moves its upper edge to $\chi>0$ from $t/h=0.75~{\rm MHz}$ onward, on our grid of values of $t$, spaced by $0.125~{\rm MHz}$. At $\chi=0$, the color chain is gapped at $t/h=0.5$ and $0.625~{\rm MHz}$, where the colors alternate, and gapless at larger $t$, up to the excluded near-resonant interval. On the high side of that interval, $\tilde J_z$ is negative at $\chi=0$. The three-particle density interaction $w_1^{bbb}$ of Sect.~\ref{sec:SMlong} contributes only $-2.3$ and $-1.3~{\rm kHz}$ to $\tilde J_z/h$ at $t/h=2.875$ and $3~{\rm MHz}$, respectively, out of $-11.2$ and $-13.7~{\rm kHz}$. The negative sign of $\tilde J_z$ there is therefore not determined by $w_1^{bbb}$ alone.

\begin{table}[tbp]
\caption{Couplings of the color chain, Eq.~(\ref{eq:Hcolor}), for the idealized chain at $t/h=1.75~{\rm MHz}$ and $n=1/2$, with the average static interaction of the device, $\chi/h=-0.466~{\rm MHz}$, and with $\chi=0$, obtained from $\mathcal H_1+\mathcal H_2$ and from the complete $\mathcal H$. Energies divided by $h$, in kHz.}
\label{tab:SMcolor}
\begin{ruledtabular}
\begin{tabular}{llrrr}
Static interaction & Hamiltonian & $\tilde J_\perp/h$ & $\tilde J_z/h$ & $\tilde J_z/(2\tilde J_\perp)$\\
\hline
device & $\mathcal H_1+\mathcal H_2$ & 2.81 & $-219.3$ & $-39.1$\\
device & $\mathcal H$ & 26.72 & $-266.3$ & $-4.98$\\
$\chi=0$ & $\mathcal H_1+\mathcal H_2$ & 2.81 & 57.8 & 10.3\\
$\chi=0$ & $\mathcal H$ & 26.72 & 10.87 & 0.203\\
\end{tabular}
\end{ruledtabular}
\end{table}
\begin{table}[tbp]
\caption{Values of $\chi/h$, in MHz, for which the color chain of the idealized chain has gapless color waves, $|\tilde J_z|<2|\tilde J_\perp|$, with $\chi_{i,r}=\chi_{i,b}=\chi$ and $n=1/2$, estimated from the XXZ part of the color chain, Eq.~(\ref{eq:Hcolor}). The row $t/h=3~{\rm MHz}$ lies above the near-resonant interval excluded from Fig.~\ref{fig:colour}(a) of the main text (Sect.~\ref{sec:SMlong}).}
\label{tab:SMwindow}
\begin{ruledtabular}
\begin{tabular}{lcc}
$t/h$ (MHz) & $\mathcal H_1+\mathcal H_2$ & $\mathcal H$\\
\hline
0.5 & $-0.009$ to $-0.005$ & $-0.009$ to $-0.001$\\
1.0 & $-0.035$ to $-0.022$ & $-0.035$ to 0.007\\
1.75 & $-0.107$ to $-0.088$ & $-0.108$ to 0.072\\
2.25 & $-0.180$ to $-0.176$ & $-0.179$ to 0.161\\
3.0 & $-0.468$ to $-0.311$ & $-0.316$ to 0.362\\
\end{tabular}
\end{ruledtabular}
\end{table}
\subsection{Comparison with DMRG}
\label{sec:SMdmrg}

We compute the energy $E_2$ of Fig.~\ref{fig:colour}(b) with DMRG~\cite{SMWhite_1992,SMSchollwoeck_2005,SMITensor_2022} for the idealized chain, Eq.~\eqref{eq:Hid} of the main text, at fixed numbers $N_r$ and $N_b$ of red and blue particles, on open chains of $L=16$, $24$, and $32$ sites with $N=L/2$. On chains of up to 12 sites, the DMRG ground-state energies reproduce the exact diagonalization of the same Hamiltonian within $10^{-10}~{\rm MHz}$ at $\chi=0$, and within $2\times10^{-6}~{\rm MHz}$ at the static interaction of the device, where the two mirror-image arrangements of the colors are nearly degenerate. Each energy is obtained from at least two DMRG runs started from different initial states with the same $N_r$ and $N_b$, and then refined at bond dimensions up to $800$, with truncation cutoffs of $10^{-12}$ or tighter, down to $10^{-13}$ in the final sweeps. At the static interaction of the device, where the colors separate, runs started from alternating colors can get stuck in states with two boundaries between red and blue domains. Runs started with a single boundary, and with different initial positions of the particles, reach lower energies. We keep the lowest converged one. Table~\ref{tab:SMdmrg} lists the resulting values. The resulting values of $E_2/h$ have empirical convergence estimates below $5\times10^{-6}~{\rm kHz}$, formed from the spread between runs with different starts and from the changes in the last increase of the bond dimension and in the final sweeps; these are diagnostics, not rigorous error bounds. Table~\ref{tab:SMdmrg} compares the DMRG results with the color chain. For the color chain we use all the couplings of the infinite chain of Sect.~\ref{sec:SMprojection}, including the uniform field and the terms acting on three consecutive particles, cut at the ends without boundary corrections, and diagonalize it exactly on open chains of $N$ sites, one per particle. At $\chi=0$ they agree within $1.7\%$, and $NE_2$ approaches the Luttinger-liquid value $\pi\hbar u_{\rm col}n/(K_{\rm col}a)$ $\approx h\times214~{\rm kHz}$ [dashed lines in Fig.~\ref{fig:colour}(b) of the main text]. At the static interaction of the device, the color chain is a ferromagnet: the colors separate into a red and a blue domain, and polarizing them costs energy only at the boundaries. Accordingly, $E_2$ is smaller by more than two orders of magnitude.

\begin{table}[tbp]
\caption{Energy needed to polarize the colors, $E_2=E(N/2+1,N/2-1)+E(N/2-1,N/2+1)-2E(N/2,N/2)$, divided by $h$, in kHz, for the idealized chain at $t/h=1.75~{\rm MHz}$ on open chains of $L=2N$ sites: DMRG~\cite{SMWhite_1992,SMSchollwoeck_2005,SMITensor_2022} for the idealized chain, and exact diagonalization (ED) of the color chain on $N$ sites.}
\label{tab:SMdmrg}
\begin{ruledtabular}
\begin{tabular}{lrrrr}
$N$ & $\chi=0$, DMRG & $\chi=0$, ED color chain & device, DMRG & device, ED color chain\\
\hline
8 & 22.72 & 23.09 & 0.12 & 0.00\\
12 & 15.90 & 16.14 & 0.02 & 0.00\\
16 & 12.23 & 12.40 & 0.01 & 0.00\\
\end{tabular}
\end{ruledtabular}
\end{table}

\makeatletter
\patchcmd{\endthebibliography}{\label{LastBibItem}}{\label{LastSMBibItem}}{}{\PackageError{separatebibliographies}{Could not separate bibliography labels}{}}
\patchcmd{\NAT@bibsetnum}{\ref{LastBibItem}}{\ref{LastSMBibItem}}{}{\PackageError{separatebibliographies}{Could not separate bibliography widths}{}}
\let\NAT@wroutMain\NAT@wrout\def\NAT@wrout#1{\NAT@wroutMain{S#1}}
\let\@biblabelMain\@biblabel\def\@biblabel#1{\@biblabelMain{S#1}}
\makeatother


\begin{thebibliography}{99}
\bibitem{Note_discrepancy}
Our model is approximate and omits potentially relevant effects, such as i) decoherence during the protocol; ii) the idle neighboring transmons; iii) residual thermal populations; and iv) the uncertainty of the calibration of the drive-induced frequency shifts, about $0.16~{\rm MHz}$~\cite{Kim_private}. We have not tested whether any of them accounts for the discrepancies.
\bibitem{Note_hopping}
The regime $t\sim\zeta_i$ is also out of reach of the device. The activated hopping is a fraction of the leg coupling, $\kappa_{i,\alpha}/h \approx 13$--$15~{\rm MHz}$: for a sinusoidal frequency modulation, $t\leq0.58\,\kappa_{i,\alpha}$, since $|J_1(x)|\leq J_1(1.84)\approx0.58$, well below $\zeta_i/h \approx 17$--$22~{\rm MHz}$.
\bibitem{Note_resonance}
Near $t/h\approx2.6~{\rm MHz}$, a configuration with three blue particles becomes resonant with a state with three excitations on one transmon, and perturbation theory breaks down for it. We omit a neighborhood of this resonance from the plot. Outside it, perturbation theory works again. On both sides, the plot describes the idealized chain; what becomes less accurate close to the omitted interval is how well this chain describes the circuit (Sect.~\ref{sec:SMlong} of the SM).
\bibitem{Note_Teff}
The Hamiltonian $\mathcal H$ is defined in the frame rotating with the drives, and the paraparticle state is prepared by control pulses, so that it is not in thermal equilibrium with the cryostat. Here, the effective temperature $T$ is the temperature of a Gibbs state of $\mathcal H$, at fixed $N_r$ and $N_b$, with the same energy as the prepared state. It measures how close the prepared state is to the lowest eigenstate of $\mathcal H$ at fixed $N_r$ and $N_b$, and it is set by the preparation protocol. It must not be confused with the temperature of the dilution refrigerator, which is much larger than all the energy scales of $\mathcal H$ and mainly sets the residual thermal population of the transmons.
\end{thebibliography}
\end{document}